\documentclass[12pt,a4paper]{article}
\usepackage{arxiv}

\renewcommand{\undertitle}{}
\renewcommand{\headeright}{}

\usepackage[utf8]{inputenc} % allow utf-8 input
\usepackage[T1]{fontenc}    % use 8-bit T1 fonts

\usepackage{booktabs} % For formal tables
\usepackage[ruled, vlined, boxed, linesnumbered]{algorithm2e} % For algorithms
\usepackage[noend]{algorithmic}

\usepackage{graphicx,amssymb,amsmath,amsthm, amsfonts}
\usepackage{wrapfig}
\usepackage{subcaption}
\usepackage{mathtools}

\usepackage{xspace}
\usepackage{enumerate}
\usepackage{multirow}
\usepackage{array}
\usepackage{booktabs, caption, makecell}
\usepackage{threeparttable}
\usepackage{diagbox}
\usepackage{tabularx,rotating,ragged2e}
\usepackage{url}
\usepackage{footnote}
\usepackage{hhline}
\usepackage{float}
\usepackage[normalem]{ulem}

\usepackage[makeroom]{cancel}

\SetAlFnt{\small}

\usepackage{filecontents}
\usepackage{pgfplots}
\usepackage{pgfplotstable}
\usepackage{hyperref}
\usepackage{listings}
\usepackage{color, colortbl}
\usepackage{qtree}
\usepackage{xcolor}
\usepackage{tikz}
\usepackage{tkz-euclide}
\usetikzlibrary{shapes, arrows}
\usetikzlibrary{chains, shapes.multipart}
\usetikzlibrary{calc, fit}
\usetikzlibrary{automata, positioning}
\usetikzlibrary{arrows.meta, decorations.markings, math, shapes.geometric}
\usepackage{forest}

\allowdisplaybreaks  % This allows page breaks in eqnarray environments, etc

\newcolumntype{C}[1]{>{\centering\arraybackslash}m{#1}}
\newcolumntype{C}{>{\Centering\arraybackslash}X}
\newcolumntype{R}{>{\raggedleft\arraybackslash}X}
\newcolumntype{L}{>{\raggedright\arraybackslash}X}
\def\id#1{\ensuremath{\mathit{#1}}}

\def\idrm#1{\ensuremath{\mathrm{#1}}}

\def\idcal#1{\ensuremath{\mathcal{#1}}}  % Use with capital letter args only

\def\hmod{\mskip-\medmuskip \mkern5mu
  \mathbin{\rm mod'}  \penalty900  \mkern2.5mu
  \mskip-\medmuskip}

\definecolor{airforceblue}{rgb}{0.36, 0.54, 0.66}
\definecolor{cornellred}{rgb}{0.7, 0.11, 0.11}
\definecolor{indiagreen}{rgb}{0.07, 0.53, 0.03}
\definecolor{americablue}{rgb}{0.1, 0.49, 0.97}
\definecolor{azureblue}{rgb}{0.0, 0.5, 1.0}

\newtheorem{theorem}{Theorem}
\newtheorem{lemma}{Lemma}

\newtheorem{fact}{Fact}
\newtheorem{definition}{Definition}

\newtheorem{example}{Example}

\newcommand{\eat}[1]{}
\newcommand{\eatConstruction}[1]{}
\let\oldnl\nl% Store \nl in \oldnl
\newcommand{\nonl}{\renewcommand{\nl}{\let\nl\oldnl}}% Remove line number for one line
\newcommand\allbold[1]{{\boldmath\textbf{#1}}}

\title{FastCSA: A Fast Compressed Suffix Array Using High-Order Entropy Space}

\author{
Hongwei Huo$^1$$^{\ast}$,
Yongze Yu$^1$,
and Jeffrey Scott Vitter$^2$\thanks{Corresponding author}
\\[4pt]
$^1$Xidian University, China \\
\quad \url{hwhuo@mail.xidian.edu.cn} ; \url{uuz163@stu.xidian.edu.cn} \\
$^2$Tulane University and the University of Mississippi, USA \\
\quad \url{jeffvitter@gmail.com}
}

\begin{document}
\maketitle

\begin{abstract}

The compressed suffix array (CSA) (Grossi and Vitter \cite{GV2000}) was introduced
in the late 1990s as a theoretical breakthrough in full-text indexing, followed
by wavelet trees introduced in \cite{GGV2003,GGV2005,Vitter2025} that
encode the CSA sublists based upon context statistics to achieve asymptotically 
optimal high-order entropy space bound.
Wavelet trees have remained a standard building block for compressed text indexes over
the past two decades, with applications spanning information retrieval, biological sequence analysis, and labeled property multidigraph indexing.
This paper explores fast CSA indexing without wavelet trees while retaining competitive space efficiency.
We propose HEF, a new code designed to capture patterns in the increment sequences
of normalized sublists and sublist blocks, paired with complementary block-level encodings
to adapt to heterogeneous block-scale patterns.
We present FastCSA, a compressed suffix array data structure that removes
the logarithmic factor in the second-order space term in GeCSA \cite{HLV2023} and improves
the $\idcal{O}(t \log\log \sigma)$ second-order term of Sadakane's CSA \cite{NM2007}.
For a text string $\idcal{T}$ of $t$ symbols drawn from an alphabet $\Sigma$ of size $\sigma \leq t$,
FastCSA uses $t \idcal{H}_k(\idcal{T}) + 3 t + o(t)$ bits for all $k \leq \alpha \log_\sigma t - 1$
for some constant $0 < \alpha < 1$,
where $\idcal{H}_{k}(\idcal{T})$ is the $k$th-order empirical entropy of $\idcal{T}$.
Theoretically we incur a second-order $\Theta(t)$ term in the space bound that can be avoided 
by using wavelet trees, but in practice we get very good compression. 
Experiments on general texts, highly repetitive data, and large WikiText corpora show
that FastCSA delivers competitive space consumption and substantially faster retrieval
than state-of-the-art indexes, often achieving several times to an order-of-magnitude speedup,
particularly on repetitive texts. The FastCSA source code is publicly available.

\end{abstract}


\maketitle

\section{Introduction}
\label{sec:intro}

Compressed full-text indexes~\cite{NM2007} represent a pivotal advancement in information retrieval,
designed to address the inherent trade-off between an index's space efficiency and query speed.
Unlike traditional indexes (such as suffix trees \cite{Weiner1973,Mccreight1976, Ukkonen1995}
and suffix arrays (\id{SA})~\cite{MM1993}) that prioritize fast queries but consume
excessive memory, compressed full-text indexes rely on theoretical breakthroughs \cite{GV2000,FM2000}
to reduce storage overhead --- often to near the size of the original text --- while
still enabling efficient retrievals.
This makes them indispensable for processing large-scale datasets, from the biological sequencing data \cite{HLWV2022,GHH2025}
to the large-scale social networks, modeled as labeled property multidigraphs \cite{HYHV2025},
where text data storage constraints and fast queries are really critical.

The goal of compressed full-text indexing is to design space-efficient data structures (or indexes)
for fast pattern matching.
Given a text string $\idcal{T}[1, t]$ of length $t$ over an alphabet $\Sigma$ of size $\sigma$,
and a pattern \(\mathcal{P}[1, m]\) where \(\mathcal{P}[i] \in \Sigma\),
the full-text indexing seeks to represent $\idcal{T}$ in succinct space while efficiently
supporting the following fundamental pattern matching queries.

\begin{enumerate}
\item \underline{Count} the number $\id{occ}$ of occurrences of $\idcal{P}$ in $\idcal{T}$;
\item \underline{Locate} the~$\id{occ}$ positions in~$\idcal{T}$ where~$\idcal{P}$ occurs; and
\item \underline{Extract} the length-$\ell$ substring $\idcal{T}[\id{start},\id{start} + \ell-1]$
that starts at text position~$\id{start}$.
\end{enumerate}

Following the initial theoretical breakthroughs \cite{GV2000,FM2000,GGV2003,FM2005,GV2005,GGV2005},
numerous improved compressed text indexes have been developed in theory and/or in practice~\cite{Sadakane2000,HonLS2003,GGV2005,FGGV2006,Sadakane2000,FM2001,FM2001b,Sadakane2003,MN2005, MN2007,Sadakane2007,FMMN2007,HSV2010,MNSV2010,GVX2011,BHMR2011,BCNN2012,gbmp2014sea,KKP2014,BN2014,BN2015,
HCVN2014,HCZV2015,GNP2015,MNN2020,GP2014,GMP2017,GKK2019,NP2019,OV2014,GNP2020,HCGV2021,Navarro2021b,
HLWV2022,HLV2023,HV2026,HHLV2025,GHH2025,Vitter2025,PGMV2025,PGGV2025,NP2019,GNP2020,Navarro2021b,LLH2022,GMR2022,BCL2024,CHHV2021,HHV2024,HHYV2024}.
In these indexes, compressed suffix arrays (CSA)~\cite{GV2000,GGV2003,GV2005,GGV2005,Sadakane2000,Sadakane2003} and FM-Index~\cite{FM2000,FM2005} are the two primary paradigms employed for modern text indexing.
Some compressed indexes are \emph{self-indexes} in that the data structure itself encodes the original text,
enabling quick retrieval of any portion.
Consequently, the original text is not needed and can be discarded.

\subsection{Related Work}
\label{sec:relatedwork}

Many practical compressed or sucinct text indexes
have been developed for the CSA \cite{Sadakane2003,FGGV2006,MNSV2010,HCVN2014,HLV2023,HYHV2025}.
For example,
Sadakane \cite{Sadakane2000,Sadakane2002,Sadakane2003} modified the CSA \cite{GV2000} to be a self index
and developed the early implementation of the CSA, called as Sada-CSA.
Sadakane's index uses $\frac{1}{\epsilon} t \idcal{H}_0(\idcal{T}) + \idcal{O}(t \log \log \sigma) + \sigma \log \sigma$
bits of space covering a hierarchical GV-CSA structure \cite{GV2000} without the text,
for any fixed $0 < \epsilon \leq 1$, where $\idcal{H}_0(\idcal{T}) \leq \log \sigma $ is the order-0 entropy of the text.
Navarro and M\"akinen \cite{NM2007} gave a new analysis of Sadakane's data structure and
showed that the data structure requires $ t \idcal{H}_{k}(\idcal{T}) + \idcal{O}(t \log\log \sigma)$ bits
of space and can locate the $\id{occ}$ positions in $\idcal{T}$ of any substring $\idcal{P}$
of the text in
$\idcal{O}\bigl( |\idcal{P}| \log t + (\log^{1+\epsilon} t) / \log \sigma \bigr)$ time
and retrieve a part of the text of length $\ell$ in
$\idcal{O}\bigl( \ell + (\log^{1+\epsilon} t) / \log \sigma \bigr)$ time,
where $\idcal{H}_k(\idcal{T}) \leq \log \sigma$ is the $k$th-order  empirical entropy of $\idcal{T}$.
M\"akinen et al. \cite{MNSV2010} proposed the CSA-based index RLCSA for solving the highly repetitive
collection indexing problems.
Gog, Moffat, and Petri~\cite{GMP2017} developed an implementation of the CSA to support
large alphabets up to the millions for counting.
Recently, Huo, Long and Vitter \cite{HLV2023} introduced a new run-length $\delta$ code
to encode neighboring differential value sequence of the neighbor function $\Psi$~\cite{GV2000},
implemented as GeCSA.
GeCSA uses $ t \idcal{H}_{k}(\idcal{T}) + 2 t \log(\idcal{H}_{k}(\idcal{T}) + 2) + t + o(t)$ bits of space
and can locate the $\id{occ}$ occurrences of any substring $\idcal{P}$ of the text
in $\idcal{O}(|\idcal{P}| \log t + \id{occ} \log^{1+\epsilon} t)$ time and
extract the length-$\ell$ substring of the text in
$\idcal{O}\bigl(\ell \ (\log \sigma + \log^{\epsilon} t) + {\log^{1+\epsilon} t}\bigr)$ time
for any fixed $\epsilon > 0$.
Very recently, Cobas, Gagie, and Navarro \cite{CGN2025} introduced the $\id{sr}\emph{-}\id{csa}$ index for counting and locating for highly repetitive datasets.
$\id{sr}\emph{-}\id{csa}$ adapted the Sadakane's CSA implementation, complemented by subsampling of text positions.
$\id{sr}\emph{-}\id{csa}$ uses
$r \cdot \bigl( (2 \log (t/r) + \log \sigma) (1 + \epsilon) + \idcal{O}((\log t)/B) + \idcal{O}(1) \bigr)
+ \min(r, 2\lceil t/(s+1)\rceil) \cdot 2 \log t$ bits for any constant $\epsilon, B > 0$
and finds all the $\id{occ}$ occurrences of $\idcal{P}$ in $\idcal{T}$ in time
$\idcal{O}\bigl( m (\log r + B) + \id{occ}( s \, (\log r + B) + \log t) \bigr)$ (Theorem 4.6 \cite{CGN2025}),
where $r$ is the number of $\Psi$-run, $B$ is sampling size on $\Psi$, and $s$ is the number
of sampled text positions.

\subsection{Our Results}
\label{sec:ourresults}

Grossi and Vitter  introduced the concept of  (normalized) sublists of the compressed suffix array \cite{GV2000}.  Grossi,  Gupta, and Vitter
 introduced the powerful and elegant wavelet tree \cite{GGV2003,GGV2005,Vitter2025} to encode the normalized
sublists based upon context statistics.
It removes redundancy among sublists for a given context and achieves coding lengths that
approach the asymptotically optimal high-order entropy bound.
%In the era of big data, developing entropy-space self-indexes that achieve fast query performance
%both in theory and in practice has long been a critical challenge.
In this paper, we propose FastCSA, a novel data structure for the compressed suffix array
implementation that achieves high-order entropy space and supports fast retrieval
in practice that  avoids the use of wavelet trees.
Unlike previous CSA practical implementations, which compress the $\Sigma$ list~\cite{GV2000}
of the CSA, we instead compress the normalized sublists \cite{GGV2003,GGV2005} (defined in Section~\ref{sec:normalizationsublist}).
In contrast to the $\Sigma$ list, the normalized sublists have a smaller element value range often with consecutive values
(see the $Z_{\Psi}$ column in Table~\ref{tab:psi}), enabling better compression.

Our goal is to maximize CSA query speed and still achieve competitive space efficiency.
Unlike prevailing indexing schemes
that rely on wavelet trees — a dominant component adopted in text indexing over the past two decades —
OptCSA avoids wavelet-tree-based encoding entirely.  Instead, we design novel time-efficient data structures
that compress normalized sublists to the $k$th-order entropy space bound while supporting
constant-time element access within individual sublists.

We term an increment-$1$ pattern an \emph{increment sequence} (IS).
For such a sequence, the difference between consecutive elements equals $1$ for all $i$,
as expressed
by $\idrm{IS}[i+1] - \idrm{IS}[i] = 1$.
For example, sequence $\langle 3, 4, 10, 14, 15, 16\rangle$ yields a count of $3$ ISs.
Below we summarize the novel contributions in this paper:

\begin{enumerate}[(1)]
  \item We introduce HEF, a novel code that effectively captures increment sequence patterns in
        the normalized sublists and sublist blocks. We also introduce multiple complementary encodings,
        including block-level HEF encoding for capturing block-scale  increment sequence features
        and heterogeneous patterns.
        The complementary design of the combined encoding scheme  enables FastCSA to
        adapt to a wide range of text distributions, covering both general texts and
        highly repetitive texts.

  \item For a text string $\idcal{T}$ of $t$ symbols drawn from an alphabet $\Sigma$ of size $\sigma$,
        we propose FastCSA, a novel data structure for the compressed suffix array implementation
        that improves prior CSA implementation \cite{HLV2023} by eliminating the logarithmic factor
        in the second-order term in the space bound, resulting in a tighter and more concise representation.
        We also improve the second-order term $\idcal{O}(t \log\log \sigma)$ in the space bound of Sadakane's CSA implementation \cite{NM2007}.
        FastCSA uses
        $t \idcal{H}_k(\idcal{T}) + 3 t + o(t)$  bits of space for all $k$ satisfying $k \leq \alpha \log_\sigma t - 1$
        for some constant $0 < \alpha < 1$,
        where $\idcal{H}_{k}(\idcal{T})$ denotes the $k$th-order empirical entropy of~$\idcal{T}$.
        Note that theoretically we incur a second-order $\Theta(t)$ term in the space bound that can be avoided by using wavelet trees,    but in practice we get very good compression.

 \item
        For the given index range in the suffix array $\id{SA}$ of pattern~$\idcal{P}$, we can answer
        a locate query and find the $\id{occ}$ occurrences of~$\idcal{P}$ in $\idcal{T}$
        in $\idcal{O}(\id{occ} \log^{1+\epsilon} t)$ time, and retrieve length-$\ell$ text substring $\idcal{T}[\id{start}, \id{start} + \ell-1]$ from a given text position $\id{start}$
        in $\idcal{O}(\ell + \log^{1+\epsilon} t )$ time, for $\epsilon > 0$.
        In addition,  we propose a linear-time construction algorithm for FastCSA  using $\idcal{O}(t \log t)$ bits of space.

  \item Extensive experiments conducted on general texts, highly repetitive datasets and large-scale
        real-world WikiText data demonstrate overall that FastCSA achieves faster retrieval time
        while maintaining competitive space usage compared with the state-of-the-art indexing approaches,
        generally several times to an order-of-magnitude speedup in retrieval, especially on the repetitive texts.
        The source code for FastCSA is available \href{https://github.com/Hongweihuo-Lab/FastCSA}{online}.
\end{enumerate}

\section{Basic Concepts and Preliminaries}
\label{sec:concepts}

\subsection{Basic Concepts}

\begin{definition}[empirical entropy \cite{Shannon1948,Manzini2001}]
\label{def:nh}
Let $\idcal{T}$ be a text string of length $t$ over an alphabet~$\Sigma = \{0, 1, \dots, \sigma - 1\}$ of size $\sigma$.
The 0th-order empirical entropy \cite{Shannon1948} of $\idcal{T}$ is defined as
$$
  \idcal{H}_{0}(\idcal{T}) = \frac{1}{t} \sum_{\omega \in \Sigma}t_\omega \log\frac{t}{t_\omega}
$$
where~$t_\omega$ is the number of occurrences in $\idcal{T}$ of symbol $\omega \in \Sigma$.
The $k$th-order empirical entropy \cite{Manzini2001} of $\idcal{T}$ is defined as
$$
  \idcal{H}_{k}(\idcal{T})= \frac{1}{t} \sum_{\mathsf{x} \in \Sigma^k}  t_{\mathsf{x}}  \, \idcal{H}_0(\idcal{T}_\mathsf{x})
$$
where $\mathsf{x} \in \Sigma^k$ designates a string of length~$k $ and $\idcal{T}_\mathsf{x}$ denotes the string of length~$t_{\mathsf{x}} $
formed by taking the symbol immediately preceding each occurrence of~$\mathsf{x}$
in $\idcal{T}$ and concatenating the symbols together.
\end{definition}

\begin{definition}[rank and select]
\label{def:rankselect}
Let $\idcal{B}[1, m]$ be a bit array of length $m$ and let bit $b \in \{0, 1\}$.  We define the rank and select operations as follows:
\begin{itemize}
\item $\id{rank}_b(\idcal{B}, i)$: return the number of occurrences of bit $b$ in $\idcal{B}[1, i]$
      for any $1 \leq i \leq m$;

\item $\id{select}_b(\idcal{B}, j)$: return the position in $\idcal{B}$ of the $j$th occurrence
      of bit $b$ for any $1 \leq j \leq \mathsf{rank}_b(\idcal{B}, m)$.
\end{itemize}
\end{definition}

\begin{fact}[\cite{HHV2024,HHYV2024}]
\label{RRR}
The RRR indexable dictionary~\cite{RRR2007} stores a conceptual bit array $\idcal{B}[1, m]$ containing $n$~1s in
$\log {m \choose n} + o(n) + \idcal{O}(\log \log m)$ bits so that the operations $\id{rank}_1(\idcal{B}, i)$, $\id{rank}_0(\idcal{B}, i)$
and $\id{select}_1(\idcal{B}, j)$ can be performed in $\idcal{O}(1)$~time.
Corollary 3 in \cite{HHV2024,HHYV2024} shows that we always have
$\log {m \choose n}  \leq  n \log(m/n) + (m-n) \log\bigl(m/(m-n) \bigr)$.

\end{fact}

\subsection{Suffix arrays}
\label{sec:sa}

We let suffix array ($\id{SA}$)~\cite{MM1993} denote the permutation of
the suffixes of~$\idcal{T}=\idcal{T}[1, t]$ in lexicographic order; that is, $\id{SA}[i] = j$ means
that the $i$th smallest suffix in lexicographic order begins at position~$j$ in text~$\idcal{T}$.
We use $\id{SA}^{-1}$ to denote the  inverse of the suffix array~$\id{SA}$;  that is,
$\id{SA}^{-1} [\id{SA}[i] ] = i$.
We use $\idcal{T}[i, j]$ to denote the substring of $\idcal{T}$
consisting of the symbols $\idcal{T}[i]\idcal{T}[i+1]\ldots \idcal{T}[j]$,
namely, the concatenation of the symbols in $\idcal{T}$ at positions $i, i + 1, \ldots, j$.
A prefix of $\idcal{T}$ is a substring of the form~$\idcal{T}[1, i]$,
and a suffix is a substring of the form $\idcal{T}[j, t]$.

\section{High-Order Entropy Compression For Text Indexing}
\label{sec:textindex}

In this section, we introduce a novel text self-indexing structure by exploiting distinct patterns
in data redundancy that achieves the \mbox{high-order} entropy-space bound.
We first introduce the concept of normalization sublists in Section~\ref{sec:normalizationsublist}.
Then we introduce a new $\mathsf{HEF}$ code in Section \ref{sec:hef} and a $\mathsf{MIX}$ code
in Section \ref{sec:mix}. We present the analysis of the space occupancy
in Section \ref{sec:spaceusage}.

\subsection{Normalization Sublists}
\label{sec:normalizationsublist}
%Let $\idcal{T} = \idcal{T}[1, t]$ denote a text string of~$t$ symbols from alphabet~$\Sigma$
%of size~$\sigma \leq t$.
We assume that the text $\idcal{T}$ ends with a special symbol~$\mathsf{\#}$ that lexicographically precedes
all other symbols in $\idcal{T}$.
We regard the text string $\idcal{T}$ as cyclic to handle border situations properly.
So in Table~\ref{tab:psi}, we pad two symbols $\mathsf{ak}$ at the end of $k$-context
corresponding to the suffix $\mathsf{\#}$ with rank $1$, and we pad one symbol $\mathsf{a}$
at the end of $k$-context corresponding to the suffix $\mathsf{k\#}$ with rank $20$.
The lexicographic order of the $t$ suffixes $\idcal{T}[j,t]$ for $1 \leq j \leq t$  of text~\idcal{T}
creates a partition of the indices~$[1, t]$ into lists, based upon the first symbol of the suffix (its context),
and we can further subdivide the lists into sublists based upon longer contexts \cite{GGV2003}, described below.
We exploit several properties of $\Psi$ \cite{GV2005,GGV2005,HHYV2024} in our approach, as described in this section.

Consider the neighbor function~$\Psi$ that,
given a suffix $\idcal{T}[\id{SA}[i],t]$ with its rank (i.e., position) $i$ in the suffix array~$\id{SA}$,
points to the index in~$\id{SA}$ of the suffix $\idcal{T}[(\id{SA}[i]+1) \hmod t, t]$.\footnote{\ Since we
 index the text array~$\idcal{T}$ as $[1,t]$ rather than $[0, t-1]$,
for convenience we use a modified ``mod'' function $\hmod$:  We define $i \hmod t$ to mean $\bigl( (i-1) \bmod t\bigr) + 1$,
which returns an integer value between 1 and $t$.
The only difference between $\hmod$ and $\bmod$ is that $i \hmod t$ returns~$t$ iff $i \bmod t$ returns~0.}
Then $\Psi$ is also a permutation of $[1, n]$, implying that $\Psi$ and $\id{SA}$ are in one-to-one correspondence.
This allow us to walk forward on $\Psi$ from a text position $\id{SA}[i]$ to reach
its neighbor position $\id{SA}[j]$ such that $\id{SA}[j] =  \id{SA}[i] + 1 \hmod t$.
It is defined more formally~as
 $\Psi(i) = \id{SA}^{-1}[(\id{SA}[i] + 1) \hmod t]$.

We conceptually partition~$\Psi$ into context lists according to context $\omega \in \Sigma$.
The context~$\omega$ of~$\Psi(i)$ is defined as the symbol
$\idcal{T} [\id{SA}[i]]$ that begins the suffix starting in position~$\id{SA}[i]$.
We denote a $j$-context as a length-$j$ string.
%$\Psi$ then corresponds to a permutation of $[1,n]$, where $\Psi(i)$ stores the position
%of $\id{SA}[i]+1$ in the suffix array $\id{SA}$.
%This allows us to virtually advance forward in $\idcal{T}$ via the suffix array:
%if $\id{SA}[i]$ points to $\idcal{T}[j]$, then $\id{SA}[\Psi(i)]$ points to $\idcal{T}[j+1]$.

\begin{table}[t]%@{}*{34}{C}@{} {0.48\textwidth}
\caption{The neighbor function $\Psi$ for
text $\idcal{T}$ = akakahahakakahaaakaakahak\# of length $t = 26$
and its partitions according to contexts $\omega \in\Sigma$.
Each context list is then divided into sublists using $k$-context~$\mathsf{x} \in \Sigma^k$
in lexicographical order for $k = 2$.
The increasing subsequences of $\Psi$ are alternatingly unshaded and shaded
by context~$\omega$ and then by $k$-context $\mathsf{x}$ for each context list.
The $Z_{\Psi}$ column is the normalized sequence, defined as $Z_{\Psi}(i) = \Psi(i) - \#\mathsf{x}$,
where $\# \mathsf{x}$ is the number of entries prior to~$\mathsf{x}$. }
\label{tab:psi}
\centering
\small
\begin{tabularx}{0.78\textwidth}{
  p{16pt}<{\raggedright} | p{26pt}<{\centering} | p{26pt}<{\centering} | p{26pt}<{\centering}
  | p{26pt}<{\centering} | p{26pt}<{\centering} | p{10pt}<{\raggedleft}@{}*{25}{C}@{}}
\hline \rule{0em}{1.0em}
\allbold{$i$} &\multicolumn{1}{c|}{\allbold{$\id{\idcal{T}}$}}
              &\multicolumn{1}{c|}{\allbold{$\id{SA}$}}
              &\multicolumn{1}{c|}{\allbold{$\id{SA^{-1}}$}}
              &\multicolumn{1}{c|}{\allbold{$\Psi$}}
              &\multicolumn{1}{c|}{\allbold{$Z_{\Psi}$}}
              &\multicolumn{26}{c}{\allbold{$\id{\idcal{T}}[\id{SA}(i),t]$}}
              \\ \hline \rule{0em}{1.2em}
1  &a &26 &15 &15 & 7
   &\# \, &\cellcolor{gray!25}a &\cellcolor{gray!25}k &
    \\ \cline{2-6}\rule{0em}{1em}
2  &k &15 &26 &3 & 2
   &\cellcolor{gray!50}a\; &a &a &k
   &a&a&k&a&h&a&k&\#
   \\ \cline{2-6} \rule{0em}{1em}
3  &a &16 &12 &10 & 2
   &\cellcolor{gray!50}a\; &\cellcolor{gray!25}a &\cellcolor{gray!25}k &a
   &a&k&a&h&a&k&\#
   \\ \cline{2-6} \rule{0em}{1em}
4  &k &19 &23 &13 & 5
   &\cellcolor{gray!50}a\; &\cellcolor{gray!25}a &\cellcolor{gray!25}k &a
   &h&a&k&\#
   \\ \cline{2-6} \rule{0em}{1em}
5  &a &13 &6 &16 & 1
   &\cellcolor{gray!50}a\; &h &a &a
   &a&k&a&a&k&a&h&a&k&\#
   \\ \cline{2-6} \rule{0em}{1em}
6  &h &5 &17 &17 & 2
   &\cellcolor{gray!50}a\; &h &a &h
   &a&k&a&k&a&h&a&a&a&k&a&a&k&a&h&a&k&\#
   \\ \cline{2-6} \rule{0em}{1em}
7  &a &22 &8 &18 & 3
   &\cellcolor{gray!50}a\; &h &a &k
   &\# &
   \\ \cline{2-6} \rule{0em}{1em}
8  &h &7 &19 &19 & 4
   &\cellcolor{gray!50}a\; &h &a &k
   &a&k&a&h&a&a&a&k&a&a&k&a&h&a&k&\#
   \\ \cline{2-6} \rule{0em}{1em}
9  &a &24 &14 &20 & 1
   &\cellcolor{gray!50}a\; &\cellcolor{gray!25}k &\cellcolor{gray!25}\#
   \\ \cline{2-6} \rule{0em}{1em}
10 &k &17 &25 &21 & 1
   &\cellcolor{gray!50}a\; &k &a &a
   &k&a&h&a&k&\#
   \\ \cline{2-6} \rule{0em}{1em}
11 &a &11 &11 &22 & 2
   &\cellcolor{gray!50}a\; &k &a &h
   &a&a&a&k&a&a&k&a&h&a&k&\#
   \\ \cline{2-6} \rule{0em}{1em}
12 &k &3 &22 &23 & 3
   &\cellcolor{gray!50}a\; &k &a &h
   &a&h&a&k&a&k&a&h&a&a&a&k&a&a&k&a&h&a&k&\#
   \\ \cline{2-6} \rule{0em}{1em}
13 &a &20 &5 &24 & 4
   &\cellcolor{gray!50}a\; &k &a &h
   &a&k&\#
   \\ \cline{2-6} \rule{0em}{1em}
14 &h &9 &16 &25 & 5
   &\cellcolor{gray!50}a\; &k &a &k
   &a&h&a&a&a&k&a&a&k&a&h&a&k&\#
   \\ \cline{2-6} \rule{0em}{1em}
15 &a &1 &2 &26 & 6
   &\cellcolor{gray!50}a\; &k &a &k
   &a&h&a&h&a&k&a&k&a&h&a&a&a&k&a&a&k&a&h&a&k&\#
   \\ \cline{2-6} \rule{0em}{1em}
16 &a &14 &3 &2 & 1
   &h\; &a &a &a
   &k&a&a&k&a&h&a&k&\#
   \\ \cline{2-6} \rule{0em}{1em}
17 &a &6  &10 &8 & 4
   &h\; &\cellcolor{gray!25}a &\cellcolor{gray!25}h &a
   &k&a&k&a&h&a&a&a&k&a&a&k&a&h&a&k&\#
   \\ \cline{2-6} \rule{0em}{1em}
18 &k &23 &21 &9 & 1
   &h\; &a &k &\#
   \\ \cline{2-6} \rule{0em}{1em}
19 &a &8 &4 &14 & 6
   &h\; &a &k &a
   &k&a&h&a&a&a&k&a&a&k&a&h&a&k&\#
   \\ \cline{2-6} \rule{0em}{1em}
20 &a &25 &13 &1 & 1
   &\cellcolor{gray!50}k\; &\# & a
   \\ \cline{2-6} \rule{0em}{1em}
21 &k &18 &24 &4 & 3
   &\cellcolor{gray!50}k\; &\cellcolor{gray!25}a &\cellcolor{gray!25}a &k
   &a&h&a&k&\#
   \\ \cline{2-6} \rule{0em}{1em}
22 &a &12 &7 &5 & 1
   &\cellcolor{gray!50}k\; &a &h &a
   &a&a&k&a&a&k&a&h&a&k&\#
   \\ \cline{2-6} \rule{0em}{1em}
23 &h &4 &18 &6 & 2
   &\cellcolor{gray!50}k\; &a &h &a
   &h&a&k&a&k&a&h&a&a&a&k&a&a&k&a&h&a&k&\#
   \\ \cline{2-6} \rule{0em}{1em}
24 &a &21 &9 &7 & 3
   &\cellcolor{gray!50}k\; &a &h &a
   &k&\#
   \\ \cline{2-6} \rule{0em}{1em}
25 &k &10 &20 &11 & 3
   &\cellcolor{gray!50}k\; &\cellcolor{gray!25}a &\cellcolor{gray!25}k &a
   &h&a&a&a&k&a&a&k&a&h&a&k&\#
   \\ \cline{2-6} \rule{0em}{1em}
26 &\# &2 &1 &12 & 4
   &\cellcolor{gray!50}k\; &\cellcolor{gray!25}a &\cellcolor{gray!25}k &a
   &h&a&h&a&k&a&k&a&h&a&a&a&k&a&a&k&a&h&a&k&\#
   \\ \hline
\end{tabularx}
\end{table}

The neighbor function $\Psi$ is piecewise increasing.
Table~\ref{tab:psi} illustrates the neighbor function $\Psi$
for text ~$\idcal{T}$ =  akakahahakakahaaakaakahak\# of length $t = 26$
and its partition of the suffixes of~$\idcal{T}$ by context $\omega$ (i.e., $\mathsf{\#}$, $\mathsf{a}$, $\mathsf{h}$,
$\mathsf{k}$) in lexicographical order.
For instance, sequence $\langle 2,8,9,14 \rangle$ of $\Psi$ for context~$\omega = \mathsf{h}$
forms an increasing sequence, called $\omega$'s context list.

For a given~$k$ (specified in Lemma \ref{lem:aux}), we further partition each $\omega$'s context list
into sublists $\langle \omega,\mathsf{x} \rangle$ according to $k$-context~$\mathsf{x} \in \Sigma^{k}$.
The entries in each sublist also form an increasing sequence; see Table~\ref{tab:psi}.
The increasing subsequences of $\Psi$ are alternatingly unshaded and shaded
by context~$\omega$ and then by $k$-context $\mathsf{x}$ for each context list in Table~\ref{tab:psi}.
Here $k$-context~$\mathsf{x}$ of~$\Psi$ denotes the $k$-symbol prefix of
suffix $\idcal{T}[\id{SA}[\Psi(i)],t]$ starting at position $\id{SA}[\Psi(i)]$.

Let $\mathsf{x}'$ denote all the $k$-contexts smaller than $k$-context $\mathsf{x}$
in lexicographic order in $\idcal{T}$.
Then all the entries of $\Psi$ corresponding to the suffixes with prefix \mbox{$k$-context} $\mathsf{x}'$
create an index range of contiguous values in the suffix array, say $[1, r_\id{\mathsf{x}'}]$.
A key property of sublists is that the collection of sublist entries of $\Psi$ corresponding to
a given $k$-context~$\mathsf{x}$ form an index range of contiguous values in the suffix array,
say $[l_{\mathsf{x}}, r_{\mathsf{x}}]$; see Table~\ref{tab:psi}.
This range $[1, r_\id{\mathsf{x}'}]$  must immediately precede the range $[l_{\mathsf{x}}, r_{\mathsf{x}}]$.
That is, $l_{\mathsf{x}} = r_\id{\mathsf{x}'} + 1$.
For example, $k$-contexts $\mathsf{x}' = \mathsf{\# a}$, $\mathsf{aa}$, $\mathsf{ah}$ are lexicographically
smaller than \mbox{$k$-context} $\mathsf{x} = \mathsf{ak}$, and
the entries of $\Psi$ for all suffixes with the prefix $\mathsf{x}'$
create the index range $[1,8]$ and the entries of $\Psi$ for all suffixes with prefix $\mathsf{x}$
create the index range $[9,15]$ in $\id{SA}$.
Moreover,
the index range  of contiguous values in $\id{SA}$ corresponding to the suffixes with prefix $k$-context~$\mathsf{x}$
consists exactly of the entries in sublists $\langle \omega,\mathsf{x} \rangle$ for
all nonempty $\omega \in \Sigma$.
That is, $\bigcup_{\omega\in \Sigma} \langle \omega,\mathsf{x} \rangle = [l_{\mathsf{x}}, r_{\mathsf{x}}]$.
In the example of Table~\ref{tab:psi},
for $\mathsf{x} = \mathsf{ak}$ and $\omega = \mathsf{\#}, \mathsf{a}, \mathsf{h}, \mathsf{k}$,
we have
$\langle \mathsf{\#}, \mathsf{ak} \rangle = \langle 15 \rangle$,
$\langle \mathsf{a}, \mathsf{ak} \rangle = \langle 10,13 \rangle$,
$\langle \mathsf{h}, \mathsf{ak} \rangle = \langle 9,14 \rangle$,
$\langle \mathsf{k}, \mathsf{ak} \rangle = \langle 11,12 \rangle$.
Then, $\bigcup_{\omega \in \Sigma} \langle \omega,\mathsf{x} \rangle = [9, 15]$.

We let~$t_{\mathsf{x}}$ denote the number of entries in sublists $\langle \omega,\mathsf{x} \rangle$
for all nonempty contexts $\omega$ for a given $k$-context~$\mathsf{x}$, and let
$\# \mathsf{x} = \sum_{\mathsf{x}'<\mathsf{x}} t_{\mathsf{x}'}$
be the number of all entries whose $k$-context lexicographically precedes~$\mathsf{x}$.
That is, $\# \mathsf{x}$ is the number of entries prior to~$\mathsf{x}$.
Using the above property, we normalize $\Psi(i)$ in each sublist $\langle \omega,\mathsf{x} \rangle$
for $k$-context~$\mathsf{x}$ by \mbox{$Z_{\Psi}(i) = \Psi(i)- \# \mathsf{x}$} as done in \cite{GGV2003,GGV2005}.
Each sublist $\langle \omega,\mathsf{x} \rangle$ is still increasing; see Table~\ref{tab:psi}.
For a given $k$-context~$\mathsf{x}$, the combined normalized entries of $Z_{\Psi}$
in the sublist $\langle \omega,\mathsf{x} \rangle$ create still an increasing sequence
and form a contiguous range of $[1,t_{\mathsf{x}}]$.
For example, consider a $k$-context~$\mathsf{x}  = \mathsf{ak}$ and $\# \mathsf{x} = 8$.
After the normalization, the entries in sublists
$\langle 15 \rangle$, $\langle 10,13 \rangle$, $\langle 9,14 \rangle$, and $\langle 11,12 \rangle$
become $\langle 7 \rangle$, $\langle 2,5 \rangle$, $\langle 1,6 \rangle$, and $\langle 3,4 \rangle$, respectively.
Collectively, these entries form a contiguous range of $[1,t_{\mathsf{x}}] = [1,7]$.

\subsection{Sublist Encoding}
\label{sec:sublistencoding}

In this section, we introduce two compression methods for combined normalized sublists
(hereinafter referred to as sublists),
one dubbed the $\mathsf{HEF}$ code described in Section \ref{sec:hef} and
the other the $\mathsf{MIX}$ code described in Section \ref{sec:mix}.

\subsubsection{Heads-Elias-Fano Code (HEF)}
\label{sec:hef}

We let $Z = \langle z_1, z_2, \ldots, z_{t_{\omega,\mathsf{x}}} \rangle$ denote
sublist $\langle \omega, \mathsf{x} \rangle$ of size $t_{\omega,\mathsf{x}}$.
From the analysis in Section \ref{sec:normalizationsublist} and empirical observation
in column $5$ of Table \ref{tab:textstatic} in experimental section, a sublist $Z$ often
consists of patterns like the IS pattern as building blocks.
We consider using the $\idrm{IS}$ as a basis to design efficient encoding for the sublist.
Let $\idrm{IS}_j$ denote the $j$th increment sequence in a sublist;
$e_j$ is the first entry (head) of the $\idrm{IS}_j$ and $\ell_j$ is its length.
We use a sequence of pairs
$\langle (e_1,\ell_1), (e_2,\ell_2), \ldots, (e_{p_{\omega,\mathsf{x}}},\ell_{p_{\omega,\mathsf{x}}}) \rangle$
to represent the sublist, where $p_{\omega,\mathsf{x}}$ is the number of ISs in $Z$.
For efficient access of the entries in the sublist, we use cumulative number of entries
up to $\idrm{IS}_j$ to replace the number of entries $\ell_j$ in $\idrm{IS}_j$, and
use $(e_j, s_j) = (e_j, \sum_{k=1}^{j} \ell_k)$
rather than $(e_j, \ell_j)$ to represent $\idrm{IS}_j$, $1 \leq j \leq p_{\omega,\mathsf{x}}$.
The $s_j$-component of the pairs marks the ending position of the $j$th $\idrm{IS}_j$ in the sublist.

We denote the sequence formed by $e$-component of the pairs in order as
$Z_e = \langle e_1, e_2, \ldots, e_{p_{\omega,\mathsf{x}}} \rangle$, and the sequence formed by $s$-component
of the pairs as $Z_s = \langle s_1, s_2, \ldots, s_{p_{\omega,\mathsf{x}}} \rangle$.
Obviously, $Z_e$ and $Z_s$ are monotonically increasing sequences.
We use Elias-Fano code (EF) \cite{Fano1971,Elias1974} to encode $Z_e$ with $\ell_e = \lfloor \log (e_{p_{\omega,\mathsf{x}}}/ p_{\omega,\mathsf{x}}) \rfloor$ bits for the lower bits of each entry in binary in $Z_e$.
The lower bit sequence consists of  $p_{\omega,\mathsf{x}} \times \ell_e$ bits
and is formed by concatenating the lower $\ell_e$ bits of all the $p_{\omega,\mathsf{x}}$ entries, denoted as $\id{eLowBits}$.
The higher bit sequence is a unary-coded gap sequence. It is formed by concatenating the unary codes
of all gaps of the higher bits of all the entries in binary in $Z_e$, denoted as $\id{eHighBits}$.
How do we access $Z_e[j]$ when it is encoded?
We can get the lower bits of $Z_e[j]$ by taking $\ell_e$ bits from $\id{eLowBits}$ starting
at position $(j-1)\times \ell_e + 1$ and use $\mathsf{select}_1(\id{eHighBits}, j) - j$
to obtain the higher bits of $Z_e[j]$. Combining the lower and higher bits of $Z_e[j]$,
we obtain the value of $Z_e[j]$.
For the representation of~$Z_s$,
we use a bitarray $B_{s}$ of length $t_{\omega,\mathsf{x}}$  to implicitly represent $Z_s$
such that $B_s[i] = 1$ if $i$ is an ending position of an $\idrm{IS}$ in the sublist and $B_s[i] = 0$ otherwise.
Using $B_s$, we can determine the $\idrm{IS}$ that an entry $Z[i]$ belongs to
by $\mathsf{rank}_1(B_s, i - 1) + 1$ for $1 \leq i \leq t_{\omega,\mathsf{x}}$.

\begin{algorithm}[htbp]
\caption{$\mathsf{AccessHEFsublist}(\idcal{S}_z, t_{\omega, \mathsf{x}}, \ell_e, i)$}
\label{alg:accesshefsublist}
\SetAlgoNoEnd
%\PrintSemicolon
\DontPrintSemicolon
   $B_s \gets \idcal{S}_z[1, t_{\omega,\mathsf{x}}]$, \ $p = \mathsf{rank}_1(B_s, t_{\omega,\mathsf{x}})$\;
   $j \gets  \mathsf{rank}_1(B_s, i - 1) + 1 $ \;
   $\id{eLowBits} \gets \idcal{S}_z[t_{\omega,\mathsf{x}} + 1, t_{\omega,\mathsf{x}} + 1 + p \times \ell_e - 1]$ \;
   $\id{eHighBits} \gets \idcal{S}_z[t_{\omega,\mathsf{x}} + 1 + p \times \ell_e, \id{endpos}]$ \;
   $\id{lower} \gets \mathsf{decode}(\id{eLowBits},(j - 1) \ell_e + 1, \ell_e)$ \;
   $\id{higher} \gets \mathsf{select}_1(\id{eHighBits}, j) - j$ \;
   $e_j \gets \mathsf{combine}(\id{lower}, \id{higher}) $ \;
   $\id{numPre} \gets  \mathsf{select}_1(B_s, j - 1)$ \;
%   $z_1 \gets \idcal{S}_z[\id{endpos} + 1,\id{endpos} + \log t + 1]$ \;
   \Return $z_1 + e_j + i - \id{numPre} - 1$ \;
\end{algorithm}

We use the running example for sublist
$Z = \langle 3,4,5,6,10,11,14,15,16,17,18,41,42,43,44,53,54,55,56,57,80,\newline 81,82,83, 84,85,105,106,107,253,254,255 \rangle$ for $t_{\omega,\mathsf{x}} = 32$
to show the representation of and the access to the sublist.
There are eight pairs $(e_i, \ell_i)$:
$\langle (3,4),(10,6),(14,11), (41,15), (53,20), (80,26), (105,29),(253,32) \rangle$.
Then $Z_e = \langle 3,10,14,41,53,80,105,253 \rangle$
and $Z_s = \langle 4,6,11,15,20,26,29,32 \rangle$.
Applying EF to $Z_e$ with
$\ell_e = \lfloor \log(e_{p_{\omega,\mathsf{x}}} / p_{\omega,\mathsf{x}})
        = \lfloor \log( 253 / 8 ) \rfloor
        = 4$ bits,
we have $\id{eLowBits} = \mathsf{0011 1010 1110 1001 0101 0000 1001 1101}$.
The higher part of $Z_e$ is $\langle 0,0,0,2,3,5,6,15 \rangle$.
The gap sequence of the higher part is $\langle 0,0,0,2,1,2,1,9 \rangle$.
Then, $\id{eHighBits} = \mathsf{1 1 1 001 01 001 01 0000000001}$.
We represent $Z_s$ with $B_s = \mathsf{00010100001000100001000001001001}$.
For convenience, we define $\mathsf{rank}_1(\cdot, 0) = 0$ and $\mathsf{select}_1( \cdot, 0) = 0$.
Algorithm~\ref{alg:accesshefsublist} shows the pseudocode for the access of sublist entry $Z[i]$
in a $\mathsf{HEF}$-encoded sublist, where
$\idcal{S}_z$ denotes the $\mathsf{HEF}$-encoded sequence.

\begin{example}[access HEF-encoded sublists]
\label{eg:hef}

We use the running example for $i = 14$ to show how to access sublist entry $Z[i]$ below
for $1 \leq i \leq t_{\omega,\mathsf{x}}$.

\begin{enumerate}[1.]
\item \emph{Compute the $\idrm{IS}$ index in the sublist that $Z[i]$ belongs to}:
      We use $j = \mathsf{rank}_1(B_s, i - 1) + 1 = \mathsf{rank}_1(B_s, 13) + 1 = 4$ to get
      the $j$th ($= 4$th) $\idrm{IS}$ where $Z[i]$ is located. The total number of
      entries prior to $\idrm{IS}_j$ in the sublist is
      $\id{numPre} = \mathsf{select}_1(B_s, j - 1) = \mathsf{select}_1(B_s, 3) = 11$.

\item \emph{Compute the position of $Z[i]$ in the $\idrm{IS}_j$ that $Z[i]$ belongs to}:
      The position of $Z[i]$ is equal to
      $i - \id{numPre} = 14 - 11 = 3$.
      Thus, $Z[i]$ is the $3$rd entry in $\idrm{IS}_j = \idrm{IS}_4$.

\item \emph{Compute the value of $Z[i]$ by $e_j + i - \id{numPre} - 1$}:
      We first compute $e_j$, the first entry value in $\idrm{IS}_j$.
      For $\ell_e = 4$, the lower bits of $e_j$ is
      $\mathsf{decode}(\id{eLowBits}, (j - 1) \times \ell_e + 1, \ell_e)
      = \mathsf{decode}(\id{eLowBits}, (4-1) \times 4 + 1, 4)
      = \mathsf{1001}$, and
      the higher bits of $e_j$ is
      $\id{select}_1(\id{eHighBits}, j) - j
      = \id{select}_1(\id{eHighBits}, 4) - 4
      = 6 - 4 = 2$.
      Then, $e_j = \mathsf{101001}_2 = 41$.
      We return $e_j + i - \id{numPre} - 1 = 41 + 14 - 11 - 1 = 43$ as the value of $Z[i] = Z[14]$.
\end{enumerate}
\end{example}

In practice, we sample the first entry $Z[1]$ of the sublist and define
$Z'[i] = Z[i] - Z[1]$ for $1 \leq i \leq t_{\omega,\mathsf{x}}$.
We compress $Z'$ in the same manner as described above for $Z$.
For the EF-encoded $e$-components, we need neither the highest value (i.e., $e_{p_{\omega,\mathsf{x}}}$)
nor the number of ISs (i.e., $p_{\omega,\mathsf{x}}$).
We only need to store $\ell_e$. We derive the value $p_{\omega,\mathsf{x}}$ by doing $\mathsf{rank}_1(B_s,t_{\omega,\mathsf{x}})$.
The values $Z[1]$ and $\ell_e$ are packed into $\log t$ bits each and stored at the beginning of $\idcal{S}_z$.
For  simplicity of exposition, we deal with $Z[1]$ and $\ell_e$ as input.

\subsubsection{Mix Encoding (MIX)}
\label{sec:mix}

In addition to containing some patterns like IS, a sublist also includes some quasi-IS patterns.
Quasi-IS sequences can contain some ISs but are not entirely composed of ISs.
In some quasi-IS sequences, the element values are within a smaller range;
while in others, they are within a larger range.
Given their distinct pattern characteristics, we adopt different encoding strategies.
Grossi, Vitter, and Xu~\cite{GVX2011} introduced the mixed encoding strategies
for the compression of wavelet trees. They developed a general wavelet tree package
and analyzed 33 combinatorial encoding strategies.

We partition sublist $Z$ into blocks $Z_r$ of length~$b$, except possibly the last one,
for $1 \leq r \leq \lceil t_{\omega,\mathsf{x}}/b \rceil$.
These blocks usually
fall into three types: IS blocks, quasi-IS blocks, and blocks of other types.
We store the first entry value $Z_r[1]$ (called block sampling) in each block
in structure $H_z$ of length~$\lceil t_{\omega,\mathsf{x}}/b \rceil$. And
we define the normalized block $Z'_r$ by $Z'_r[i] = Z_r[i] - Z_r[1]$ for $1 \leq i \leq b$
for each $1 \leq r \leq \lceil t_{\omega,\mathsf{x}}/b \rceil$.
For each normalized block, we choose one of the following four compression methods
to minimize its coding length: IS, BM, EF, HEF (introduced in Section \ref{sec:hef}),
and BG (introduced in Section \ref{sec:bg}).
Specifically, for the IS block there is no bits needed to store.
We can obtain the $i$th entry in the IS block by $H_z[r] + i - 1$.
For the quasi-IS block with a small value range, we apply a conceptual bit vector $\id{V}$ \cite{Vigna2008,HLV2023}
of length $Z_r[b] - Z_r[1]$ to represent it such that $\id{V}[j] = 1$ if $j \in Z'_r$
for $1 \leq j \leq Z_r[b] - Z_r[1]$; $\id{V}[i] = 0$ otherwise, and support rank1 and select1 primitives.
For the quasi-IS block with a large value range, we apply the EF \cite{Fano1971,Elias1974}
or HEF or BG code to it.
This partitioning is combined with the mix encoding and block sampling to represent the sublist.
The encoded sequence~$\idcal{S}_z$ is the concatenation of all encoded normalized blocks
in sublist~$Z$.

For a sublist $Z$, we maintain the following structures to support fast sublist access.
\begin{itemize}
  \item $M_z$ is a bit array of length~$\lceil t_{\omega, \mathsf{x}}/b \rceil$, which
        indicates the encoding method for each normalized block in sublist~$Z$ of
        size $t_{\omega, \mathsf{x}}$.

  \item $H_z$ is an array of length~$\lceil t_{\omega, \mathsf{x}}/b \rceil$ that stores
        the first entry value in each block of sublist $Z$.

  \item $B_z$ is an array of length ~$\lceil t_{\omega, \mathsf{x}}/b \rceil + 1$;
        the entry is  the total number of bits for all the encoded blocks preceding block $z'_r$
        in sublist $Z$.
 \end{itemize}

Table~\ref{tab:mixcoding} provides an example MIX-encoded sublist for the instance $Z$ described
in Section \ref{sec:hef}.
We partition $z$ into blocks of length $b = 5$.
We then have
$Z_1 = \langle 3,4,5,6,10 \rangle$,
$Z_2 = \langle 11,14,15,16,17 \rangle$,
$Z_3 = \langle 18,41,42,43,44 \rangle$,
$Z_4 = \langle 53,54,55,56,57 \rangle$,
$Z_5 = \langle 80,81,82,83,84 \rangle$,
$Z_6 = \langle 85,105,106,107,253 \rangle$, and
$Z_7 = \langle 254,255 \rangle$, representing six full blocks each of length $5$ and one partial block of length $2$.
The corresponding normalized blocks are
$Z'_1 = \langle -,1,2,3,7 \rangle$,
$Z'_2 = \langle -,3,4,5,6 \rangle$,
$Z'_3 = \langle -,23,24,25,26 \rangle$,
$Z'_4 = \langle -,1,2,3,4 \rangle$,
$Z'_5 = \langle -,1,2,3,4 \rangle$,
$Z'_6 = \langle -,20,21,22,168 \rangle$, and
$Z'_7 = \langle -,1 \rangle$.
We apply the BM code to encode $Z'_1$ and $Z'_2$, and the encoding is $\mathsf{1110001}$ for $Z'_1$ and
$\mathsf{001111}$ for $Z'_2$;
the BG code to $Z'_3$, where
$B_r = \mathsf{1000}$, $V_H = \mathsf{00001}$, and $V_B = \mathsf{0110}$, and $\ell_H = |V_H| = 5$;
the IS code to $Z'_4$, $Z'_5$ and $Z'_7$; and
the HEF code to $Z'_6$ with $\ell_6 = \lfloor \log (168/2) \rfloor = 7$ bits, where
$\id{eLowBits} = \mathsf{00101000101000}$ is the concatenation of the lower $\ell_6$ bits
for the $e$-component sequence $\langle 20,168\rangle$ in order, $\id{eHighBits} = \mathsf{101}$
is the concatenation of the unary codes of all gaps of the higher bits of the $e$-component sequence,
and $B_s = \mathsf{0011}$, marking the ending positions of each IS in block $6$.

Similar to the HEF-encoded sublists, HEF-encoded blocks also do not require storing
the highest value and the number $p_{\omega,\mathsf{x}}$ of ISs in the block.
We only need to store $\ell_r$. We derive the value $p_{\omega,\mathsf{x}}$ by doing $\mathsf{rank}_1(B_s, b-1)$.

For illustrative purposes of the four encoding schemes (omitting the EF code),
block $3$ is encoded using the \texttt{BG} code.
In the actual algorithm, however, the \texttt{HEF} code is chosen for block $3$,
as it yields a shorter encoding.
The values $\ell_r$ for the EF-encoded and HEF-encoded blocks are packed into $\log t$ bits each
and stored at the beginning of the encoded sequence for the corresponding block.
So does the value $\ell_H$ for the $\mathsf{BG}$-encoded blocks.
For  simplicity of exposition, we deal with $\ell_r$ and $\ell_H$ as inputs.
We illustrate below how to access a sublist entry in the MIX-encoded sublists through several examples.
Algorithm~\ref{alg:accessmixsublist} shows the pseudocode for the access of sublist entry $Z[i]$
in a $\mathsf{MIX}$-encoded sublist, where $\idcal{S}_z$ denotes the $\mathsf{MIX}$-encoded sequence.

\begin{table*}[t]
\caption{Structures for representing sublist
$Z = \langle 3,4,5,6,10,11,14,15,16,17,18,41,42,43,44,53,54,55,56,57,80,\newline 81,82,83,84,85, 105,106,107,253,254,255 \rangle$
of length $32$ using the $\mathsf{MIX}$ code, where block size $b = 5$.
For the BG-encoded block $Z'_3$, the top row in the cell of $\idcal{S}_z$ is the $B_r = \mathsf{1000}$,
meaning that there is one gap in the gap sequence $\langle 23 \rangle$, and the remaining bits
are the concatenation of $V_H = \mathsf{00001}$ and $V_B = \mathsf{0110}$ of the Elias $\gamma$ code
for the gap  sequence with $\ell_H = 5$.
For the HEF-encoded block~$Z'_6$, the first $b-1 = 4$ bits is $B_s = \mathsf{0011}$, meaning that
there are two ISs in the block, and the remaining bits are the concatenation
of $\id{eLowBits}$ and $\id{eHighBits}$ of the EF encoding for the $e$-components $\langle 20,168 \rangle$
of this block with $\ell_6 = \lfloor \log (168/2) \rfloor = 7$ bits.
}
\label{tab:mixcoding}
\centering
\small

%\resizebox{1\textwidth}{!}{
\begin{tabularx}{1.02\textwidth}{|p{20pt}<{\centering}|@{}*{33}{C|}@{}}
\hline  \rule{0em}{1.2em}
$i$  & 1  & 2  & 3  & 4  & 5  & 6  & 7  & 8  & 9  & 10 & 11 & 12 & 13 & 14 & 15 & 16
     & 17 & 18 & 19 & 20 & 21 & 22 & 23 & 24 & 25 & 26 & 27 & 28 & 29 & 30 & 31 & 32
     &
     \\ \hline \rule{0em}{1.0em}
$Z$
     &3   &4   &5   &6   &\multicolumn{1}{c!{\vrule width 1pt}}{10}
     &11  &14  &15  &16  &\multicolumn{1}{c!{\vrule width 1pt}}{17}
     &18  &41  &42  &43  &\multicolumn{1}{c!{\vrule width 1pt}}{44}
     &53  &54  &55  &56  &\multicolumn{1}{c!{\vrule width 1pt}}{57}
     &80  &81  &82  &83  &\multicolumn{1}{c!{\vrule width 1pt}}{84}
     &85  &{\footnotesize 105} & {\footnotesize 106} &{\footnotesize 107} &\multicolumn{1}{c!{\vrule width 1pt}}{ \footnotesize 253}
     &{\footnotesize 254} &\multicolumn{1}{c!{\vrule width 1pt}}{\footnotesize 255}
     &
     \\  \hline \rule{0em}{1.0em}
$Z'$
     &--  &1   &2   &3   &\multicolumn{1}{c!{\vrule width 1pt}}{7}
     &--  &3   &4   &5   &\multicolumn{1}{c!{\vrule width 1pt}}{6}
     &--  &23  &24  &25  &\multicolumn{1}{c!{\vrule width 1pt}}{26}
     &--  &1   &2   &3   &\multicolumn{1}{c!{\vrule width 1pt}}{4}
     &--  &1   &2   &3   &\multicolumn{1}{c!{\vrule width 1pt}}{4}
     &--  &20  &21  &22  &\multicolumn{1}{c!{\vrule width 1pt}}{168}
     &--  &\multicolumn{1}{c!{\vrule width 1pt}}{1}
     &     \\  \hline \rule{0em}{1.0em}
$M_z$
     &\multicolumn{5}{c!{\vrule width 1pt}}{$\mathsf{BM}$}
     &\multicolumn{5}{c!{\vrule width 1pt}}{$\mathsf{BM}$}
     &\multicolumn{5}{c!{\vrule width 1pt}}{$\mathsf{BG}$}
     &\multicolumn{5}{c!{\vrule width 1pt}}{$\mathsf{IS}$}
     &\multicolumn{5}{c!{\vrule width 1pt}}{$\mathsf{IS}$}
     &\multicolumn{5}{c!{\vrule width 1pt}}{$\mathsf{HEF}$}
     &\multicolumn{2}{c!{\vrule width 1pt}}{$\mathsf{IS}$}
     &
     \\  \hline \rule{0em}{1.0em}
$\idcal{S}_z$
     &\multicolumn{5}{c!{\vrule width 1pt}}{1110001}
     &\multicolumn{5}{c!{\vrule width 1pt}}{001111}
     &\multicolumn{5}{c!{\vrule width 1pt}}{1000}
     &\multicolumn{5}{c!{\vrule width 1pt}}{}
     &\multicolumn{5}{c!{\vrule width 1pt}}{}
     &\multicolumn{5}{c!{\vrule width 1pt}}{0011}
     &\multicolumn{2}{c!{\vrule width 1pt}}{}
     &
     \\  \rule{0em}{1.0em}
     &\multicolumn{5}{c!{\vrule width 1pt}}{}
     &\multicolumn{5}{c!{\vrule width 1pt}}{}
     &\multicolumn{5}{c!{\vrule width 1pt}}{00001 0110}
     &\multicolumn{5}{c!{\vrule width 1pt}}{}
     &\multicolumn{5}{c!{\vrule width 1pt}}{}
     &\multicolumn{5}{c!{\vrule width 1pt}}{\scriptsize 00101000101000 101}
     &\multicolumn{2}{c!{\vrule width 1pt}}{}
     &
     \\  \hline \rule{0em}{1.0em}
$H_z$
     &\multicolumn{5}{c!{\vrule width 1pt}}{3}
     &\multicolumn{5}{c!{\vrule width 1pt}}{11}
     &\multicolumn{5}{c!{\vrule width 1pt}}{18}
     &\multicolumn{5}{c!{\vrule width 1pt}}{53}
     &\multicolumn{5}{c!{\vrule width 1pt}}{80}
     &\multicolumn{5}{c!{\vrule width 1pt}}{85}
     &\multicolumn{2}{c!{\vrule width 1pt}}{254}
     &
     \\  \hline \rule{0em}{1.0em}
$B_z$
     &\multicolumn{5}{c!{\vrule width 1pt}}{0}
     &\multicolumn{5}{c!{\vrule width 1pt}}{7}
     &\multicolumn{5}{c!{\vrule width 1pt}}{13}
     &\multicolumn{5}{c!{\vrule width 1pt}}{26}
     &\multicolumn{5}{c!{\vrule width 1pt}}{26}
     &\multicolumn{5}{c!{\vrule width 1pt}}{26}
     &\multicolumn{2}{c!{\vrule width 1pt}}{47}
     &\multicolumn{1}{c|}{47}
     \\  \hline
\end{tabularx}
%} %\END RESIZE

\vspace{8pt}

\begin{minipage}{1\textwidth}
Key computations:\hfill\hfill\hfill\hfill\hfill\hfill
\begin{eqnarray}
Z[i] \label{eq:sublist}
& = & \left \{
\begin{array}{ll}
     H_z[r] + j
        & \idrm{if} \ M_z[r] = \mathsf{IS}. \\
     H_z[r] + \mathsf{select}_{1}\bigl(\idcal{S}_z[\id{stpos}, \id{endpos}], j \bigr)
        & \idrm{if} \ M_z[r] = \mathsf{BM}.  \\
     H_z[r] + \id{decodeEF}\bigl( \idcal{S}_z[\id{stpos}, \id{endpos}], \ell_r, j \bigr)
        & \idrm{if} \ M_z[r] = \mathsf{EF}. \\
     H_z[r] + \id{decodeHEF}\bigl(\idcal{S}_z[\id{stpos}, \id{endpos}], \ell_r, j \bigr)
        & \idrm{if} \ M_z[r] = \mathsf{HEF}. \\
     H_z[r] + \id{decodeBG}\bigl(\idcal{S}_z[\id{stpos}, \id{endpos}], \ell_H, j \bigr)
        & \idrm{if} \ M_z[r] = \mathsf{BG}.
\end{array} \right.
\end{eqnarray}
where %\hfill\hfill\hfill\hfill\hfill\hfill
\begin{eqnarray*}
       r \  = \ \lceil i/b \rceil, \ \  j \ = \  (i \hmod b) - 1,
\id{stpos}   \ = \  B_z[r] + 1, \ \ \id{endpos}  \ = \  B_z[r + 1].   \\
%      B_s    & = &  \idcal{S}_z[\id{stpos}, \id{stpos} + b - 2].
\end{eqnarray*}
\end{minipage}
\end{table*}

\begin{algorithm}
\caption{$\mathsf{AccessMIXsublist}(\idcal{S}_z, M_z, H_z, B_z, \ell_r, \ell_H, i)$}
\label{alg:accessmixsublist}
\SetAlgoNoEnd
%\PrintSemicolon
\DontPrintSemicolon
   $r \gets \lceil i/b \rceil$, \   $j \gets (i \hmod b) - 1$ \;
   $\id{stpos}  \gets  B_z[r] + 1$, \
   $\id{endpos} \gets  B_z[r + 1]$ \;
   $\id{sample} \gets H_z[r]$, \
   $\id{result} \gets 0$ \;
   \If{$j = 0$}
   {
      \Return $\id{sample}$ \;
   }
   \Switch{$\mathcal{M}_z[r]$}{
       \Case{$\mathsf{IS}$}
       {
          $\id{result} \gets \id{sample} + j$ \;
       }
       \Case{$\mathsf{BM}$}
       {
          $\id{result} \gets \id{sample} + \mathsf{select}_{1}\bigl(\idcal{S}_z[\id{stpos}, \id{endpos}], j \bigr)$ \;
       }
       \Case{$\mathsf{EF}$}
       {
          $x \gets \mathsf{decodeEF}(\idcal{S}_z[\id{stpos}, \id{endpos}], \ell_r, j)$ \;
          $\id{result} \gets \id{sample} + x$ \;
       }
       \Case{$\mathsf{HEF}$}
       {
          $x \gets \mathsf{decodeHEF}(\idcal{S}_z[\id{stpos}, \id{endpos}], \ell_r, j)$ \;
          $\id{result} \gets \id{sample} + x$ \;
       }
       \Case{$\mathsf{BG}$}
       {
          $x \gets \mathsf{decodeBG}(\idcal{S}_z[\id{stpos}, \id{endpos}], \ell_H, j)$ \;
          $\id{result} \gets \id{sample} + x$ \;
       }
   }
   \Return $\id{result}$ \;
\end{algorithm}

\begin{figure*}
\begin{algorithm}[H]
\SetAlgoNoEnd
\DontPrintSemicolon
\nonl \noindent \textbf{function} $\mathsf{decodeEF}(\idcal{S}_z[\id{stpos}, \id{endpos}], \ell_r, j)$ \;
  $\id{LowBits} \gets \idcal{S}_z[\id{stpos}, \id{stpos} + (b-1) \times \ell_r - 1]$ \;
  $\id{HighBits} \gets \idcal{S}_z[\id{stpos} + (b-1) \times \ell_r, \id{endpos}]$  \;
  $\id{lower} \gets \mathsf{decode}(\id{LowBits},(j-1) \ell_r + 1, \ell_r)$ \;
  $\id{higher} \gets \mathsf{select}_1(\id{HighBits}, j) - j$ \;
  $\id{result} \gets \mathsf{combine}(\id{lower},\id{higher})$ \;
  \Return $\id{result}$ \;
\end{algorithm}
\vspace{8pt}
\begin{algorithm}[H]
\SetAlgoNoEnd
\DontPrintSemicolon
\nonl \noindent \textbf{function} $\mathsf{decodeHEF}(\idcal{S}_z[\id{stpos}, \id{endpos}], \ell_r, j)$ \;
  $B_s \gets \idcal{S}_z[\id{stpos}, \id{stpos} + b - 2]$ \;
  $p = \mathsf{rank}_1(B_s, b-1)$, \ $s = \mathsf{rank}_1(B_s, j - 1) + 1 $ \;
  $\id{eLowBits} = \idcal{S}_z[\id{stpos} + b - 1, \id{stpos} + b - 1 + p \times \ell_r - 1]$ \;
  $\id{eHighBits} = \idcal{S}_z[\id{stpos} + b - 1 + p \times \ell_r, \id{endpos}]$ \;
  $\id{lower} \gets \mathsf{decode}(\id{eLowBits}, (s - 1) \times \ell_r + 1, \ell_r)$ \;
  $\id{higher} \gets \id{select}_1(\id{eHighBits}, s) - s$ \;
  $\id{numPre} = \mathsf{select}_1(B_s, s - 1)$ \;
  $\id{result} \gets \mathsf{combine}(\id{lower},\id{higher}) + j - \id{numPre} - 1$ \;
  \Return $\id{result}$ \;
\end{algorithm}
%\end{minipage}
\end{figure*}

\begin{example}[access BG-encoded blocks]
\label{eg:bg}

We access sublist entry $Z[i]$ for $1 \leq i \leq t_{\omega,\mathsf{x}}$ in a BG-encoded block
with the running example for $i = 14$ using the following steps:

\begin{enumerate}[1.]
\item If $i \hmod b = 1$, we return $H_z[\lceil i/b \rceil]$ as the value of $Z[i]$;
      Otherwise we perform steps 2--3 below:

\item \emph{Compute block number $r$ where $Z[i]$ belongs to}:
      The block number $r = \lceil i/b \rceil = \lceil 14/5 \rceil = 3$. Then, $H_z[r] = H_z[3] = 18$.

\item \emph{Compute bitvectors $V_H$ and $V_B$ for the gap $\gamma$-encoded sequence}:
      As $M_z[r] = M_z[1] = \mathsf{BG}$, block $Z'_r$ is $\mathsf{BG}$-encoded and $\ell_H = 5$.
      We perform Algorithm~\ref{alg:bg} in Section \ref{sec:bg} to do decoding.
      The starting and ending decoding positions on $\idcal{S}_z$ are
      $\id{stpos} = B_z[r] + 1 = B_z[3] + 1 = 14$ and $\id{endpos} = B_z[r + 1] = B_z[4] = 26$.
      Then, $B_r = \idcal{S}_z[\id{stpos}, \id{stpos} + b - 2]
                 = \idcal{S}_z[14, 17] = 1000$.
      $\id{V_H} = \idcal{S}_z[\id{stpos} + b - 1, \id{stpos} + b - 1 + \ell_H - 1]
                = \idcal{S}_z[18, 22]
                = 00001$, and
      $\id{V_B} = \idcal{S}_z[\id{stpos} + b - 1 + \ell_H, \id{endpos}]
                = \idcal{S}_z[23,26]
                = 0110$.

\item \emph{Compute the value of $Z[i]$}:
      $Z[i]$ is the $j$th entry in block $z'_r$ where $j = (i \hmod b) - 1 = (14 \hmod 5) - 1 = 3$.
      The number of entries up to $j$ in block $Z'_r$ satisfying $g_r[j] > 1$
      is
      $n = \mathsf{rank}_1(B_r, j) = \mathsf{rank}_1(\mathsf{1000}, 3) = 1$.
            The number of prefix zero of the gap-$\gamma$ encoding is
      $w[p] = w[1] = \mathsf{select}_1(V_H, p) - \mathsf{select}_1(V_H, p-1) - 1
            = \mathsf{select}_1(00001, 1) - \mathsf{select}_1(00001, 0) - 1
            = 4$.
      We first prepend a $1$ bit to the extracted bits of length $w[1]$ from $V_B$ before performing decoding.
      The gap value is $g = \mathsf{decode}(V_B, 1, w[1]) + 1 = \mathsf{decode}(0110, 1, 4) + 1 = (10110)_2 + 1 = 23$.

      The number of entries up to $j$ in block $Z'_r$ satisfying $g_r[j] = 1$
      is
      $v = j - \mathsf{rank}_1(B_r, j) = 3 - \mathsf{rank}_1(\mathsf{1000}, 3) = 2$.
      Hence, we return $H_z[r] + v + g = H_z[3] + 2 + 23 = 43$ as the value of $Z[i] = Z[14]$.
\end{enumerate}
\end{example}

\begin{example}[access HEF-encoded blocks]
\label{eg:blockhef}

We access sublist entry $Z[i]$ for $1 \leq i \leq t_{\omega,\mathsf{x}}$ in a HEF-encoded block
with the running example for $i = 29$ using the following steps:

\begin{enumerate}[1.]
\item If $i \hmod b = 1$, we return $H_z[\lceil i/b \rceil]$ as the value of $Z[i]$;
      Otherwise we perform steps 2--6 below:

\item \emph{Compute block number $r$ where $Z[i]$ belongs to}:
      The block number $r = \lceil i/b \rceil = \lceil 29/5 \rceil = 6$. Then, $H_z[r] = H_z[6] = 85$.
      As $M_z[r] = M_z[6] = \mathsf{HEF}$, block $Z'_r$ is $\mathsf{HEF}$-encoded and $\ell_r = 7$ bits.

      The starting and ending decoding positions on $\idcal{S}_z$ are
      $\id{stpos} = B_z[r] + 1 = B_z[6] + 1 = 27$ and $\id{endpos} = B_z[r + 1] = B_z[7] = 47$.
      Then, $B_s = \idcal{S}_z[\id{stpos}, \id{stpos} + b - 2]
                 = \idcal{S}_z[27, 30] = 0011$.

      The number of IS in block $r = 6$ is $p = \mathsf{rank}_1(B_s, b-1) = \mathsf{rank}_1(0011, 4) = 2$.

\item \emph{Obtain the encoding of the $e$-components in block $r$}:

      The lower bits of the $e$-components in block $r$ is
      $$
      \id{eLowBits} = \idcal{S}_z[\id{stpos} + b - 1, \id{stpos} + b - 1 + p \times \ell_r - 1]
        = \idcal{S}_z[31, 31 + 2 \times 7 - 1]
        = \mathsf{00101000101000}.
      $$
      The higher bits of the $e$-components in block $r$ is
      $$
      \id{eHighBits} = \idcal{S}_z[\id{stpos} + b - 1 + p \times \ell_r, \id{endpos}]
        = \idcal{S}_z[31 + 2 \times 7, 47] = \idcal{S}_z[45, 47]
        = \mathsf{101}.
      $$

\item \emph{Compute the $\idrm{IS}$ index in the block that $Z[i]$ belongs to}:
      We first compute the offset $j$ in the block by
      $j = (i \hmod b) - 1 = (29 \hmod 5) - 1 = 3$.
      We use $s = \mathsf{rank}_1(B_s, j - 1) + 1 = \mathsf{rank}_1(0011, 2) + 1 = 1$
      to get the $s$th ($= 1$st) $\idrm{IS}$ where $Z_r[j]$ is located.

\item \emph{Compute the total number of  entries prior to $\idrm{IS}_s$ by}:
      $\id{numPre} = \mathsf{select}_1(B_s, s - 1) = \mathsf{select}_1(B_s, 0) = 0$.

\item \emph{Compute the value of $Z[i]$} by $H_z[r] + e_s + j - \id{numPre} - 1$:
      We first compute $e_s$, the first entry value in $\idrm{IS}_s = \idrm{IS}_1$.
      The lower bits of $e_s$ is
      $\mathsf{decode}(\id{eLowBits}, (s - 1) \times \ell_r + 1, \ell_r)
      = \mathsf{decode}(\id{eLowBits}, (1-1) \times 7 + 1, 7)
      = \mathsf{0010100}$, and
      the higher bits of $e_s$ is
      $\id{select}_1(\id{eHighBits}, s) - s
      = \id{select}_1(\id{eHighBits}, 1) - 1
      = 1 - 1 = 0$.
      Then, $e_s = \mathsf{0010100 }_2 = 20$.
      Hence, we return $H_z[r] + e_s + j - \id{numPre} - 1 = 85 + 20 + 3 - 0 - 1 = 107$
      as the value of $Z[i] = Z[29]$.
\end{enumerate}
\end{example}

\subsubsection{The BG Code}
\label{sec:bg}

We now introduce the $\mathsf{BG}$ code, a variant of Pfor-delta \cite{pfordelta2006} in special case.
We assume for convenience $z'_r[0] = 0$.
Let the gap sequence $g_r$ of $z'_r$  be the sequence of pairwise differences of neighboring values in $z'_r$;
that is,
$g_r[1] = z'_r[1] - z'_r[0]$, $g_r[2] = z'_r[2] - z'_r[1]$, $\ldots$ , $g_r[b] = z'_r[b] - z'_r[b-1]$.
We construct bitarray $B_r$ of length $b$ such that $B_r[j] = 0$ if $g_r[j] = 1$ and $B_r[j] = 1$ otherwise
for $1 \leq j \leq b$.
For all $B_r[j] = 1$, we encode $g_r[j] -1$, corresponding $g_r[j]$ using Elias $\gamma$ code~\cite{Elias1975}
since $g_r[j] > 1$ and store the $\gamma$-encoding sequentially.

The $\gamma$-code of an integer $x$ consists of two components: a prefix of $\lfloor \log x \rfloor$ zero bits, followed by the binary representation of $x$.
To improve the cache efficiency of Elias-$\gamma$ decoding, we further split the $\gamma$-encoded stream
into two independent subsequences: $V_H$ and $V_B$.
The $\gamma$-head sequence $V_H$ is a bit vector constructed by concatenating the head and
the first bit of the body from each $\gamma$-code.
The $\gamma$-body sequence $V_B$ is formed by concatenating the remaining body bits
of every Elias-$\gamma$ code.
The primary motivation for this separation is to enable batch processing of the bit-widths
of individual Elias-$\gamma$ codes. Since decoding the unary segments involves only
simple bitwise operations, this split design can significantly enhance instruction pipeline utilization
and mitigate the strong sequential dependency introduced by one-by-one decoding.
For the $\mathsf{BG}$-encoded blocks, we store $B_r$, $V_H$, $V_B$ and
the length $\ell_H$ of $V_H$ encoded in $\log t$ bits.
Algorithm~\ref{alg:bg} presents the pseudocode for accessing entry $Z[i]$ in a $\mathsf{BG}$-encoded block.
Since the most significant bit of each element's binary representation is excluded from $V_B$,
we first prepend a $1$ bit to the extracted bits of length $w[p]$ from $V_B$ before
performing decoding with $\mathsf{decode}$.

\begin{algorithm}[htbp]
\caption{$\mathsf{decodeBG}(\idcal{S}_z, \ell_H, j)$ }
\label{alg:bg}
\SetAlgoNoEnd
\DontPrintSemicolon
  $B_r \gets \idcal{S}_z[\id{stpos}, \id{stpos} + b - 2]$ \;
  $\id{V_H} = \idcal{S}_z[\id{stpos} + b - 1, \id{stpos} + b - 1 + \ell_H - 1]$ \;
  $\id{V_B} = \idcal{S}_z[\id{stpos} + b - 1 + \ell_H, \id{endpos}]$ \;
  $n \gets \mathsf{rank}_1(B_r, j)$, \  $v \gets j - n$, \
  $w[1,n] \gets [0 \cdotp\cdotp 0]$ \;
  \For{$p \gets 1 \ \mathbf{to} \ n$}
  {
     $w[p] \gets \mathsf{select}_1(V_{H}, p) - 1$ \;
     \If{$p \ne 1$}
     {
        $w[p] \gets w[p] - \mathsf{select}_1(V_{H}, p - 1)$ \;
     }
  }
  $p_{B} \gets 1$ \;
  \For{$p \gets 1 \ \mathbf{to} \ n$}
  {
     $g \gets \mathsf{decode}(V_{B}, p_{B}, w[p]) + 1$ \;
     $v \gets v + g$, \
     $p_{B} \gets p_{B} + w[p]$ \;
  }
  \Return $v$
\end{algorithm}

Due to the inherent properties of the neighbor function, values satisfying $g_r[j] > 1$
are highly sparse in BG-encoded blocks. Most values with $g_r[j] = 1$ can be retrieved
via a constant-time $\mathsf{rank}_1$ query on $B_r$ and only a couple $\gamma$-encoded values
need to be decoded. Compared with the scheme relying entirely on Elias-$\gamma$ coding,
our approach greatly reduces branch mispredictions during decoding, better exploits the CPU pipeline,
and achieves constant access time in practice.

\subsection{Final Structures and Space Usage}
\label{sec:spaceusage}

We present the data structures in Section \ref{sec:finalstructure} for the representation
of $\Psi$ that combine the HEF code and the MIX code.
We then give the analysis of the space occupancy in Section \ref{sec:space}.

\subsubsection{Final Structures}
\label{sec:finalstructure}

We let the encoded sequence~$\idcal{S}$ denote the concatenation of all the encoded sublists
in lexicographic order by~$\omega$ and then by~$\mathsf{x}$.
In addition,
we maintain the following auxiliary structures to support fast access of~$\Psi$:
\begin{itemize}
  \item $M$ is a bitarray of length~$\leq \sigma^{k+1}$, which indicates the encoding method
        for each nonempty sublist.

   \item $M_z$ is a bitarray of length~$\leq \lceil t_{\omega, \mathsf{x}} / b \rceil$
         for a mix-encoded sublist~$z$ of size $t_{\omega, \mathsf{x}}$;
         the entry gives the encoding method for each normalized block enclosed in the sublist.

  \item $H_z$ is an array of length~$\leq \lceil t_{\omega, \mathsf{x}} / b \rceil$
         for a mix-encoded sublist~$z$ of size $t_{\omega, \mathsf{x}}$;
        the entry  stores the value of the first entry in sublist block.

  \item $B_z$ is an array of length~$\leq \lceil t_{\omega, \mathsf{x}} / b \rceil + 1$
         for a mix-encoded sublist~$z$ of size $t_{\omega, \mathsf{x}}$;
        the entry is the total encoded number of bits for all blocks preceding the current block
        relative to the beginning of its enclosing sublist.

  \item $\idcal{B}_{k+1}$ is a conceptual bitarray of length~$t$, as in~\cite{GGV2003}.
        In lexicographic order, for each nonempty $\langle \omega,\mathsf{x} \rangle$ sublist of
        $t_{\omega, \mathsf{x}}$ entries,
        we write $(t_{\omega, \mathsf{x}} -1)$ 0s, followed by a 1.
        Each 1 represents the last entry in the sublist.
        So $\idcal{B}_{k+1}$ contains $\leq \sigma^{k+1}$ 1s.

  \item $E_{k+1}$ is an array of length $\leq \sigma^{k+1} $ that stores
        nonempty $(k+1)$-contexts, concatenated together in lexicographic order
         by~$\omega$ and then~$\mathsf{x}$.
         Similarly,
         $E_{k}$ is an array of length $\leq \sigma^{k+1}$ that stores
         nonempty $k$-contexts~$\mathsf{x}$ for each nonempty context~$\omega$,
         concatenated together in lexicographic order by~$\omega$ and~$\mathsf{x}$.
         \emph{Note: $E_{k}$ can be computed in constant time simply by accessing $E_{k+1}$
         and removing the first symbol, but we include it here for simplicity of exposition.}

  \item $L_k$ is an array of length $\leq \sigma^{k} + 1$;
        the entry for nonempty $k$-context~$\mathtt{x}$
        is the number of all entries in sublists whose $k$-context lexicographically precedes~$\mathsf{x}$.

  \item $P_{k+1}$ is an array of length $\leq \sigma^{k+1} + 1$;
        the entry for nonempty sublist~$\langle \omega,\mathsf{x} \rangle$ is
        the total encoded number of bits for all sublists preceding $\langle \omega,\mathsf{x} \rangle$
        lexicographically.

  \item $C_k$ is a conceptual bitarray
        of length $\leq \sigma^{k}$.  For the lexicographically $i$th (possibly empty) $k$-context,
        we set $C_k [i] = 1$ if the $k$-context is nonempty and $C_k [i] = 0$ otherwise.
 \end{itemize}

We use $\idcal{S}$, $M$, $M_z$, $H_z$, $B_z$, $\idcal{B}_{k+1}$, $E_{k+1}$, $L_k$, $P_{k+1}$ and $C_k$
to represent $\Psi$  and support constant-time access to the Compressed Representation of $\Psi$.
We can encode $M$, $M_z$, $C_k$, and $\idcal{B}_{k+1}$ via RRR~\cite{RRR2007}.
For each sublist, we choose either the $\mathsf{HEF}$ code or the $\mathsf{MIX}$ code
to minimize its coding length.
Algorithm~\ref{alg:accessPsi} presents the pseudocode for the access of $\Psi(i)$ for a given $i$
on the compressed $\Psi$.

\begin{algorithm}[htbp]
\caption{$\mathsf{AccessPsi}(i)$}
\label{alg:accessPsi}

\SetAlgoNoEnd
\DontPrintSemicolon
$q \gets \mathsf{rank}_1(\idcal{B}_{k+1}, i - 1) + 1$ \;
$i' \gets i - \mathsf{select}_1(\idcal{B}_{k+1}, q - 1)$ \;
$\id{bitstr} \gets \idcal{S}[P_{k+1}[q] + 1, P_{k+1}[q + 1]]$ \;
\If{$M[q] = \mathsf{HEF}$}
{
   $t_{\omega,\mathsf{x}} \gets  \mathsf{select}_1(\idcal{B}_{k+1}, q) - \mathsf{select}_1(\idcal{B}_{k+1}, q - 1)$ \;
   $z \gets \mathsf{AccessHEFsublist}(\id{bitstr}, t_{\omega,\mathsf{x}}, \ell_e, i')$ \;
}\ElseIf{$M[q] = \mathsf{MIX}$}
{
   $z \gets \mathsf{AccessMIXsublist}(\id{bitstr}, M_z, H_z, B_z, \ell_r, \ell_H, i')$ \;
}
$\# \mathsf{x} \gets L_k\bigl[\mathsf{rank}_1\bigl(C_k, 1 + (\mathsf{E_{k}[q]})_\sigma \bigr) \bigr]$ \;
\Return $z + \#\mathsf{x}$ \;
\end{algorithm}

\subsubsection{Space Usage}
\label{sec:space}

\begin{lemma}
\label{lem:aux}
We can store $M$, $M_z$, $H_z$, $B_z$, $\idcal{B}_{k+1}$, $E_{k+1}$, $L_k$, $P_{k+1}$ and $C_k$
in
$t^{\alpha} \log t + o(t) = o(t)$ bits of space for any $k \leq \alpha \log_\sigma t - 1$  for some constant $0 < \alpha < 1$,
and support $\mathsf{rank}_1(\idcal{B}_{k+1}, \cdot)$ and $\mathsf{select}_1(\idcal{B}_{k+1}, \cdot)$ in $\idcal{O}(1)$ time.
\end{lemma}

\begin{proof}
By the RRR indexable dictionary {\cite{RRR2007}} (see Fact~\ref{RRR} in Section~\ref{sec:concepts}),
we can store the conceptual bit array $\idcal{B}_{k+1}$ of length~$t$, in which
the number of~1s equals the number~$d$ of
nonempty $(k+1)$-contexts,
in $o(d) +  \idcal{O}(\log \log t) = o(t)$ bits plus
\begin{eqnarray*}
d \log (t/d) + (t-d) \log\bigl(t / (t-d) \bigr)
& \leq &  \sigma^{k+1} \log ( t /  \sigma^{k+1}) + (t -  \sigma^{k+1} ) \log \bigl(t/(t- \sigma^{k+1} ) \bigr) \\
&  =  & \idcal{O}( \sigma^{k+1} \log t) + \idcal{O}\bigl( t \log \bigl(1 / (1 - \sigma^{k+1}/t)\bigr) \bigr)\\
&  =  &  \idcal{O}( \sigma^{k+1} \log t) + \idcal{O}( t  \sigma^{k+1}/t)
\  = \  \idcal{O}(t^\alpha \log t) \  = \  o(t)
\end{eqnarray*}
bits of space for any $k\leq \alpha \log_{\sigma} t - 1$ for some constant $0 <\alpha < 1$,
since  $\log\bigl( 1 / (1-x)\bigr) = \idcal{O}(x)$ for $|x|<1$.
We can compute
$\mathsf{rank}_1(\idcal{B}_{k+1}, \cdot)$ and $\mathsf{select}_1(\idcal{B}_{k+1}, \cdot)$
in $\idcal{O}(1)$ time.
We can store $E_{k+1}$
in
$$
d (k+1) \log \sigma
\ \leq \  \sigma^{k+1}  (k+1) \log \sigma
\ \leq \  t^{\alpha} (\alpha \log_{\sigma} t) \log \sigma
\  <   \  t^{\alpha} \log t
\  =  \  o(t)
$$
bits,
since each $(k+1)$-context needs $(k+1) \log \sigma$ bits.

As $C_k$ is a conceptual bitarray of length $\leq \sigma^{k}$ where the number of~1s equals
the number~$d' \leq \sigma^{k}$ of nonempty $k$-contexts, then
using RRR {\cite{RRR2007}}, we can store $C_k$ in $o(d') +  \idcal{O}(\log k + \log\log \sigma) = o(t)$ bits
plus
$$
(\sigma^k / 2) \log \bigl(\sigma^k / (\sigma^k / 2)\bigr)
+ (\sigma^k  - \sigma^k / 2) \log \bigl( \sigma^k / (\sigma^k - \sigma^k / 2) \bigr)
\ = \  \idcal{O}( \sigma^k )
\ =  \ \idcal{O}(t^{\alpha} )
\ =  \ o(t)
$$
bits of space, since $k \leq \alpha \log_{\sigma} t - 1$ for some constant $0 <\alpha < 1$.
We can compute $\mathsf{rank}_1(C_k, \cdot)$ and $\mathsf{select}_1(C_k, \cdot)$ in $\idcal{O}(1)$ time.

As $M$ is a bitarray of length $\leq \sigma^{k}$,
we can store $M$ in
$\sigma^{k} \leq t^{\alpha} = o(t)$ bits
for $k\leq \alpha \log_{\sigma} t - 1$ and $0 <\alpha < 1$, since there are two encoding methods
and each needs one bit.
As $M_z$ is a bitarray of length $\leq \lceil t_{\omega, \mathsf{x}} / b \rceil$ and
there are $\leq \sigma^{k+1}$ sublists, we can store $M_z$ for all sublists
in
$$
\sum 2 \lceil t_{\omega, \mathsf{x}} / b \rceil
\ \leq \  2(t/b + \sigma^{k+1})
\ \leq \  2(t / (\log^{1 + \epsilon} t) + t^{\alpha})
\  =  \ o(t)
$$ bits for $b = \log^{1+\epsilon} t$
and $\epsilon > 0$,
since for all sublists $\sum t_{\omega, \mathsf{x}} = t$, and
there are at most $t/b + \sigma^{k+1}$ blocks and each block
needs two bits as there are four encoding methods.
Similarly, we can store $H_z$ for all sublists in
$(t/b + \sigma^{k+1}) \log t
\leq ( t / (\log^{1+\epsilon} t) + t^{\alpha}) \log t
= t / \log^{\epsilon} t + t^{\alpha} \log t = o(t)$ bits,
since there are at most $t/b + \sigma^{k+1}$ blocks and each block sampling
needs $\log t$ bits.

We can store $B_z$ for all sublists in
\begin{eqnarray*}
(t/b + \sigma^{k+1}) \log (t \idcal{H}_k)
&  \leq  & ( t / (\log^{1+\epsilon} t) +  t^{\alpha}) \log (t \log \sigma) \\
&  \leq  & t \log^{\epsilon} t + \frac{t}{\log^{1+\epsilon} t} \log\log \sigma
           + t^{\alpha} \log t + t^{\alpha} \log\log \sigma
\  = \  o(t)
\end{eqnarray*}
bits,
since there are at most $t/b + \sigma^{k+1}$ blocks and each element
needs $\log (t \idcal{H}_k)$ bits to store, and
$\idcal{H}_k = \idcal{H}_k(\idcal{T}) \leq \log \sigma$, and $b = \idcal{O}(\log^{1+\epsilon} t)$.
Similarly, we can store~$L_k$ and $P_{k+1}$ in $o(t)$ bits.
Thus, we can store $M$, $M_z$, $H_z$, $B_z$, $\idcal{B}_{k+1}$, $E_{k+1}$, $L_k$, $P_{k+1}$ and $C_k$
in $o(t)$ bits and support $\mathsf{rank}_1(\idcal{B}_{k+1}, \cdot)$ and
$\mathsf{select}_1(\idcal{B}_{k+1}, \cdot)$ in $\idcal{O}(1)$ time.
\end{proof}

\begin{lemma}
\label{lem:maxsum}

Let $z = \langle z[1], z[2], \ldots, z[n] \rangle$ be a sublist of length $n$.
We partition the sublist $z$ into blocks $z_r$ of length~$b$, except possibly the last one,
for $1 \leq r \leq \lceil n/b \rceil $.
Let the normalized blocks $z'_r$ of $z_r$ be $z'_r[i] = z_r[i] - z_r[1]$ for $1 \leq i \leq b$
for each $1 \leq r \leq \lceil n/b \rceil$.
Then, the sum of the largest elements in the normalized blocks is strictly
less than the largest element in the sublist, namely, $\sum_{r=1}^{\lceil n/b \rceil} z'_r[b] < z[n]$.
\end{lemma}

\begin{proof}
By the definition of the normalized blocks $z'_r$, the sum of the largest elements $z'_r[b]$
in~$z'_r$, $1 \leq r \leq \lceil n/b \rceil$, in the sublist is
\begin{eqnarray*}
 \sum_{r=1}^{\lceil n/b \rceil} z'_r[b]
&  =  & \sum_{r=1}^{\lceil n/b \rceil} (z_r[b] - z_r[1])
\ \  =  \ \ z_1[b] - z_1[1] + z_2[b] - z_2[1] + \cdots +
        z_{\lceil n/b \rceil}[b] - z_{\lceil n/b \rceil}[1] \\
&  =  & - z_1[1] \ + \sum_{r=1}^{\lceil n/b \rceil -1} \bigl( z_r[b]-z_{r+1}[1] \bigr) + z_{\lceil n/b \rceil}[b]
\ \ \leq \ \ \ z_{\lceil n/b \rceil}[b] - z_1[1] - \bigl(\lceil n/b \rceil - 1 \bigr) \\
&  <  & z_{\lceil n/b \rceil}[b]
\ \ =  \ \ z[n].
\end{eqnarray*}
The first inequality follows from $ z_r[b] - z_{r+1}[1] \leq -1$, since sublist $z$ is
a strictly increasing sequence.
The second inequality is due to $z_1[1] \geq 1$ and $\lceil n/b \rceil - 1 \geq 0$.
\end{proof}

\begin{theorem}
\label{thm:psi}

Let $\idcal{T}$ denote a text string of~$t$ symbols from alphabet~$\Sigma$ of size $\sigma \leq t$.
We can represent~$\Psi$ in
$t \idcal{H}_k(\idcal{T}) + 3 t + o(t)$ bits of space for all $k$
satisfying $k \leq \alpha \log_\sigma t - 1$  for some constant $0 < \alpha < 1$ and
answer a query for~$\Psi(i)$ in constant time,
where
$\idcal{H}_k(\idcal{T})$ denotes the $k$th-order empirical entropy of~$\idcal{T}$.
\end{theorem}

\begin{proof}
We assume that the size of the sublist is divisible by $b$ for simplicity of exposition.
Applying the $\mathsf{HEF}$ code and the $\mathsf{MIX}$ code to the nonempty sublists $\langle \omega,\mathsf{x} \rangle$ of $\Psi$, we have the total length in bits of the encoded sequence $\idcal{S}$,
for $\omega \in \Sigma$ and $\mathsf{x} \in \Sigma^k$ as follows:
\begin{eqnarray*}
\lefteqn{ \sum_{\omega,\mathsf{x}} \min\{ |\mathsf{HEF}( \langle \omega,\mathsf{x} \rangle )|, |\mathsf{MIX}( \langle \omega,\mathsf{x} \rangle )| \} } \\
&  \leq  & \sum_{\omega,\mathsf{x}} |\mathsf{MIX}( \langle \omega,\mathsf{x} \rangle )|
\ \  \leq  \ \ \sum_{\omega,\mathsf{x}} \sum_{j=1}^{t_{\omega,\mathsf{x}} / b} | \mathsf{EF}( z'_j )|
\ \  \leq  \ \ \sum_{\omega,\mathsf{x}} \sum_{j=1}^{t_{\omega,\mathsf{x}} / b} \Bigl( b \Big\lceil \log  \frac{z'_j[b]}{b}\Big\rceil + 2 b \Bigr) \\
& \leq  & \sum_{\omega,\mathsf{x}} t_{\omega,\mathsf{x}}
         \log \Bigl(\frac{\sum_{j=1}^{t_{\omega,\mathsf{x}} / b } z'_j[b]}{t_{\omega,\mathsf{x}}} \Bigr) +
         \sum_{\omega,\mathsf{x}} \sum_{j=1}^{t_{\omega,\mathsf{x}} / b } 3 b
\ \ \leq  \ \ \sum_{\omega,\mathsf{x}} t_{\omega,\mathsf{x}}
         \log \Bigl(\frac{z_{\omega,\mathsf{x}}[t_{\omega,\mathsf{x}}]}{t_{\omega,\mathsf{x}}} \Bigr)
         + 3 t
         + \idcal{O}(\sigma^{k+1} \log^{1+\epsilon} t)  \\
& \leq  & \sum_{\omega,\mathsf{x}} t_{\omega,\mathsf{x}} \log \frac{t_{\mathsf{x}}}{t_{\omega,\mathsf{x}}} + 3 t + o(t)
\   =  \ t \idcal{H}_k(\idcal{T}) + 3 t + o(t).
\end{eqnarray*}
The third  inequality is a key property of the EF coding.
It states that, given an array of $m$ distinct integers in increasing order drawn from the universe $U = [1,u]$,
the array can be represented using $m\lceil \log \frac{u}{m} \rceil + 2m$ bits.
The fourth inequality is from convexity.
The first term of the fifth inequality follows from Lemma~\ref{lem:maxsum}, and
there are at most $t/b + \sigma^{k+1}$ sublist blocks,
and $\sum_{\omega,\mathsf{x}} \sum_{j=1}^{t_{\omega,\mathsf{x}} / b} b = t$, and
$b = \idcal{O}(\log^{1+\epsilon} t)$ for $\epsilon > 0$ for the remaining terms.
The sixth inequality follows from $z_{\omega,\mathsf{x}}[t_{\omega,\mathsf{x}}] \in [1, t_{\mathsf{x}}]$.
The last equality follows from the definition of the $k$th-order empirical entropy of $\idcal{T}$.

By Lemma \ref{lem:aux}, we can store other data structures $M$, $M_z$, $H_z$, $B_z$, $\idcal{B}_{k+1}$, $E_{k+1}$, $L_k$, $P_{k+1}$ and $C_{k}$
in $\idcal{O}( t^{\alpha} \log t) = o(t)$ bits .
We can access $\Psi(i)$ in constant time, since each step of
the computation for $\Psi(i)$ takes $\idcal{O}(1)$ time.
Thus, we can represent $\Psi$ in $t \idcal{H}_k(\idcal{T}) + 3 t + o(t)$ bits of space
and answer a query for $\Psi(i)$ in constant time.
\end{proof}

\subsection{Construction}
\label{sec:construction}

We first briefly describe how to construct the neighbor function~$\Psi$ and then present
the construction of its compressed form. The suffix array $\id{SA}$ of $\idcal{T}$ can be built
in linear time \cite{KSB2006}, and $\Psi$ can be constructed from $\idcal{T}$ and $\id{SA}$
using a linear-time method \cite{HLV2023}. We then introduce the construction of
the compressed $\Psi$ to generate the data structures described in Section \ref{sec:spaceusage}.

For simplicity during the construction of the compressed~$\Psi$, we use the temporary $(k+1)$-context array~$F$,
which
stores in slot $1 + (\omega \mathsf{x})_\sigma$ the total number of suffixes in~$\idcal{T}$ that are lexicographically
smaller than the $(k+1)$-context~$\omega\mathsf{x}$.
The interval $[F[\omega\mathsf{x}]+1, F[\omega\mathsf{x} +1]]$ corresponds to the sublist $\langle \omega,\mathsf{x} \rangle$ in which the values of $\Psi$ form a strictly increasing sequence.
The difference of two neighbor entries in~$F$ is the size of sublist $\langle \omega,\mathsf{x} \rangle$.
The space for $F$
is
$\idcal{O}( \sigma^{k+1} \log t ) = \idcal{O}(  t^{\alpha} \log t ) = o(t)$
bits
for any $k$ such that $k  \leq \alpha \log_{\sigma} t - 1$ for some $0 <\alpha < 1$,
since each entry in~$F$ needs $\log t$ bits and there are at most $\sigma^{k+1}$ entries to store.

It is simple to construct the auxiliary structures $\idcal{B}_{k+1}$, $E_{k}$, $L_k$, $C_{k}$ and $F$
in linear time.
The construction of the encoded sequence $\idcal{S}$ and other structures is given
in Algorithm \ref{alg:constructpsi}.
It runs in linear time using $\idcal{O}(t \log t)$ bits, which we show in Theorem \ref{thm:constructpsi}.

\begin{algorithm}[htbp]
\caption{$\mathsf{computeZ}(\Psi, \idcal{B}_{k+1}, E_{k}, C_k, L_k)$}
\label{alg:computeZ}
\SetAlgoNoEnd
\DontPrintSemicolon
$ i \gets  1$, \ $q \gets 1$, \ $\id{preNum} \gets 0$ \;
\While{$i \leq t$}
{
    $\id{sublistEnd}  \gets \mathsf{select}_1(\idcal{B}_{k+1}, q)$ \;
    $\id{sublistSize} \gets \id{sublistEnd} - \id{preNum}$ \;
    $\# \mathsf{x} \gets L_{k}\bigl[ \mathsf{rank}_1\bigl( C_k , 1+(E_{k}[q])_{\sigma} \bigr) \bigr]$ \;
    \For{$j \gets 0 \ \idrm{to} \ \id{sublistSize} - 1$}
    {
       $Z[i + j] \gets \Psi[i + j] - \# \mathsf{x}$ \;
    }
    $q \gets q + 1$, \ $\id{preNum} \gets \id{sublistEnd}$ \;
    $i \gets i + \id{sublistSize}$ \;
}
\Return $Z_{\Psi}$ \;
\end{algorithm}

\begin{algorithm}
\caption{$\mathsf{construct}(Z, \idcal{B}_{k+1})$}
\label{alg:constructpsi}

\SetAlgoNoEnd
\DontPrintSemicolon
$i \gets 1$, \ $q \gets 1$, \ $P_{k+1}[q] \gets 0$, \ $\id{preNum} \gets 0$ \;
\While{$i \leq t$}
{
    $\id{sublistEnd}  \gets \mathsf{select}_1(\idcal{B}_{k+1}, q)$ \;
    $\id{sublistSize} \gets \id{sublistEnd} - \id{preNum}$ \;
    $\id{sublisttemparr} \gets Z[i, i + \id{sublistSize} - 1]$ \;
    $\id{encodeSublistSize}(\id{sublisttemparr}, \id{HEFlen}, \id{MIXlen})$ \;
    $\id{sublistBesttype} \gets \id{minlentype}\{ \id{HEF}, \id{MIX} \}$ \;
    $\id{sublistBestlen} \gets \id{minlen}\{ \id{HEFlen}, \id{MIXlen} \}$ \;
    \If{$\id{sublistBesttype} = \id{HEF}$}
    {
       $\id{encodeHEF}(\idcal{S}, \id{sublisttemparr}, i)$ \;
    }
    \ElseIf{$\id{sublistBesttype} = \id{MIX}$}
    {
       $\id{encodeMIX}(\idcal{S}, \id{sublisttemparr}, q, i)$ \;
    }
    $M[q] \gets \id{sublistBesttype}$ \;
    $P_{k+1}[q + 1] \gets P_{k+1}[q] + \id{sublistBestlen}$ \;
    $q \gets q + 1$, \ $\id{preNum} \gets \id{sublistEnd}$ \;
    $i \gets i + \id{sublistSize}$ \;
}
\Return $\idcal{S}, M, M_z, H_z, B_z, P_{k+1}$ \;
\end{algorithm}

\begin{algorithm}
\SetAlgoNoEnd
\DontPrintSemicolon
\nonl \noindent \textbf{function} $\id{encodeMIX}(\idcal{S}, \id{sublisttemparr}, q, i)$ \;
$B_z[1] \gets 0$, \
$\id{\#blocks} \gets \lceil \id{sublistSize} / b \rceil$ \;
\For{$r \gets 1 \ \mathbf{to} \ \id{\#blocks} $}
{
    $\id{posend} \gets \min\{i + r \times b - 1, i + \id{sublistSize} - 1 \}$ \;
    $\id{blockarr} \gets Z[i + (r - 1) \times b, \id{posend}]$ \;
    $\id{encodeBlockSiz}(\id{blockarr}, \id{ISlen}, \id{BMlen}, \id{EFlen}, \id{HEFlen}, \id{BGlen})$  \;
    $\id{blockBesttype} \gets \id{minlentype}\{ \idrm{IS}, \id{BM}, \id{EF}, \id{HEF}, \id{BG} \}$ \;
    $\id{blockBestlen} \gets \id{minlen}\{ \id{ISlen}, \id{BMlen}, \id{EFlen}, \id{HEFlen}, \id{BGlen} \}$ \;
    \Switch{$\id{blockBesttype}$}{
       \Case{$\mathsf{IS}$}
       {
          $\id{encodeIS}(\idcal{S}, \id{blockarr})$ \;
       }
       \Case{$\mathsf{BM}$}
       {
          $\id{encodeBM}(\idcal{S}, \id{blockarr})$ \;
       }
       \Case{$\mathsf{EF}$}
       {
          $\id{encodeEF}(\idcal{S}, \id{blockarr})$ \;
       }
       \Case{$\mathsf{HEF}$}
       {
          $\id{encodeHEF}(\idcal{S}, \id{blockarr})$ \;
       }
       \Case{$\mathsf{BG}$}
       {
          $\id{encodeBG}(\idcal{S}, \id{blockarr})$ \;
       }
    }
    $H_z[r] \gets Z[i + (r - 1) \times b]$ \;
    $M_z[r] \gets \id{blockBesttype}$ \;
    $B_z[r+1] \gets B_z[r] + \id{blockBestlen}$ \;
}
\end{algorithm}

\begin{theorem}
\label{thm:constructpsi}

Given the suffix array $\id{SA}$ and the text $\idcal{T}$, we can construct
the compressed $\Psi$ in $\idcal{O}(t)$ time using $\idcal{O}(t \log t)$ bits of space.
\end{theorem}

\section{Pattern Matching}
\label{sec:patternmatching}

In this section, we use FastCSA to develop three string matching queries: count, locate and substring extract.
We implement the count algorithm \cite{HLV2023} based upon backward search \cite{Sadakane2002}.
A locate query locates the occurrence positions where $\idcal{P}$ occurs in~$\idcal{T}$
described in Section~\ref{sec:fastlocate}.
A substring extract query retrieves length-$\ell$ text substrings $\idcal{T}[\id{start},\id{start} + \ell-1]$
from a given text position $\id{start}$ described in Section~\ref{sec:extract}.

\subsection{Locate Algorithm}
\label{sec:fastlocate}

The locate query locates the $\id{occ}$ starting positions where $\idcal{P}$ occurs in~$\idcal{T}$,
given the index range $[L,R]$ in $\id{SA}$ for~$\idcal{P}$ found by the count algorithm.
To efficiently locate occurrence positions or extract text substrings, the key technique \cite{GV2005,NM2007}
is to sample the suffix array at regular text position intervals, denoted by $s$.
Let $\id{SA_{s}}$ and $\id{SA_{s}^\idrm{-1}}$ denote the sampled suffix array
and sampled inverse suffix array.
We let $D[1, t]$ denote a conceptual bit array such that $D[i] = 1$ if $\id{SA}[i]$ is a sampled suffix array value
(i.e., present in $\id{SA}_s$), and $D[i] = 0$ otherwise.
To locate the occurrence position in $\idcal{T}$ for each $i \in [L,R]$, we want to
find the text position $\id{SA}[i]$.
If the text position $\id{SA}[i]$ is not sampled, we need to walk forward on $\Psi$ iteratively
until we reach a sampled suffix array value $\id{SA}_s[k]$ for some $k$.
Let $\#\id{steps}$ be the number of steps taken. Then $\id{SA}[i] = \id{SA}_s[k] - \#\id{steps}$.
For the constant-time access of $\Psi$, we can locate each occurrence position in $\idcal{O}(s)$ time.

Consider the calculation of suffix array sampled values for each $i \in [L,R]$.
For any $j \in [L, R]$, we can walk at most $s$ steps on $\Psi$ to reach a suffix array sampled position.
Crucially, the process of locating a suffix array sample for $j$ may overlap with that
for another index $i \in [L,R]$, meaning $i$ and $j$ can share the same suffix array sample.
Given the suffix position $p(i)$ of $i$ and the number of steps (denoted $\#\id{steps}$) taken
to walk from $j$ to $i$ on $\Psi$, we can derive the suffix position $p(j)$ of $j$
by $p(i) - \#\id{steps}$.
This could reduce the number of traversal steps on $\Psi$, thereby accelerating the locate process in practice.

To facilitate this, we introduce several auxiliary structures to cache computed information.
Specifically, we maintain an array $\id{pos}[]$ to store the suffix positions for each $j \in [L, R]$.
The value of $\id{pos}[j]$ can be computed in two ways: (a) by traversing $\Psi$ using only $\id{SA}_s$;
or (b) by leveraging previously computed $\id{pos}[]$ values, augmented with
two additional arrays: $\id{pred}[]$ and $\id{dist}[]$.
The $\id{pred}$ array (of length $R - L + 1$) records, for each entry $\id{pred}[i-L]$,
the index $j$ such that $i = \Psi^k(j)$ for the first time within $[L,R]$.
The $\id{dist}$ array (also of length $R - L + 1$) stores the number of steps taken
to traverse from $j$ to $i$ on $\Psi$.
The practical query improvement is achieved by the Algorithm $\mathsf{fastLocate}$.
We initialize the entries of $\id{pos}[]$, $\id{dist}[]$ , and $\id{pred}[]$ to $-1$, $0$, and $-1$, respectively.
Theorem~\ref{thm:locate} presents the running time of the locate algorithm.

\begin{theorem}
\label{thm:locate}

Let $s = \log^{1+\epsilon} t$ for $\epsilon > 0$ be the step size for the suffix array sampling.
For the given index range in $\id{SA}$ of pattern~$\idcal{P}$, we can answer a locate query
and find the $\id{occ}$ occurrences of~$\idcal{P}$ in $\idcal{T}$
in $\idcal{O}(\id{occ} \log^{1+\epsilon} t)$ time
using $t \idcal{H}_k(\idcal{T}) + 3 t + o(t)$ bits of space for all $k$ satisfying
$k \leq \alpha \log_{\sigma} t - 1$ for some $0 <\alpha < 1$,
where $\idcal{H}_k(\idcal{T})$ denotes the $k$th-order empirical entropy of~$\idcal{T}$.
\end{theorem}

\begin{proof}
Let $[L, R]$ denote the index range in $\id{SA}$ corresponding to the suffixes with prefix $\idcal{P}$.
For each $i \in [L,R]$, our goal is to obtain the value of $\id{SA}[i]$. This value
can be computed via two approaches: one relies solely on $\Psi$, while the other
leverages precomputed results.
As can be seen in Algorithm \ref{alg:fastlocate}, the former can be implemented in lines $4$--$15$
to obtain a $\id{SA}[i]$ value in $\idcal{O}(s)$ time, whereas
the latter is realized in lines $16$--$24$ in constant time per value.
We can access each value of $\id{Psi}$ in constant time.
Therefore, the worse-case running time for obtaining a value of $\id{SA}[i]$ is
$ \idcal{O}( \log^{1+\epsilon} t)$, for $s = \log^{1+\epsilon} t$ for $\epsilon > 0$.

We can represent $\Psi$ in $t \idcal{H}_k(\idcal{T}) + 3 t + o(t)$ bits by Theorem~\ref{thm:psi}.
There are at most $1 + t/s$ sampled values in~$\id{SA}_s$.
We can store $\id{SA}_s$
in
$(t/s+1) \lceil \log t \rceil
= \idcal{O}\bigl( \bigl(t / (\log^{1+\epsilon} t) +1 \bigr) \log t \bigr)
= \idcal{O}\bigl( t/{\log^{\epsilon} t} \bigr)
= o(t)$
bits for $s= \log^{1+\epsilon} t $ for $\epsilon > 0$.
There are similarly at most $d = (t/s +1)$~1s in $D$, and by Fact~\ref{RRR} in Section~\ref{sec:concepts}
and the bound $\log\bigl( 1 / (1-x)\bigr) = \idcal{O}(x)$ for $|x|<1$, we can store~$D$
in
\begin{eqnarray*}
\lefteqn{ {(1 + t/s)} \log \bigl( t / (1 + t/s) \bigr) + {\bigl(t (1 - 1/s) - 1\bigr)} \log \bigl(t / \bigl(t (1 - 1/s) - 1\bigr) \bigr)
+ o(1 + t/s) + \idcal{O}(\log \log t)} \\
& = & o(t) + \idcal{O} \bigl(t (1 - 1/s) {\log \bigl(1 / (1 - 1/s) \bigr)} \bigr) + o(t)
\ =  \  \idcal{O}(t/s) + o(t)\ = \ o(t) \ \idrm{bits} \hspace{2.6cm}
\end{eqnarray*}
and support
$\mathsf{rank}_1(D, \cdot)$ and $\mathsf{select}_1(D, \cdot)$ in $\idcal{O}(1)$ time.
Thus the total space required by the search is $t \idcal{H}_k(\idcal{T}) + 3 t + o(t)$ bits of space.
\end{proof}

\begin{minipage}{0.48\textwidth}
\begin{algorithm}[H]
\caption{$\mathsf{fastLocate}$($L, R, \Psi, \id{SA}_s,  D$)}
\label{alg:fastlocate}
\SetAlgoNoEnd
%\PrintSemicolon
\DontPrintSemicolon
   $\id{pos}[1, R-L+1] \gets [-1\ \cdotp\cdotp -1]$ \;
   $\id{dist}[1, R-L+1] \gets [0\ \cdotp\cdotp 0]$ \;
   $\id{pred}[1, R-L+1] \gets [-1\ \cdotp\cdotp -1]$ \;
   \For{$j \gets L\ \idrm{to}\ R$}
   {
      $\id{flag} \gets 0,\ i \gets j,\ \id{step} \gets 0$ \;
      \While{$D[i] \neq 1$}
      {
          $i \gets \Psi[i]$ \;
          $\id{step} \gets \id{step} + 1$ \;
          \If {$L \leq i \leq R$}
          {
             $\id{dist}[j-L+1] \gets \id{step}$ \;
             $\id{pred}[i-L+1] \gets j$, \
             $\id{flag} \gets 1$ \;
             $\idrm{\bf break}$ \;
          }
      }
      \If{$\id{flag} = 0$}
      {
         $i \gets \id{rank}_{1}(D,i)$ \;
         $\id{pos}[j-L+1] \gets (\id{SA}_{s}[i] - \id{step}) \hmod t$ \;
      }
   }
   \For{$i \gets L\ \idrm{to}\ R $}
   {
      \If{$\id{pos}[i-L+1] \neq -1$}
      {
         $q \gets i$ \;
         \While {$\id{pred}[q-L+1] \neq -1$}
         {
            $\id{result} \gets \id{pos}[q-L+1]$ \;
            $j \gets \id{pred}[q-L+1]$ \;
            $\id{step} \gets \id{dist}[j-L+1]$ \;
            $\id{pos}[j-L+1] \gets \id{result} - \id{step}$ \;
            $\id{pred}[q-L+1] \gets -1$, \
            $q \gets j$ \;
         }
      }
   }
\Return $\id{pos}$ \;
\end{algorithm}
\end{minipage}
\hspace{18pt}
\begin{minipage}{0.46\textwidth}
\begin{algorithm}[H]
\caption{$\mathsf{Extract}(\id{start}, \ell, \Psi, \id{SA}^{-1}_s,  D )$}
\label{alg:extract}
\SetAlgoNoEnd
\DontPrintSemicolon
   $i \gets \mathsf{transform}(\id{start})$ \;
   $\id{substr} \gets \mathsf{retrieve}(i, \ell)$ \;
   \Return $\id{substr}$ \;
 \vskip8pt
\setcounter{AlgoLine}{0}
\nonl \noindent \textbf{procedure} $\mathsf{retrieve}(i, \ell$) \;
   \For{$j \gets 1 \ \idrm{to} \ \ell$}
   {
      $\id{temp} \gets E_{k+1}[\mathsf{rank}_1(\idcal{B}_{k+1},i)]$ \;
      $\id{substr}[j] \gets \id{temp}[1]$ \;
      $i \gets \Psi[i]$  \;
   }
   \Return $\id{substr}[1, \ell]$ \;

 \vskip8pt
 \SetAlgoNoEnd
\DontPrintSemicolon
\setcounter{AlgoLine}{0}
\nonl \noindent \textbf{procedure} $\mathsf{transform}(\id{start})$ \;
   $i' \gets \id{SA}_s^{-1}[\lceil \id{start}  / s \rceil]$ \;
   $i \gets \mathsf{select}_1(D, i')$ \;
   $\id{step} \gets \id{start} \hmod s - 1$ \;
   \For{$j \gets 1 \ \idrm{to} \ \id{step} $}
   {
      $i \gets \Psi[i]$ \;
   }
   \Return $i$ \;
\end{algorithm}
\end{minipage}

\begin{example}[locate query]
\label{eg:fastlocate}

Using the suffix array sampling method the same as in \cite{HLV2023}, for the text~$\idcal{T}$
shown in Table~\ref{tab:psi},
we have $D = [1,0,1,0,0,0,0,0,0,0,1,0,0,0,1,0,1,0,0,0,0,0,0,1,0,0]$ and $\id{SA}_s = [26,16,11,1,6,21]$
for sampling step size $s = 5$.
Given the index range $[L, R] = [11, 13]$ in $\id{SA}$ for~$\idcal{P} = \mathsf{akah}$ found
by the count algorithm~\cite{HLV2023}.
We use $\mathsf{fastLocate}$ to locate $\id{occ} = R - L + 1 = 3$ positions where $\idcal{P}$ occurs in~$\idcal{T}$.
For each $j \in  \{11, 12, 13 \}$ in the {\bf for} loop at line 4, we execute a {\bf while} loop.
Since $D[11] = 1$ for $j = 11$, the corresponding suffix array position is sampled, and
we exit the while loop.
Then we perform $i = \mathsf{rank}_1(D, i) = \mathsf{rank}_1(D, 11) = 3$,
and $\id{pos}[1] = \id{pos}[j - L + 1] = (\id{SA}_s[i] - \id{step}) \hmod t = (\id{SA}_s[3] - 0) \hmod 26 = 11$
at line 15.

For $j = 12$, since $D[i] = D[12] \neq 1$, we have $i = \Psi(i) = \Psi(12) = 23$ and $\id{step} = 1$,
then proceed to the next iteration.
As $D[i] = D[23] \neq 1$, then $i = \Psi(i) = \Psi(23) = 6$ and $\id{step} = 2$.
We continue the next iteration, $i = \Psi(i) = \Psi(6) = 17$ and $\id{step} = 3$.
As $D[i] = D[17] = 1$, we exit the while loop.
Then we perform $i = \mathsf{rank}_1(D, i) = \mathsf{rank}_1(D, 17) = 5$,
and $\id{pos}[2] = (\id{SA}_s[i] - \id{step}) \hmod t = (\id{SA}_s[5] - 3) \hmod 26 = 6 - 3 = 3$.
Similarly, we can derive $\id{pos}[3] = (\id{SA}_s[6] - 1) \hmod 26 = 20 - 1 = 20$.
Accordingly, we return the $\id{pos} = [11, 3, 20]$, which contains the three occurrences
of $\idcal{P} = \mathsf{akah}$ in $\idcal{T}$.

\end{example}

\subsection{Substring Extraction}
\label{sec:extract}

In this section, we address the problem of extracting a text substring $\idcal{T}[\id{start}, \id{start} + \ell-1]$  of length-$\ell$ from a given text position $\id{start}$. We sample the inverse suffix array
$\id{SA}^{-1}$ following the approach outlined in \cite{HLV2023}. The core idea
is to map a suffix index $i$ in $\idcal{T}$ to its corresponding rank in $\id{SA}$, and then
retrieve the substring $\idcal{T}[\id{start}, \id{start} + \ell-1]$ via traversal of $\Psi$.
The first step is executed by the $\mathsf{transform}$ procedure, and the second step
by the $\mathsf{retrieve}$ procedure --- both of which are presented in Algorithm \ref{alg:extract}.
The $\mathsf{transform}$ runs in $\idcal{O}(s)$ time, and the $\mathsf{retrieve}$ runs
in $\idcal{O}(\ell)$ time.
Using a similar argument as we do for the locate algorithm, we obtain the running time
of the text substring extract algorithm, which we present in Theorem~\ref{thm:extract}.

\eat{
{\color {blue} With $E^k$ and $\idcal{B}^k$ }, we can perform an extraction of $k = \lfloor \alpha \log_{\sigma} t \rfloor -1$ symbols at a time, leading to asymptotically faster extract time.
The extract time is proportional to the number of words in the extracted string
rather than to the larger number of symbols in the extracted string.
The key point is to map a suffix index~$i$ in $\idcal{T}$ to a $k$-context so as to get
the length-$k$ substring, which is equivalent to identifying the position in~$E^k$.
This can be done by performing a $\mathsf{rank}_1$ query on~$\idcal{B}^k$
and by using $E^k$ together with $\idcal{B}^k$ to implement the extraction of the $k$ symbols.
} %END EAT

\begin{theorem}
\label{thm:extract}

Let $s = \log^{1+\epsilon} t$ for $\epsilon > 0$ be the step size for the inverse suffix array sampling.
Given text position $\id{start}$ and length $\ell$, we can extract text substring $\idcal{T}[\id{start}, \id{start} + \ell-1]$
in $\idcal{O}(\ell + \log^{1+\epsilon} t )$ time using $t \idcal{H}_k(\idcal{T}) + 3 t + o(t)$ bits
of space for and $k \leq \alpha \log_{\sigma} t - 1$ for some $0 <\alpha < 1$,
where
$\idcal{H}_k(\idcal{T})$ denotes the $k$th-order empirical entropy of~$\idcal{T}$.
\end{theorem}

\begin{example}[substring extraction]
\label{eg:extract}

Using the same inverse suffix array sampling method in \cite{HLV2023},
$D = [1,0,1,0,0,0,0,0,0,0,1,0,0,0,1,0,1,0,0,0,0,0,0,1,0,0]$
and $\id{SA}^{-1}_s = [4,5,3,2,6,1]$ for $s = 5$ for the text~$\idcal{T}$ shown in Table~\ref{tab:psi}.
$E_{k+1}[1,13] = \mathsf{[\#ak, aaa, aak, aha, ak\#, aka, haa, hah, hak, k\#a, kaa, kah, kak]}$;
the entry denotes the nonempty sublist $\langle \omega, \mathsf{x} \rangle$ lexicographically
by context $\omega$ and then $k$-context~$\mathsf{x}$ for $k = 2$,
and $\idcal{B}_{k+1}[1,26] = [1 \ 1 \ 01 \ 0001 \ 1 \ 000001 \ 1 \ 1 \ 01 \ 1 \ 1 \ 001 \ 01]$.
To extract substring $\idcal{T}[\id{start}, \id{start} + \ell-1] = \idcal{T}[12, 14]$
for $\id{start} = 12$ and $\ell = 3$,
we first employ $\mathsf{transform}$ to compute the rank in $\id{SA}$ of the given text position $\id{start} = 12$.
The index in $\id{SA}$ of the nearest inverse suffix array sampling
is determined by $i = \mathsf{select}_1(D, i')$, where
$i' = \id{SA}^{-1}_s[\lceil \id{start}/s \rceil]
= \id{SA}^{-1}_s[\lceil 12/5 \rceil] = 3$.
So, $ i = \mathsf{select}_1(D, i') = \mathsf{select}_1(D, 3) = 11$.
As $\id{step} = \id{start} \hmod s - 1 = 12 \hmod 5 - 1 = 1$, we walk one step on $\Psi$
to get $\Psi(i) = \Psi(11) = 22$ and return $i = 22$ as the rank in $\id{SA}$ of
the given text position $\id{start}$.

We then call $\mathsf{retrieve}$ to extract the desired string using $E_{k+1}$ and $\idcal{B}_{k+1}$
by travelling $\ell = 3$ times on $\Psi$.
As
$\id{temp} = E_{k+1}[\mathsf{rank}_1(\idcal{B}_{k+1}, i)]
          = E_{k+1}[\mathsf{rank}_1(\idcal{B}_{k+1}, 22)]
          = E_{k+1}[11] = \mathsf{kaa}$,
we have $\id{substr}[1] = \id{temp}[1] = \mathsf{k}$.
Then we walk one step on $\Psi$ to get $\Psi(22) = 5$ and compute
$\id{temp} = E_{k+1}[\mathsf{rank}_1(\idcal{B}_{k+1},5)]
          = E_{k+1}[3] = \mathsf{aak}$, we have $\id{substr}[2] = \mathsf{a}$.
We finally walk one step on $\Psi$ to get $\Psi(5) = 16$ and compute
$\id{temp} = E_{k+1}[\mathsf{rank}_1(\idcal{B}_{k+1},16)]
          = E_{k+1}[7] = \mathsf{haa}$, we have $\id{substr}[3] = \mathsf{h}$.
Hence, we return $\id{substr} = \mathsf{kah}$ as the desired substring $\idcal{T}[12, 14]$.
\end{example}

\section{Experimental Evaluation and Results Analysis}
\label{sec:experiments}

To comprehensively evaluate the performance of FastCSA, this section presents and analyzes
experimental results obtained on three representative datasets: general texts,
highly repetitive texts, and large semi-structured texts. We further compare
and assess its performance in space usage and query time against mainstream industrial-grade
CSA and FM-Index implementations.

\subsection{Experimental setting, Datasets, and Measure}
\label{sec:datasets}

The implementation and comparisons were compiled in the machine with following system environment.
A Dell Tower 7910 workstation was used as the running machine, equipped with 2 Intel(R) Xeon(R)
CPU E5-2650 v4\@2.20GHz and 192GB of memory, with the operating system being Ubuntu 20.04.6 LTS.
The FastCSA implementation was done in C++20 and compiled using g++13.1 with the -O3 optimization option.
The code is available on GitHub (\url{https://github.com/Hongweihuo-Lab/FastCSA}).

\begin{table}[htbp]
\centering
\caption{Statistics and distribution for the tested data sets.}
\label{tab:textstatic}

\small
\begin{tabularx}{0.78\textwidth}{p{46pt}<{\raggedright}@{}*{5}{R}@{}}
\toprule \rule{0em}{1em}
 dataset   & $t/2^{20}$  &  $\sigma$  & 1-gap ($\%$) \cite{HLV2023} & \idrm{ARL}\ $^{*}$ & \#sublists$^{\dag}$
    \\ \midrule \rule{0em}{1em}
 DNA       & 386    & 16   & 39.71  & 2.14   & 160   \\ \rule{0em}{0.8em}
 proteins  & 1130   & 27   & 62.68  & 4.87   & 666   \\ \rule{0em}{0.8em}
 english   & 2108   & 239  & 70.21  & 4.33   & 17295 \\ \rule{0em}{0.8em}
 sources   & 202    & 230  & 77.28  & 8.25   & 9541  \\ \rule{0em}{0.8em}
 dblp.xml  & 283    & 97   & 86.14  & 21.48  & 7200  \\ \rule{0em}{0.8em}
 para      & 410    & 5    & 96.35  & 29.83  & 28    \\ \rule{0em}{0.8em}
 influenza &148     &15    & 98.05  & 76.05  & 128   \\ \rule{0em}{0.8em}
 kernel    & 247    & 160  & 98.91  & 95.12  & 7125  \\ \rule{0em}{0.8em}
 einstein.en & 446  & 139  & 99.93  & 2288.05 & 4549  \\ \rule{0em}{0.8em}
 enwiki    & 22613  & 211  & 70.79  & 4.12   & 28083  \\
\bottomrule  % \cline{1-5}
\end{tabularx}
\begin{tablenotes}
\item[*]
\hspace{-8pt}
$^{\dag}$ Number of nonempty sublists $\langle \omega,\mathsf{x} \rangle$ when $k=1$.
$^{*}$
Average IS length (ARL) is defined as the total length of all IS divided by the number of IS
in all nonempty sublists $\langle \omega,\mathsf{x} \rangle$ for $\omega \in \Sigma$ and $\mathsf{x} \in \Sigma^{k}$ for some $k$.
\end{tablenotes}
\end{table}

{\bf Datasets.}
The selected datasets include:
(1) General text data (dna, proteins, english, sources);
(2) Highly repetitive text data (para, influenza, kernel, einstein.en); and
(3) Semi-structured text datasets (dblp.xml, enwiki).
The general text data and the dblp.xml datasets come from
the $\id{Pizza\&Chili\ Corpus}$\footnote{\url{https://pizzachili.dcc.uchile.cl/texts.html}};
the highly repetitive text datasets come from
the $\id{Repetitive\ Corpus}$\footnote{\url{https://pizzachili.dcc.uchile.cl/repcorpus.html}\label{repetitive}};
and the semi-structured text dataset enwiki comes from
Kaggle\footnote{\url{https://www.kaggle.com/datasets/ltcmdrdata/plain-text-wikipedia-202011}}.
All JSON files in the dataset  enwiki  are flattened and then concatenated sequentially into a single
large text string.
The statistical information of these datasets is shown in Table~\ref{tab:textstatic}.

{\bf Baselines.} We compare FastCSA against the following state-of-the-art baseline algorithms:
\begin{itemize}
\item
$\mathsf{Sada\emph{-}CSA}$~\cite{Sadakane2003}, the early CSA practical implementation.

\item
$\mathsf{RLCSA}$~\cite{MNSV2010}, the early CSA  practical implementation for highly repetitive datasets,
and we used its current version of May 2016.\footnote{\url{https://jltsiren.kapsi.fi/rlcsa}}

\item
$\mathsf{FMI\emph{-}Hybrid}$~\cite{GKK2019,KKP2014}, a recent \mbox{FM-Index} implementation
using fixed-block boosting techniques.\footnote{\url{https://github.com/simongog/sdsl-lite}}

\item
$\mathsf{GeCSA}$~\cite{HLV2023}, a recent CSA implementation for both general texts
and highly repetitive texts, with a new run-length $\delta$ code for the gap sequence
of $\Psi$.\footnote{\url{https://codeocean.com/capsule/3554560/tree/v1}}

\item
$\mathsf{FM\emph{-}Adaptive}$~\cite{HHLV2025}, a very recent  FM-Index implementation
by introducing the gap $\gamma$ code in the bit arrays of the wavelet tree.\footnote{\url{https://codeocean.com/capsule/9070718/tree/v1}}

\item
$\mathsf{SR\emph{-}CSA2}$ \cite{CGN2025}, a variant of the r-index \cite{GNP2020}, complemented by subsampling
of text positions, designed for highly repetitive texts.
Unlike RLCSA, it does not provide substring extraction query experiments in their paper.\footnote{\url{https://github.com/duscob/sr-index}}

\item
$\mathsf{FastCSA}$, our method described in this paper.
FastCSA  introduces the novel HEF code that effectively captures text distribution,
and is applicable to both general and highly repetitive texts.
\end{itemize}

Cobas et al. \cite{CGN2025} claimed in their abstract that SR-CSA outperforms
SR-Index / r-index in experiments on repetitive texts. Accordingly, we include
the SR-CSA2 as a baseline method.
Since  SR-CSA adopted sampling values $s = 4, 8, 16, 32, 64$ in its experiments,
we employ $s = 8, 16, 32$ in the comparative evaluation.
However, unlike RLCSA~\cite{MNSV2010}, SR-CSA2 \cite{CGN2025} only supports the count and locate implementations
and lacks the substring extraction functionality implementation, we cannot include it
in our experimental evaluation of substring extraction performance.

All other full-text indexes included in our experimental comparisons incorporate data structures
that  simultaneously support all three fundamental queries for the full-text indexing:
counting, locating, and substring extraction.
Given that these indexes adopt distinct sampling strategies for suffix arrays and inverse suffix arrays,
we configure unified parameters to ensure a fair space–time tradeoff comparison. Specifically,
we set the suffix array sampling step $s$ and the corresponding inverse suffix array sampling step $d$
(adopting default configurations). This setup fully accounts for the space overhead introduced
by the two sampling schemes of all competitors during performance evaluation.
We aim to avoid extreme cases where an index achieves fast query speed at the cost of excessive space overhead,
and vice versa.

{\bf Parameter setting.}
We Let $b$ denote the block size and $s$ ($d$) denote the (inverse) suffix array sampling step size.
We use the following parameter configurations for index construction:
\begin{itemize}
\item
$b = 128$, $s = 32, 64, 128$, $d = 16s$ for Sada-CSA;

\item
$b = 64$, $s = 32, 64, 128$, $d = s$ for RLCSA;

\item
$b = 64$,  sampling parameter $s = 8, 16, 32$ for SR-CSA2;

\item
$b = 256$, $s = 32, 64, 128$, $d = 2s$ for FMI-Hybrid;

\item
$b = 256$, $s = 64, 128, 256$, $d = s$ for GeCSA and FM-Adaptive;

\item
$b = 256$, $s = 64, 128, 256$, $d = s$, $k = 1$ for FastCSA.
\end{itemize}
The remaining configurations use the default settings for each respective index.

There is no notion of blocks in HEF-encoded sublists; block partitioning
only exists in MIX-encoded sublists.
This differs from previous methods such as \cite{HLV2023}, which perform block encoding directly
on $\Sigma$-lists.
Specifically, the way MIX-encoded sublists function in general texts is analogous to
how GeCSA \cite{HLV2023} operates in such texts.
Section 5.2 (Effect of Block Size $b$) in \cite{HLV2023} details
the trade-off of block size $b$ with respect to query time and space occupancy.
In implementation, we fix block size $b = 256$ for a cache-friendly memory layout for fast access.

Additionally, we fix $k = 1$ in the experiments, since the auxiliary data structures ---
whose space overhead we analyze in Lemma \ref{lem:aux} --- occupy significantly more space
as $k$ increases, particularly for large alphabets.
Table \ref{tab:textstatic} reports the number of sublists $\langle \omega,\mathsf{x} \rangle$
across each dataset for $k = 1$.
As shown in the table, the number of sublists increases substantially with the alphabet size $\sigma$,
and the same applies to the auxiliary data structures.

{\bf Metrics.}
We compare FastCSA against alternative baselines in two main dimensions:
compression ratio and retrieval efficiency.
The compression ratio is defined as the ratio of the index size to the input size.
For the retrieval efficiency evaluation, we measure the average time per query needed
by separately executing three fundamental queries: count, locate and substring extract.

In our experiments, we randomly sampled $5,000$ patterns of length $20$ from the input text
as queries for subsequent count and locate operations. Each test was repeated $10$ times, and
the average time was computed as the count or locate query latency for that index.
For the extract tests, we randomly selected $5,000$ positions within the original text as query inputs.
Each query extracted $20$ consecutive bytes starting from the given position.
This process was also repeated $10$ times, with the average time taken as the extract query latency.

For the sake of brevity, in the following discussion, when necessary,
we use CSA family to denote those CSAs that support all three fundamental queries.
It sometimes includes Sada-CSA and sometimes not, depending on the context, since
Sada-CSA cannot work on some datasets.
And we use FM-Index family to denote FMI-Hybrid and FM-Adaptive.

\subsection{Encoding Schemes and Space Efficiency Analysis}
\label{sec:analysis}

To quantitatively evaluate the effectiveness of our proposed sublist encoding schemes
--- HEF and MIX --- designed to optimize storage utilization by exploiting distinct
redundancy patterns, we conducted experiments on diverse datasets (Table~\ref{tab:textstatic})
using two key metrics:
the proportion of sublists encoded as HEF or MIX relative to the total number of sublists,
and the space occupancy ratio relative to the total encoded length.
Their analysis is shown in Section \ref{sec:hefmix}.

\subsubsection{HEF vs. MIX}
\label{sec:hefmix}

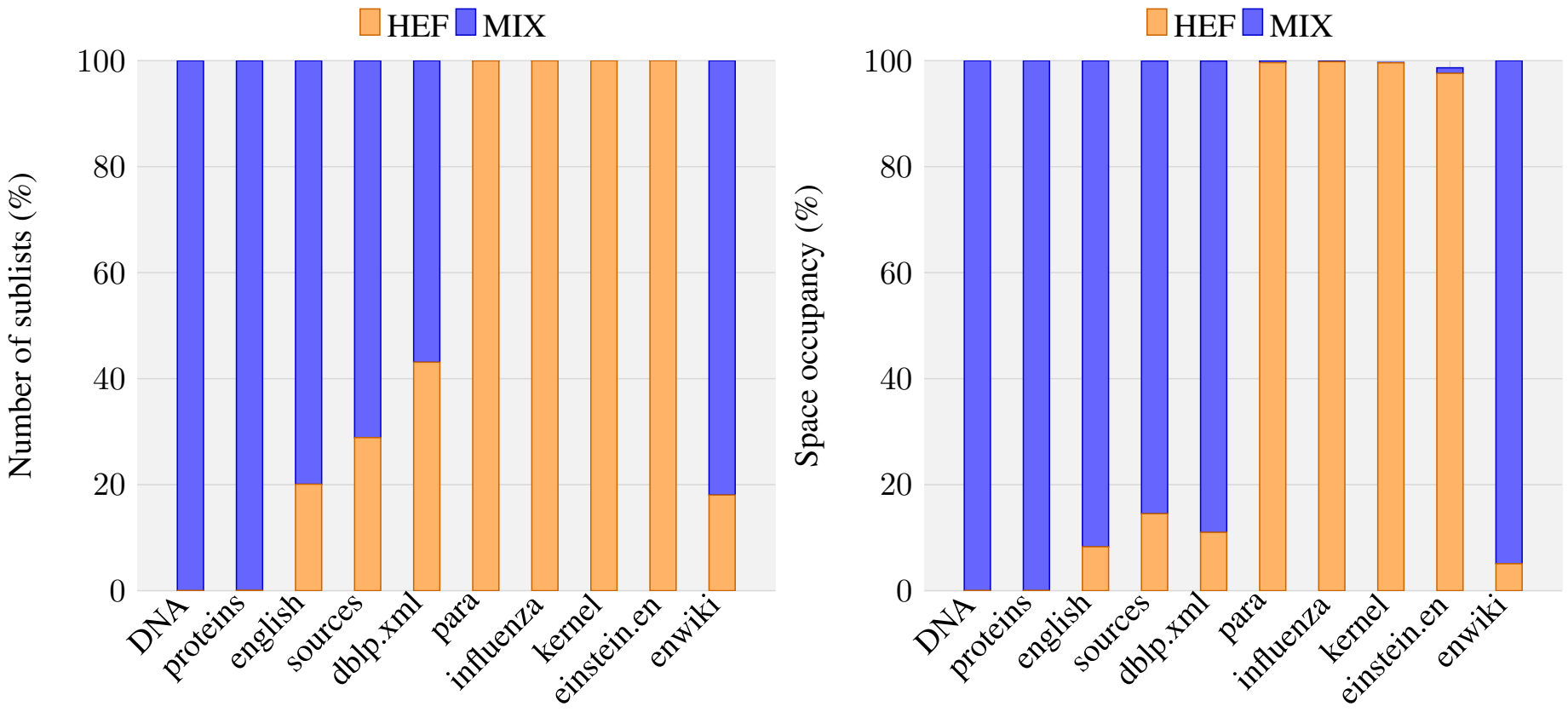
\begin{figure*}[t]
\centering

\resizebox{0.74\textwidth}{!}{%
\begin{tikzpicture}
\begin{axis}[
	ybar stacked,
	bar width=8pt,
	legend style={at={(0.5,1.01)}, anchor=south, legend columns=-1,draw=none},
    ylabel={Number of sublists (\%)},
    ymin=0,
    ymax=100,
    symbolic x coords={DNA, proteins, english, sources, dblp.xml, para, influenza, kernel, einstein.en, enwiki},
    xtick=data,
    x tick label style={rotate=45, anchor=east},	
    % --- Gridlines and Background ---
    grid=major,
    grid style={gray!30},
    axis background/.style={fill=gray!10}, % Light gray background, highlight the chart
    % --- Remove chart borders (acmart style) ---
    axis line style={draw=none},
    tick style={draw=none},
]

\addplot+[
      fill=orange!60!white,    % Fill color: orange
      draw=orange!80!black,    % Border color: dark orange
      mark=none,
%      error bars/y dir=both, error bars/y explicit,
]
coordinates {(DNA, 0.001) (proteins, 0.040) (english, 20.085) (sources, 28.875)
             (dblp.xml, 43.100) (para, 99.976) (influenza, 99.995) (kernel, 99.998) (einstein.en,99.999)
             (enwiki, 18.045)};
\addlegendentry{HEF};

\addplot+[
      fill=blue!60!white,     % Fill color: blue
      draw=blue!80!black,     % Border color: dark blue
      mark=none,
]
coordinates {(DNA, 99.998) (proteins, 99.960) (english, 79.915) (sources, 71.126)
             (dblp.xml, 56.900) (para, 0.024) (influenza, 0.006) (kernel, 0.002) (einstein.en, 0.002)
             (enwiki, 81.955)};
\addlegendentry{MIX};
%\legend{HEF,MIX}
\end{axis}
\end{tikzpicture}
\begin{tikzpicture}
\begin{axis}[
	ybar stacked,
	bar width=8pt,
	legend style={at={(0.5,1.01)}, anchor=south, legend columns=-1,draw=none},
    ylabel={Space occupancy (\%)},
    ymin=0,
    ymax=100,
    symbolic x coords={DNA, proteins, english, sources, dblp.xml, para, influenza, kernel, einstein.en, enwiki},
    xtick=data,
    x tick label style={rotate=45, anchor=east},	
    % --- Gridlines and Background ---
    grid=major,
    grid style={gray!30},
    axis background/.style={fill=gray!10}, % Light gray background, highlight the chart
    % --- Remove chart borders (acmart style) ---
    axis line style={draw=none},
    tick style={draw=none},
]

\addplot+[
      fill=orange!60!white,    % Fill color: orange
      draw=orange!80!black,    % Border color: dark orange
      mark=none,
%      error bars/y dir=both, error bars/y explicit,
]
coordinates {(DNA, 0.005) (proteins, 0.017) (english, 8.284) (sources, 14.528)
             (dblp.xml, 11.009) (para, 99.621) (influenza, 99.803) (kernel, 99.592) (einstein.en,97.616)
             (enwiki, 5.088)};
\addlegendentry{HEF};

\addplot+[
      fill=blue!60!white,     % Fill color: blue
      draw=blue!80!black,     % Border color: dark blue
      mark=none,
]
coordinates {(DNA, 99.994) (proteins, 99.981) (english, 91.708) (sources, 85.419)
             (dblp.xml, 88.939) (para, 0.371) (influenza, 0.156) (kernel, 0.072) (einstein.en, 1.038)
             (enwiki, 94.910)};
\addlegendentry{MIX};

%\legend{HEF,MIX}
\end{axis}
\end{tikzpicture}
} % END RESIZE

\caption{Proportion of the number of the HEF- and MIX-encoded sublists relative to
the total number of sublists (left), and their space occupancy as a percentage of the total
encoded size for the sublists (right) for the datasets shown in Table~\ref{tab:textstatic}.
The space occupancy for the auxiliary structures described in Section \ref{sec:finalstructure}
is not presented here, as it accounts for only an extremely small proportion below $0.3\%$.
The only exception is einstein.en, with an occupancy of $1.346\%$.}  \label{fig:sublistprop}
\end{figure*}

Figure \ref{fig:sublistprop} indicates that MIX encoding outperforms others on general and semi-structured texts, while HEF is superior for highly repetitive datasets. Both methods exhibit similar trends in space overhead:
HEF has higher occupancy on repetitive data, and MIX on general data.

On general datasets (DNA, proteins, english and sources), MIX is dominant.
For the DNA dataset specifically, MIX covers $99.998\%$ of sublists with a space occupancy of $99.994\%$.
General text sublists lack long consecutive increments, so MIX -- which adopts uniform partitioning
and combined encoding -- effectively captures local features to boost compression.

For highly repetitive corpora (para, influenza, kernel, einstein.en), HEF takes the lead,
with its proportion and space occupancy above $99.9\%$. Repetitive structures create long increment sequences
in sublists (see Table \ref{tab:textstatic}), allowing HEF to achieve better space efficiency than MIX.
Semi-structured data like dblp.xml and enwiki lie in the middle, with both encodings
holding notable shares. In dblp.xml, MIX accounts for $56.9\%$ of sublist space cost, and HEF for $43.1\%$.

These results indicate that MIX encoding better models symbol distributions in general datasets,
yielding shorter encodings, whereas HEF is more effective for repetitive data due to its efficient
representation of long incremental sequences in the $\Psi$ sequence.
Semi-structured data such as  dblp.xml show intermediate behavior,
with both methods occupying moderate space. The complementary strengths of HEF and MIX
across different data characteristics provide strong empirical support for the efficacy
of a mixed encoding strategy in compression tasks.

\subsubsection{MIX-encoded Sublists}
\label{sec:mixedsublist}

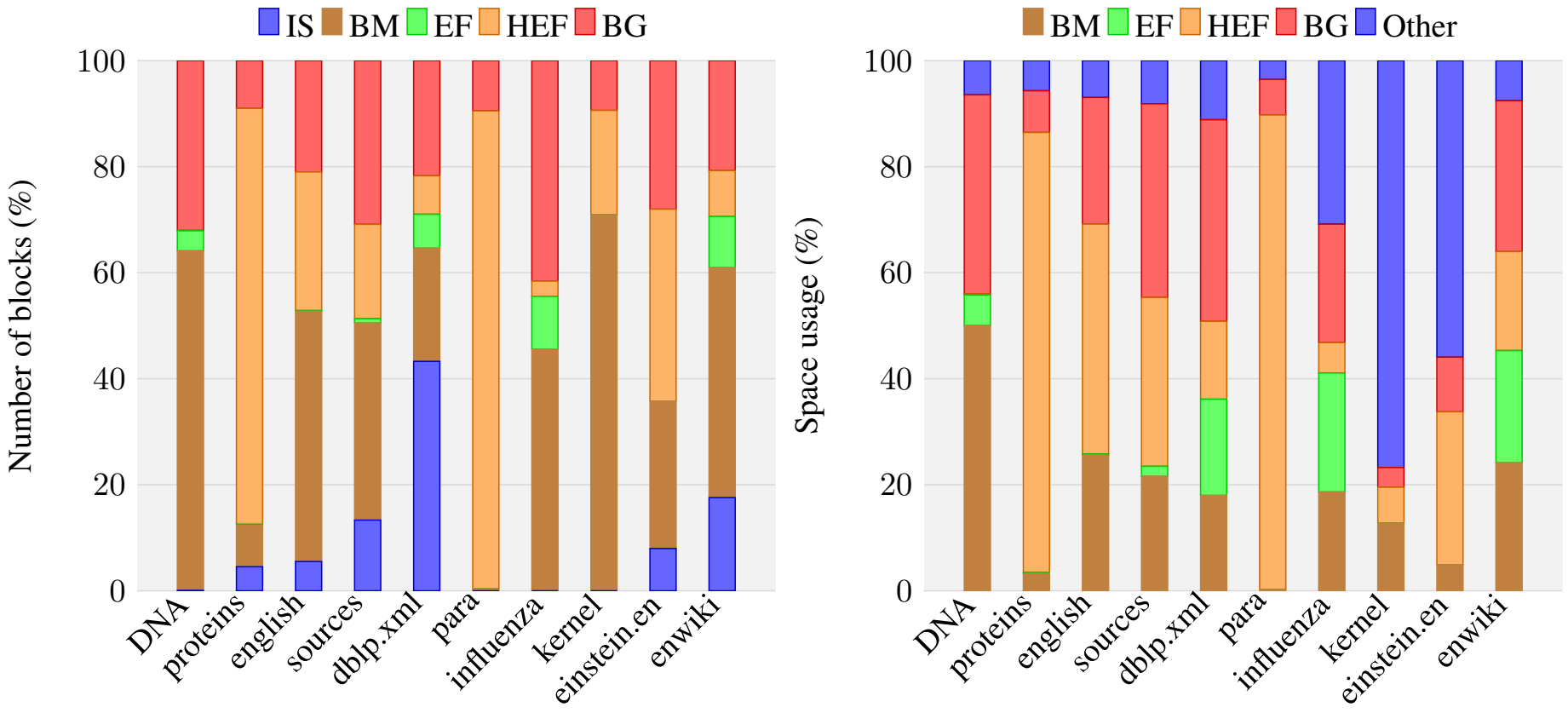
\begin{figure*}[htbp]
%0.4\textwidth/10
\centering

\resizebox{0.74\textwidth}{!}{%
\begin{tikzpicture}
\begin{axis}[
	ybar stacked,
	bar width=8pt,
    legend style={at={(0.5,1.01)}, anchor=south, legend columns=-1,draw=none},
    ylabel={Number of blocks (\%) },
    ymin=0,
    ymax=100,
    symbolic x coords={DNA, proteins, english, sources, dblp.xml, para, influenza, kernel, einstein.en, enwiki},
    xtick=data,
    x tick label style={rotate=45, anchor=east},
    grid=major,
    grid style={gray!30},
    axis background/.style={fill=gray!10}, % Light gray background, highlight the chart
    axis line style={draw=none},
    tick style={draw=none},	
]

\addplot+[
    fill=blue!60!white,     % Fill color: blue
    draw=blue!80!black,     % Border color: dark blue
    mark=none,
]
coordinates {(DNA, 0.034) (proteins, 4.530) (english, 5.508) (sources, 13.328)
             (dblp.xml, 43.272) (para, 0.000) (influenza, 0.000) (kernel, 0.000) (einstein.en,7.973)
             (enwiki, 17.564)};
\addlegendentry{IS}

\addplot+[
    fill=brown,       % Fill color: brown
    draw=brown,       % Border color: dark brown
    mark=none,
]
coordinates {(DNA, 64.082) (proteins, 7.832) (english, 47.207) (sources, 37.177)
             (dblp.xml, 21.352) (para, 0.351) (influenza, 45.591) (kernel, 70.916) (einstein.en, 27.811)
             (enwiki, 43.390)};
\addlegendentry{BM}

\addplot+[
    fill=green!60!white,     % Fill color: green
    draw=green!80!black,     % Border color: dark green
    mark=none,
]
coordinates {(DNA, 3.787) (proteins, 0.186) (english, 0.142) (sources, 0.828)
             (dblp.xml, 6.404) (para, 0.000) (influenza, 9.948) (kernel, 0.000)  (einstein.en, 0.000)
             (enwiki, 9.664)};
\addlegendentry{EF}

\addplot+[
    fill=orange!60!white,    % Fill color: orange
    draw=orange!80!black,    % Border color: dark orange
    mark=none,
]
coordinates {(DNA, 0.089) (proteins, 78.440) (english, 26.150) (sources, 17.776)
             (dblp.xml, 7.249) (para, 90.157) (influenza, 2.872) (kernel, 19.697)  (einstein.en, 36.188)
             (enwiki, 8.629)};
\addlegendentry{HEF}

\addplot+[
    fill=red!60!white,       % Fill color: red
    draw=red!80!black,       % Border color: dark red
    mark=none,
]
coordinates {(DNA, 32.008) (proteins, 9.012) (english, 20.993) (sources, 30.891)
             (dblp.xml, 21.724) (para, 9.492) (influenza, 41.590) (kernel, 9.387)  (einstein.en, 28.029)
             (enwiki, 20.753)};
\addlegendentry{BG}
%\legend{IS,BM,EF,HEF,BG}
\end{axis}
\end{tikzpicture}
\begin{tikzpicture}
\begin{axis}[
	ybar stacked,
	bar width=8pt,
    legend style={at={(0.5,1.01)}, anchor=south, legend columns=-1,draw=none},
    ylabel={Space usage (\%) },
    ymin=0,
    ymax=100,
    symbolic x coords={DNA, proteins, english, sources, dblp.xml, para, influenza, kernel, einstein.en, enwiki},
    xtick=data,
    x tick label style={rotate=45, anchor=east},
    % --- Gridlines and Background ---
    grid=major,
    grid style={gray!30},
    axis background/.style={fill=gray!10}, % Light gray background, highlight the chart
    % --- Remove chart borders (acmart style) ---
    axis line style={draw=none},
    tick style={draw=none},	
]

\addplot+[
    fill=brown,       % Fill color: brown
    draw=brown,       % Border color: dark brown
    mark=none,
]
coordinates {(DNA, 50.022) (proteins, 3.219) (english, 25.510) (sources, 21.621)
             (dblp.xml, 17.991) (para, 0.255) (influenza, 18.642) (kernel, 12.753) (einstein.en, 4.929)
             (enwiki, 24.152)};
\addlegendentry{BM}

\addplot+[
    fill=green!60!white,     % Fill color: green
    draw=green!80!black,     % Border color: dark green
    mark=none,
]
coordinates {(DNA, 5.782) (proteins, 0.281) (english, 0.280) (sources, 1.857)
             (dblp.xml, 18.147) (para, 0.000) (influenza, 22.451) (kernel, 0.000) (einstein.en, 0.000)
             (enwiki, 21.164)};
\addlegendentry{EF}

\addplot+[
    fill=orange!60!white,    % Fill color: orange
    draw=orange!80!black,    % Border color: dark orange
    mark=none,
]
coordinates {(DNA, 0.160) (proteins, 82.945) (english, 43.372) (sources, 31.839)
             (dblp.xml, 14.678) (para, 89.490) (influenza, 5.713) (kernel, 6.775) (einstein.en, 28.827)
             (enwiki, 18.667)};
\addlegendentry{HEF}

\addplot+[
    fill=red!60!white,       % Fill color: red
    draw=red!80!black,       % Border color: dark red
    mark=none,
]
coordinates {(DNA, 37.583) (proteins, 7.869) (english, 23.896) (sources, 36.547)
             (dblp.xml, 38.029) (para, 6.698) (influenza, 22.350) (kernel, 3.720) (einstein.en, 10.306)
             (enwiki, 28.472)};
\addlegendentry{BG}

\addplot+[
    fill=blue!60!white,     % Fill color: blue
    draw=blue!80!black,     % Border color: dark blue
    mark=none,
]
coordinates {(DNA, 6.453) (proteins, 5.686) (english, 6.942) (sources, 8.136)
             (dblp.xml, 11.155) (para, 3.557) (influenza, 30.844) (kernel, 76.752) (einstein.en, 55.938)
             (enwiki, 7.545)};
\addlegendentry{Other}

%\legend{BM,EF,HEF,BG,Other}
\end{axis}
\end{tikzpicture}
} % END RESIZE

\caption{Proportion of the number of elements in the IS-, BM-, EF-, HEF- and BG-encoded blocks (left) and
proportion of space occupancy of the BM-, EF-, HEF- and BG-encoded blocks as well as
Other ($M_z$, $H_z$, $B_z$, $\ell_r$) (right) relative to all MIX-encoded sublists for the datasets
shown in Table~\ref{tab:textstatic}.} \label{fig:blockprop}
\end{figure*}

Figure \ref{fig:blockprop} presents statistics of five block encoding types (IS, BM, EF, HEF, BG)
applied to MIX-encoded sublists across various datasets. The left panel plots the element proportion
of each block type against all elements in MIX sublists, while the right panel illustrates
their corresponding space occupancy ratios.

As shown in Table \ref{tab:textstatic}, the DNA dataset has a low 1-gap ratio of $39.71\%$ and
an average IS subsequence length of just $2.14$. Its densely packed sublists make BM and BG
the dominant components of the MIX scheme. Combined, these two encodings cover $96.09\%$ of
all entries and consume $87.61\%$ of the total MIX-encoded space.
By contrast, HEF accounts for only $0.09\%$  of entries and $0.16\%$ of space here.

For other general text datasets (proteins, english and sources), HEF usage rises markedly.
It contributes $78.44\%$, $26.15\%$ and $17.78\%$ of total entries, and occupies $82.95\%$,
$43.37\%$, and $31.84\%$ of storage space for the three datasets respectively.
For the proteins dataset, BM and BG take up  $7.83\%$ and $9.01\%$ of entries, corresponding to
$3.22\%$ and $7.87\%$ of space occupancy. For the english dataset, their entry ratios
are $47.21\%$ and $20.99\%$, with space shares of $25.51\%$ and $23.89\%$. For the sources dataset,
the two encodings account for $37.18\%$ and $30.89\%$  of entries, and $21.62\%$ and $36.55\%$ of space.
Meanwhile, IS encoding makes up $4.53\%$, $5.51\%$, and $13.33\%$ of entries across the three datasets,
with negligible space overhead.

HEF works best for blocks where adjacent elements differ by $1$ for most positions, with rare outliers.
Abundant IS subsequences in such blocks guarantee high efficiency of HEF. This is fully reflected
in the proteins dataset, where HEF dominates with $78.44\%$ entry share and $82.94\%$ space share.
The results prove that HEF effectively adapts to sublist distributions of general texts (e.g., proteins)
and repetitive datasets (e.g., para). It also gains notable proportions on english, sources and einstein.en.

For the semi-structured datasets dblp.xml and enwiki, IS encoding takes a relatively large share
of $43.27\%$ in dblp.xml. Its BM, HEF and BG encodings make up $21.35\%$, $7.25\%$ and $21.72\%$ respectively.
For enwiki, the corresponding ratios are $17.56\%$ (IS), $43.39\%$ (BM), $8.63\%$ (HEF) and $20.75\%$ (BG).
IS encoding also reaches $13.33\%$ on the source dataset. These results indicate
that moderate and short IS subsequences remain prevalent at the local level even after data partitioning.

For highly repetitive texts such as para, MIX-encoded sublists account for merely $0.024\%$,
whereas HEF dominates with $99.976\%$. This verifies that HEF is well suited for encoding
long increment sequences. Even within the tiny fraction of MIX-encoded sublists in para,
block-level HEF still contributes $90.16\%$ of entries and $89.49\%$ of the occupied space.
For einstein.en, MIX sublists only take $0.002\%$ while HEF accounts for $99.999\%$.
Inside its MIX portion, block-level HEF occupies $36.19\%$ of entries and $28.83\%$ of space.
In the influenza dataset, BM and BG encodings represent $45.59\%$ and $41.59\%$ of total entries,
consuming $18.64\%$ and $22.35\%$ of MIX-encoded space.

On the kernel dataset, BM and HEF account for $70.92\%$ and $19.70\%$ of entries, corresponding to
$12.75\%$ and $6.78\%$ of space; BG blocks take an additional $3.72\%$ of space.
For einstein.en, BM, HEF and BG encodings contribute $27.61\%$, $36.19\%$, and $28.03\%$ of entries,
with space occupancy of $4.93\%$, $28.83\%$, and $10.31\%$ respectively.

Auxiliary structures introduce far higher space overhead on repetitive datasets.
They consume $30.84\%$, $76.75\%$, and $55.94\%$  of MIX-encoded space on influenza, kernel and einstein.en in turn. By comparison, the space cost of auxiliary structures for general texts stays below $9\%$.

In summary, the two encoding schemes of FastCSA — HEF and MIX — effectively adapt to distinct text distributions across general and highly repetitive texts. As the primary choice for sublist encoding,
HEF occupies a large proportion in block encoding, which underpins the method's excellent space efficiency
and query performance.

\subsection{Performance Evaluation}
\label{sec:performance}

We evaluate FastCSA in terms of space usage and retrieval performance on the datasets in Table \ref{tab:textstatic}, using three fundamental queries: counting, locating and substring extraction.
We measure compression ratio and average query time to compare FastCSA with existing state-of-the-art methods.
Unless stated otherwise, all following comparisons only consider methods supporting all three query types.

\subsubsection{Locate Query Performance}
\label{sec:locatetime}

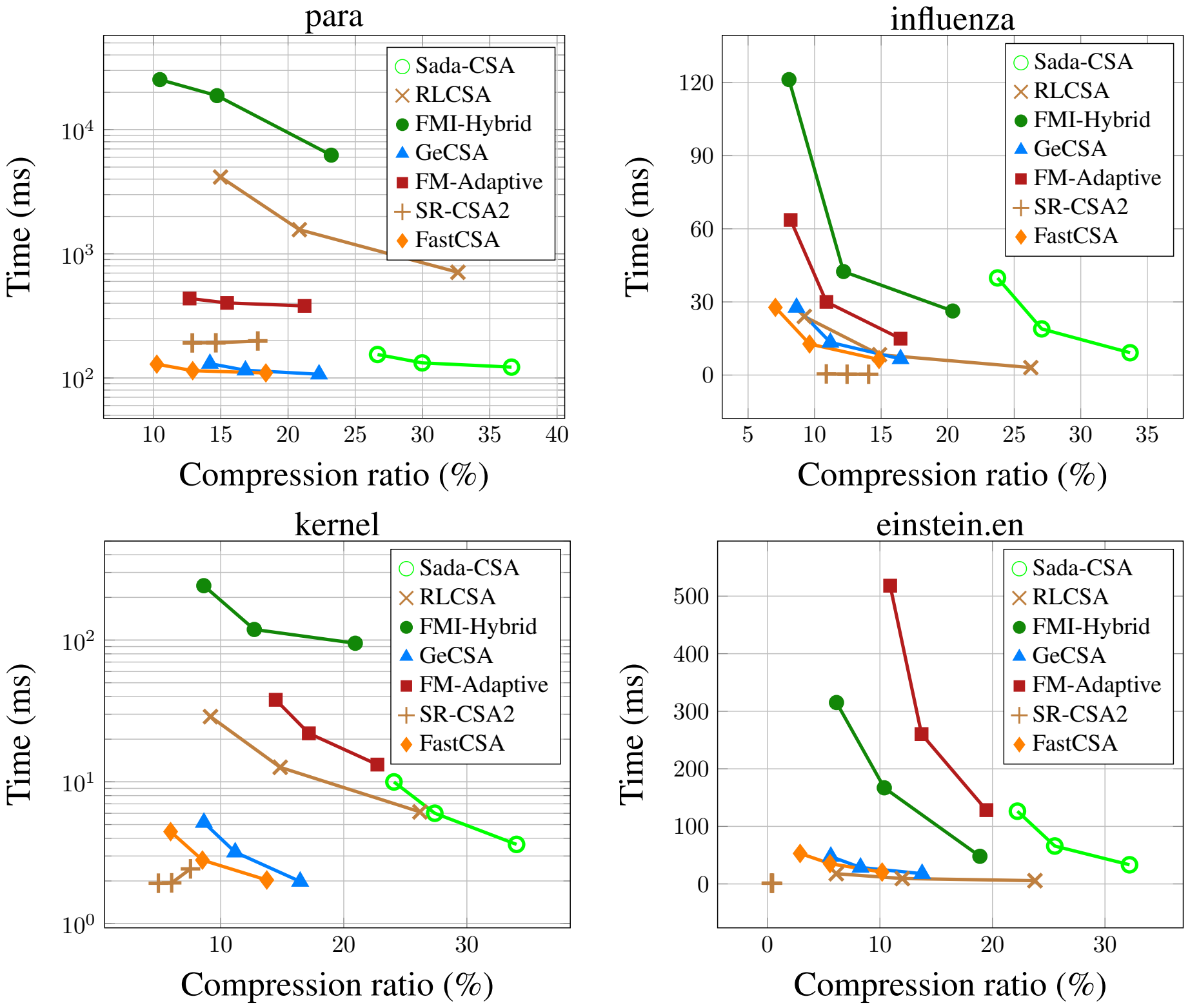
\begin{figure*}[t]
\centering

\resizebox{0.74\textwidth}{!}{%
\begin{tikzpicture}
\begin{axis}[
    title={\Large{para}},
    title style={at={(0.5,1.05)}, anchor=north, draw=none}, %fill=white
    xlabel={\Large{Compression ratio (\%)}},
    grid=both,
    enlargelimits=0.15,
    legend style={draw=black, at={(0.98,0.97)}},
    legend cell align=left,
    ymode=log,
    log basis y={10},
    ylabel={\Large{Time (ms)}},
]

\addlegendimage{color=green, mark=o, mark size=3pt,only marks}; % Sada-CSA
\addlegendimage{color=brown, mark=x, mark size=4pt,mark options={thick},only marks}; % RLCSA
\addlegendimage{color=indiagreen, mark=*, mark size=2.5pt,only marks}; % FMI-Hybrid
\addlegendimage{color=azureblue, mark=triangle*, mark size=3pt,only marks}; % GeCSA
\addlegendimage{color=cornellred, mark=square*, mark size=2.2pt,only marks}; % FM-Adaptive
\addlegendimage{color=brown, mark=+, mark size=3.5pt,mark options={thick},only marks}; % SR-CSA2
\addlegendimage{color=orange, mark=diamond*, mark size=3pt,only marks}; % FastCSA

\addplot[line width=1.4pt, color=green, mark=o, mark size=3pt]
coordinates{
	(36.613, 122.448) (29.972, 132.488) (26.652, 154.787)};
\addlegendentry{Sada-CSA};

\addplot[line width=1.4pt, color=brown, mark=x, mark size=4.1pt]
coordinates{
	(32.628, 711.288) (20.841, 1567.720) (14.979, 4162.370)};
\addlegendentry{RLCSA};

\addplot[line width=1.4pt, color=indiagreen, mark=*, mark size=2.5pt]
coordinates{
	(23.213, 6245.020) (14.717, 18837.900) (10.469, 25373.700)};
\addlegendentry{FMI-Hybrid};

\addplot[line width=1.4pt, color=azureblue, mark=triangle*, mark size=3pt]
coordinates{
	(22.303, 107.323) (16.831, 115.501) (14.191, 130.750)};
\addlegendentry{GeCSA};

\addplot[line width=1.4pt, color=cornellred, mark=square*, mark size=2.2pt]
coordinates{
	(21.230, 381.153) (15.465, 402.988) (12.679, 437.259)};
\addlegendentry{FM-Adaptive};

\addplot[line width=1.4pt, color=brown, mark=+, mark size=4.1pt,mark options={ultra thick}]
coordinates{
	(17.75, 198.868) (14.63, 192.253) (12.88, 191.804)};
\addlegendentry{SR-CSA2};

\addplot[line width=1.4pt, solid, color=orange, mark=diamond*, mark size=3pt]
coordinates{
	(18.350, 109.879) (12.910, 114.669) (10.242, 129.327)};
\addlegendentry{FastCSA};
\end{axis}
\end{tikzpicture}

\hspace{12pt}

\begin{tikzpicture}
\begin{axis}[
    title={\Large{influenza}},
    title style={at={(0.5,1.06)}, anchor=north, draw=none}, %fill=white
    xlabel={\Large{Compression ratio (\%)}},
    grid=both,
    enlargelimits=0.15,
    legend style={draw=black, at={(0.98,0.98)}},
    legend cell align=left,
    ytick ={0,30,...,120},
%    y label style={at={(axis description cs:0.07,0.55)}},
%    ymode=log,
%    log basis y={10},
    ylabel={\Large{Time (ms)}},
]

\addlegendimage{color=green, mark=o, mark size=3pt,only marks}; % Sada-CSA
\addlegendimage{color=brown, mark=x, mark size=4pt,mark options={thick},only marks}; % RLCSA
\addlegendimage{color=indiagreen, mark=*, mark size=2.5pt,only marks}; % FMI-Hybrid
\addlegendimage{color=azureblue, mark=triangle*, mark size=3pt,only marks}; % GeCSA
\addlegendimage{color=cornellred, mark=square*, mark size=2.2pt,only marks}; % FM-Adaptive
\addlegendimage{color=brown, mark=+, mark size=3.5pt,mark options={thick},only marks}; % SR-CSA2
\addlegendimage{color=orange, mark=diamond*, mark size=3pt,only marks}; % FastCSA

\addplot[line width=1.4pt, color=green, mark=o, mark size=3pt]
coordinates{
	(33.708, 9.149) (27.067, 18.929) (23.747, 39.840)};
\addlegendentry{Sada-CSA};

\addplot[line width=1.4pt, color=brown, mark=x, mark size=4.1pt]
coordinates{
	(26.245, 3.059) (14.879, 8.346) (9.224, 24.033)};
\addlegendentry{RLCSA};

\addplot[line width=1.4pt, color=indiagreen, mark=*, mark size=2.5pt]
coordinates{
	(20.378, 26.277) (12.175, 42.454) (8.073, 121.211)};
\addlegendentry{FMI-Hybrid};

\addplot[line width=1.4pt, color=azureblue, mark=triangle*, mark size=3pt]
coordinates{
	(16.459, 6.617) (11.183, 13.402) (8.641, 27.715)};
\addlegendentry{GeCSA};

\addplot[line width=1.4pt, color=cornellred, mark=square*, mark size=2.2pt]
coordinates{
	(16.458, 14.926) (10.888, 30.002)(8.199, 63.617)};
\addlegendentry{FM-Adaptive};

\addplot[line width=1.4pt, solid, color=brown, mark=+, mark size=4.1pt]
coordinates{
	(14.06, 0.332) (12.44, 0.348) (10.88, 0.462)};
\addlegendentry{SR-CSA2};

\addplot[line width=1.4pt, solid, color=orange, mark=diamond*, mark size=3pt]
coordinates{
	(14.840, 6.368) (9.620, 12.745) (7.054, 27.742)};
\addlegendentry{FastCSA};
\end{axis}
\end{tikzpicture}
} % END RESIZEBOX

\resizebox{0.74\textwidth}{!}{%
\begin{tikzpicture}
\begin{axis}[
    title={\Large{kernel}},
    title style={at={(0.5,1.06)}, anchor=north, draw=none}, %fill=white
    xlabel={\Large{Compression ratio (\%)}},
    grid=both,
    enlargelimits=0.15,
    legend style={draw=black,at={(0.98,0.98)}, fill=white, align=left},
    legend cell align=left,
    ymode=log,
    log basis y={10},
    ylabel={\Large{Time (ms)}},
]

\addlegendimage{color=green, mark=o, mark size=3pt,only marks}; % Sada-CSA
\addlegendimage{color=brown, mark=x, mark size=4pt,mark options={thick},only marks}; % RLCSA
\addlegendimage{color=indiagreen, mark=*, mark size=2.5pt,only marks}; % FMI-Hybrid
\addlegendimage{color=azureblue, mark=triangle*, mark size=3pt,only marks}; % GeCSA
\addlegendimage{color=cornellred, mark=square*, mark size=2.2pt,only marks}; % FM-Adaptive
\addlegendimage{color=brown, mark=+, mark size=3.5pt,mark options={thick},only marks}; % SR-CSA2
\addlegendimage{color=orange, mark=diamond*, mark size=3pt,only marks}; % FastCSA

\addplot[line width=1.4pt, color=green, mark=o, mark size=3pt]
coordinates{
	(34.035, 3.622 ) (27.395, 6.009) (24.074, 9.992)};
\addlegendentry{Sada-CSA};

\addplot[line width=1.4pt, color=brown, mark=x, mark size=4.1pt]
coordinates{
	(26.189, 6.143) (14.835, 12.672) (9.175, 28.859)};
\addlegendentry{RLCSA};

\addplot[line width=1.4pt, color=indiagreen, mark=*, mark size=2.5pt]
coordinates{
	(20.935, 95.058) (12.732, 118.888) (8.630, 242.122)};
\addlegendentry{FMI-Hybrid};

\addplot[line width=1.4pt, color=azureblue, mark=triangle*, mark size=3pt]
coordinates{
	(16.457, 1.984) (11.181, 3.192) (8.639, 5.164)};
\addlegendentry{GeCSA};

\addplot[line width=1.4pt, color=cornellred, mark=square*, mark size=2.2pt]
coordinates{
	(22.732, 13.243) (17.163, 21.993) (14.474, 37.940)};
\addlegendentry{FM-Adaptive};

\addplot[line width=1.4pt, solid, color=brown, mark=+, mark size=4.1pt]
coordinates{
	(7.55, 2.435) (6.02, 1.939) (4.94, 1.928)};
\addlegendentry{SR-CSA2};

\addplot[line width=1.4pt, solid, color=orange, mark=diamond*, mark size=3pt]
coordinates{
	(13.750, 2.031) (8.520, 2.807) (5.936, 4.456)};
\addlegendentry{FastCSA};
\end{axis}
\end{tikzpicture}

\hspace{12pt}

\begin{tikzpicture}
\begin{axis}[
    title={\Large{einstein.en}},
    title style={at={(0.5,1.06)}, anchor=north, draw=none}, %fill=white
    xlabel={\Large{Compression ratio (\%)}},
    grid=both,
    enlargelimits=0.15,
    legend style={draw=black, at={(0.98,0.98)}, fill=white},
    legend cell align=left,
    ytick ={0,100,...,500},
%    y label style={at={(axis description cs:0.07,0.55)}},
%    ymode=log,
%    log basis y={10},
    ylabel={\Large{Time (ms)}},
]

\addlegendimage{color=green, mark=o, mark size=3pt,only marks}; % Sada-CSA
\addlegendimage{color=brown, mark=x, mark size=4pt,mark options={thick},only marks}; % RLCSA
\addlegendimage{color=indiagreen, mark=*, mark size=2.5pt,only marks}; % FMI-Hybrid
\addlegendimage{color=azureblue, mark=triangle*, mark size=3pt,only marks}; % GeCSA
\addlegendimage{color=cornellred, mark=square*, mark size=2.2pt,only marks}; % FM-Adaptive
\addlegendimage{color=brown, mark=+, mark size=3.5pt,mark options={thick},only marks}; % SR-CSA2
\addlegendimage{color=orange, mark=diamond*, mark size=3pt,only marks}; % FastCSA

\addplot[line width=1.4pt, color=green, mark=o, mark size=3pt]
coordinates{
	(32.180, 33.265) (25.539, 65.873) (22.219, 126.360)};
\addlegendentry{Sada-CSA};

\addplot[line width=1.4pt, color=brown, mark=x, mark size=4.1pt]
coordinates{
	(23.774, 5.678) (11.988, 9.43) (6.119, 17.785 )};
\addlegendentry{RLCSA};

\addplot[line width=1.4pt, color=indiagreen, mark=*, mark size=2.5pt]
coordinates{
	(18.884, 48.019) (10.388, 166.988) (6.140, 315.133)};
\addlegendentry{FMI-Hybrid};

\addplot[line width=1.4pt, color=azureblue, mark=triangle*, mark size=3pt]
coordinates{
	(13.748, 17.804) (8.276, 28.621) (5.636, 47.614)};
\addlegendentry{GeCSA};

\addplot[line width=1.4pt, color=cornellred, mark=square*, mark size=2.2pt]
coordinates{
	(19.461, 128.253) (13.697, 260.331)(10.910, 518.129)};
\addlegendentry{FM-Adaptive};

\addplot[line width=1.4pt, solid, color=brown, mark=+, mark size=4.1pt]
coordinates{
	(0.46, 1.245) (0.40, 1.341) (0.35, 1.342)};
\addlegendentry{SR-CSA2};

\addplot[line width=1.4pt, solid, color=orange, mark=diamond*, mark size=3pt]
coordinates{
	(10.196, 20.594) (5.566, 35.290) (2.906, 52.963)};
\addlegendentry{FastCSA};
\end{axis}
\end{tikzpicture}
} %END RESIZEBOX

\caption{The locating time per query in milliseconds (ms) on different suffix array sampling step size $s$
on highly repetitive text data sets shown in Table \ref{tab:textstatic}.}
\label{fig:locaterepetitive}
\end{figure*}

We first evaluate indexing performance on general texts, followed by highly repetitive texts and semi-structured texts. Figures \ref{fig:locategeneral}, \ref{fig:locaterepetitive}, and \ref{fig:locatesemistructured}
plot the average per-query locating time in milliseconds (ms) against varying suffix array
sampling step size $s$, for the general, repetitive and semi-structured datasets listed
in Table \ref{tab:textstatic}, respectively.

{\bf Comparisons on general texts.}
As illustrated in Figure \ref{fig:locategeneral}, CSA-based methods deliver faster locating queries
than FM-Index variants, while FM-Index schemes achieve superior compression at the expense of higher query latency.

Compared with existing CSA methods that support all three basic queries, FastCSA exhibits
prominent advantages in both query efficiency and compression performance:
when minimizing query time,
it achieves the fastest query time on three of four general text datasets, with the only exception
of the proteins dataset.
Furthermore, FastCSA outperforms Sada-CSA, RLCSA, and SR-CSA2 in compression ratio across all four datasets.

\begin{figure*}[htbp]
\centering
\resizebox{0.74\textwidth}{!}{%
\begin{tikzpicture}
\begin{axis}[
    title={\Large{DNA}},
    title style={at={(0.5,1.06)}, anchor=north, draw=none}, %fill=white
    xlabel={\Large{Compression ratio (\%)}},
    grid=both,
    enlargelimits=0.15,
    legend style={draw=black, at={(0.98,0.98)}},%fill=white
    legend cell align=left,
    ylabel={\Large{Time (ms)}},
]

\addlegendimage{color=green, mark=o, mark size=3pt,only marks}; % Sada-CSA
\addlegendimage{color=brown, mark=x, mark size=4pt,mark options={thick},only marks}; % RLCSA
\addlegendimage{color=indiagreen, mark=*, mark size=2.5pt,only marks}; % FMI-Hybrid
\addlegendimage{color=azureblue, mark=triangle*, mark size=3pt,only marks}; % GeCSA
\addlegendimage{color=cornellred, mark=square*, mark size=2.2pt,only marks}; % FM-Adaptive
%\addlegendimage{color=brown, mark=+, mark size=3.5pt,mark options={thick},only marks}; % SR-CSA2
\addlegendimage{color=orange, mark=diamond*, mark size=3pt,only marks}; % FastCSA

\addplot[line width=1.4pt, solid, color=green, mark=o, mark size=3pt]
coordinates{
	(59.253, 2.204) (52.612, 5.263) (49.292, 11.834)};
\addlegendentry{Sada-CSA};

\addplot[line width=1.4pt, solid, color=brown, mark=x, mark size=4.1pt]
coordinates{
	(84.532, 2.821) (72.751, 7.245) (66.888, 17.427)} ;
\addlegendentry{RLCSA};

\addplot[line width=1.4pt, solid, color=indiagreen, mark=*, mark size=2.5pt]
coordinates{
	(42.395, 4.275) (33.899, 13.993) (29.651, 21.916)};
\addlegendentry{FMI-Hybrid};

\addplot[line width=1.4pt, solid, color=azureblue, mark=triangle*, mark size=3pt]
coordinates{
	(58.806, 2.295) (53.314, 5.438) (50.703, 11.523)};
\addlegendentry{GeCSA};

\addplot[line width=1.4pt, solid, color=cornellred, mark=square*, mark size=2.2pt]
coordinates{
	(37.690, 4.944) (31.925, 10.301) (29.139, 21.243)};
\addlegendentry{FM-Adaptive};

%\addplot[line width=1.4pt, solid, color=brown, mark=+, mark size=4.1pt]
%coordinates{
%	(195.95, 0.180) (133.99, 0.316) (100.44, 1.026)};
%\addlegendentry{SR-CSA2};

\addplot[line width=1.4pt, solid, color=orange, mark=diamond*, mark size=3pt]
coordinates{
	(56.606, 0.707) (51.174, 1.674) (48.507, 3.686)};
\addlegendentry{FastCSA};
% Different marker shape:cube*,o,diamond*,halfsquare*,+,x
% mark options={solid},
%\legend{Sada-CSA, FMI-Hybrid, RLCSA, GeCSA, FM-Adaptive}
\end{axis}
%\tkzText[above](3.2,5.2){\footnotesize{DNA}}
\end{tikzpicture}

\hspace{12pt}

\begin{tikzpicture}
\begin{axis}[
    title={\Large{proteins}},
    title style={at={(0.5,1.06)}, anchor=north, draw=none},
    xlabel={\Large{Compression ratio (\%)}},
    grid=both,
    enlargelimits=0.15,
    legend style={draw=black, at={(0.98,0.98)}},
    legend cell align=left,
    ylabel={\Large{Time (ms)}},
]

%\addlegendimage{color=green, mark=o, mark size=3pt,only marks}; % Sada-CSA
\addlegendimage{color=brown, mark=x, mark size=4pt,mark options={thick},only marks}; % RLCSA
\addlegendimage{color=indiagreen, mark=*, mark size=2.5pt,only marks}; % FMI-Hybrid
\addlegendimage{color=azureblue, mark=triangle*, mark size=3pt,only marks}; % GeCSA
\addlegendimage{color=cornellred, mark=square*, mark size=2.2pt,only marks}; % FM-Adaptive
%\addlegendimage{color=brown, mark=+, mark size=3.5pt,mark options={thick},only marks}; % SR-CSA2
\addlegendimage{color=orange, mark=diamond*, mark size=3pt,only marks}; % FastCSA

%Sada-CSA cannot work on proteins.

\addplot[line width=1.4pt, color=brown, mark=x, mark size=4.1pt]
coordinates{
	(83.028, 1.280) (70.422, 3.750) (64.139, 10.850)};
\addlegendentry{RLCSA};

\addplot[line width=1.4pt, color=indiagreen, mark=*, mark size=2.5pt]
coordinates{
	(68.092, 8.859) (59.010, 17.716) (54.469, 30.741)};
\addlegendentry{FMI-Hybrid};

\addplot[line width=1.4pt, color=azureblue, mark=triangle*, mark size=3pt]
coordinates{
	(62.155, 3.873) (56.292, 9.124) (53.457, 21.226)};
\addlegendentry{GeCSA};

\addplot[line width=1.4pt, color=cornellred, mark=square*, mark size=2.2pt]
coordinates{
	(52.926, 8.883) (46.770, 20.437) (43.789, 43.160)};
\addlegendentry{FM-Adaptive};

%\addplot[line width=1.4pt, solid, color=brown, mark=+, mark size=4.1pt]
%coordinates{
%	(132.10, 0.149) (101.91, 0.162) (84.60, 0.262)};
%\addlegendentry{SR-CSA2};

\addplot[line width=1.4pt, solid, color=orange, mark=diamond*, mark size=3pt]
coordinates{
	(65.535, 2.241) (59.715, 4.499) (56.855, 10.013)};
\addlegendentry{FastCSA};
\end{axis}
\end{tikzpicture}
} % END RESIZEBOX

\resizebox{0.74\textwidth}{!}{%
\begin{tikzpicture}
\begin{axis}[
    title={\Large{english}},
    title style={at={(0.5,1.07)}, anchor=north, draw=none},
    xlabel={\Large{Compression ratio (\%)}},
    grid=both,
    enlargelimits=0.15,
    legend style={draw=black, at={(0.98,0.98)}},
    legend cell align=left,
    ylabel={\Large{Time (ms)}},
]

%\addlegendimage{color=green, mark=o, mark size=3pt,only marks}; % Sada-CSA
\addlegendimage{color=brown, mark=x, mark size=4pt,mark options={thick},only marks}; % RLCSA
\addlegendimage{color=indiagreen, mark=*, mark size=2.5pt,only marks}; % FMI-Hybrid
\addlegendimage{color=azureblue, mark=triangle*, mark size=3pt,only marks}; % GeCSA
\addlegendimage{color=cornellred, mark=square*, mark size=2.2pt,only marks}; % FM-Adaptive
%\addlegendimage{color=brown, mark=+, mark size=3.5pt,mark options={thick},only marks}; % SR-CSA2
\addlegendimage{color=orange, mark=diamond*, mark size=3pt,only marks}; % FastCSA

%Sada-CSA cannot work on english.

\addplot[line width=1.4pt, color=brown, mark=x, mark size=4.1pt]
coordinates{
	(68.542, 1.557) (55.512, 5.044) (49.017, 14.487)};
\addlegendentry{RLCSA};

\addplot[line width=1.4pt, color=indiagreen, mark=*, mark size=2.5pt]
coordinates{
	(45.553, 21.743) (36.178, 46.896) (31.490, 97.187)};
\addlegendentry{FMI-Hybrid};

\addplot[line width=1.4pt, color=azureblue, mark=triangle*, mark size=3pt]
coordinates{
	(49.720, 1.372) (43.663, 2.875) (40.730, 5.212)};
\addlegendentry{GeCSA};

\addplot[line width=1.4pt, color=cornellred, mark=square*, mark size=2.2pt]
coordinates{
	(39.968, 6.160) (33.618, 10.392) (30.538, 17.404)};
\addlegendentry{FM-Adaptive};

%\addplot[line width=1.4pt, solid, color=brown, mark=+, mark size=4.1pt]
%coordinates{
%	(153.83, 0.174) (100.98, 0.185) (73.11, 0.210)};
%\addlegendentry{SR-CSA2};

\addplot[line width=1.4pt, solid, color=orange, mark=diamond*, mark size=3pt]
coordinates{
	(50.619, 0.406) (44.625, 0.686) (41.651, 1.362)};
\addlegendentry{FastCSA};
\end{axis}
\end{tikzpicture}

\hspace{12pt}

\begin{tikzpicture}
\begin{axis}[
    title={\Large{sources}},
    title style={at={(0.5,1.05)}, anchor=north, draw=none}, %fill=white
    xlabel={\Large{Compression ratio (\%)}},
    grid=both,
    enlargelimits=0.15,
    ytick ={0,50,...,300},
    legend style={draw=black, at={(0.98,0.98)}},
    legend cell align=left,
    ylabel={\Large{Time (ms)}},
]

\addlegendimage{color=green, mark=o, mark size=3pt,only marks}; % Sada-CSA
\addlegendimage{color=brown, mark=x, mark size=4pt,mark options={thick},only marks}; % RLCSA
\addlegendimage{color=indiagreen, mark=*, mark size=2.5pt,only marks}; % FMI-Hybrid
\addlegendimage{color=azureblue, mark=triangle*, mark size=3pt,only marks}; % GeCSA
\addlegendimage{color=cornellred, mark=square*, mark size=2.2pt,only marks}; % FM-Adaptive
%\addlegendimage{color=brown, mark=+, mark size=3.5pt,mark options={thick},only marks}; % SR-CSA2
\addlegendimage{color=orange, mark=diamond*, mark size=3pt,only marks}; % FastCSA

\addplot[line width=1.4pt, green, mark=o, mark size=3pt]
coordinates{
	(50.986, 5.614) (44.346, 10.008) (41.026, 17.476)};
\addlegendentry{Sada-CSA};

\addplot[line width=1.4pt, color=brown, mark=x, mark size=4.1pt]
coordinates{
	(55.200, 16.297) (43.839, 51.522) (38.189, 162.293)};
\addlegendentry{RLCSA};

\addplot[line width=1.4pt, color=indiagreen, mark=*, mark size=2.5pt]
coordinates{
	(42.862, 80.820) (34.658, 165.942) (30.557, 248.592)};
\addlegendentry{FMI-Hybrid};

\addplot[line width=1.4pt, color=azureblue, mark=triangle*, mark size=3pt]
coordinates{
	(41.954, 4.158) (35.972, 7.823) (33.200, 14.222)};
\addlegendentry{GeCSA};

\addplot[line width=1.4pt, color=cornellred, mark=square*, mark size=2.2pt]
coordinates{
	(36.676, 40.753) (32.158, 66.706) (28.418, 101.762)};
\addlegendentry{FM-Adaptive};

%\addplot[line width=1.4pt, solid, color=brown, mark=+, mark size=4.1pt]
%coordinates{
%	(117.99, 1.090) (87.09, 1.358) (63.80, 3.174)};
%\addlegendentry{SR-CSA2};

\addplot[line width=1.4pt, solid, color=orange, mark=diamond*, mark size=3pt]
coordinates{
	(45.434, 3.568) (40.104, 6.472) (37.535, 11.417)};
\addlegendentry{FastCSA};
\end{axis}
\end{tikzpicture}
} %END RESIZEBOX

\begin{minipage}{0.90\textwidth}
\centering
\footnotesize
\begin{tabularx}{1\textwidth}{p{46pt}p{16pt} | p{6pt} @{}*{2}{C}@{}p{6pt} @{}*{2}{C}@{} p{6pt}
                                               @{}*{2}{C}@{}p{6pt} @{}*{2}{C}@{} } \toprule
%\multicolumn{2}{c|}{\diagbox[innerwidth=62pt,height=0.5cm]{Method}{Dataset}}
\multirow{2}{*}{\diagbox[innerwidth=62pt,height=0.5cm]{Method}{Dataset}}
    &     & &\multicolumn{2}{c}{DNA}
          & & \multicolumn{2}{c}{proteins}
          & & \multicolumn{2}{c}{english}
          & & \multicolumn{2}{c}{sources} \\ \cline{4-5} \cline{7-8} \cline{10-11} \cline{13-14} \rule{0em}{1.2em}
    &     & & \multicolumn{1}{c}{compr. ($\%$)}  & \multicolumn{1}{c}{$T (\idrm{ms})$}
          & & \multicolumn{1}{c}{compr. ($\%$)}  & \multicolumn{1}{c}{$T (\idrm{ms})$}
          & & \multicolumn{1}{c}{compr. ($\%$)}  & \multicolumn{1}{c}{$T (\idrm{ms})$}
          & & \multicolumn{1}{c}{compr. ($\%$)}  & \multicolumn{1}{c}{$T (\idrm{ms})$} \\ \hline \rule{0em}{1em}
{\hspace{0.2pt}}
\multirow{3}{*}{SR-CSA2}
      & 8   && 195.95 & 0.180   && 132.10 & 0.149   && 153.83 & 0.174   && 117.99 & 1.090  \\ \rule{0em}{1.2em}
      & 16  && 133.99 & 0.316   && 101.91 & 0.162   && 100.98 & 0.185   && 87.09  & 1.358  \\ \rule{0em}{1.2em}
      & 32  && 100.44 & 1.026   && 84.60  & 0.262   && 73.11  & 0.210   && 63.80  & 3.174  \\ \bottomrule
\end{tabularx}
%\begin{tablenotes}
%\item[*]
%where compr. stands for the compression ratio.
%\end{tablenotes}
\end{minipage}

\caption{The locating time per query in milliseconds (ms) on different suffix array sampling step size $s$
on general text data sets shown in Table \ref{tab:textstatic}, where compr. stands for the compression ratio.
Since SR-CSA2 exhibits extreme values in both compression ratio and locate time, we separately
present its results in the table following the figure. This arrangement prevents the overlap and poor distinguishability of compression and query time curves for other methods
that would otherwise occur if all approaches were plotted together in a single figure. }
\label{fig:locategeneral}
\end{figure*}

Specifically, FastCSA is $3.12\times$ and $1.57\times$ faster than Sada-CSA while
reducing space occupancy by $2.65$ and $5.55$ percentage points on the DNA and sources datasets, respectively.
Against RLCSA, FastCSA yields speedups of $3.99\times$, $3.84\times$, and $4.57\times$
with $27.93$, $17.92$, and $9.77$ percentage points lower space cost on the DNA,
english, and sources datasets. By contrast, RLCSA is $1.75\times$  faster than FastCSA
but incurs $17.49$ percentage points higher space overhead.

On general texts, FastCSA outperforms GeCSA by $1.16$--$3.38\times$ in query speed,
at the cost of a slight space increase of $0.90$--$3.48$ percentage points, except for the DNA dataset,
where FastCSA reduces space usage by $2.2$ percentage points.
Compared with FMI-Hybrid, FastCSA achieves $6.05$--$53.55\times$  faster queries
with $2.57$--$13.21$ percentage points higher space usage, and obtains a space saving
of $2.56$ percentage points on the proteins dataset.
FastCSA also delivers $6.94$--$15.17\times$ faster queries than FM-Adaptive,
with a space overhead increase of $8.76$ --$18.92$  percentage points.

In comparison, SR-CSA2 achieves faster query speeds of $3.93\times$, $15.04\times$, $2.33\times$,
and $3.27\times$  on the DNA, proteins, english, and sources datasets, respectively,
yet it suffers from substantially higher space occupancy, with increases of $139.34$, $66.57$, $103.21$,
and $72.56$ percentage points relative to FastCSA.

When prioritizing compression ratio, FastCSA achieves the lowest query latency among CSA variants
supporting all three basic queries, and outperforms Sada-CSA, RLCSA and SR-CSA2 in compression
across all four general text datasets.
Compared with Sada-CSA, FastCSA is $3.21\times$ and $1.53\times$ faster on the DNA and sources datasets,
with space savings of $0.79$ and $3.49$ percentage points respectively.
Against RLCSA, it delivers speedups of $4.73\times$, $1.08\times$, $10.64\times$ and $14.22\times$,
while reducing space occupancy by $18.38$, $7.28$, $7.37$ and $0.65$ percentage points.

FastCSA runs $1.25$--$3.83\times$ faster than GeCSA, accompanied by a space increase
of $0.92$--$4.33$ percentage points, except on the DNA dataset where it saves $2.19$ percentage points
of space. It also outperforms FMI-Hybrid ($3.07$--$71.36\times$ faster) and FM-Adaptive ($4.31$--$12.78\times$ faster), at the cost of $2.38$--$18.86$ and $9.12$--$19.37$
additional space percentage points respectively.
By contrast, SR-CSA2 yields higher query speed ($3.59\times$, $38.22\times$, $6.49\times$,
$3.60\times$) on the four datasets, yet its space overhead rises by $51.49$, $27.75$,
$31.46$ and $26.27$ percentage points.

In summary, FastCSA offers competitive compression on general texts: it is less compact than GeCSA
but outperforms other CSA-based methods. When prioritizing compression, its queries run several times
to an order of magnitude faster than Sada-CSA and RLCSA.
Table \ref{tab:textstatic} (Columns 4–5) gives the average $1$-gap and run lengths of the tested datasets. Moderate-length increment sequences make MIX encoding the mainstream choice, covering $99.99\%$,
$99.96\%$, $79.91\%$ and $71.13\%$ of encoded sublists. Our multi-encoding strategy
well adapts to block IS sequences and varied structures, yielding excellent compression.
Although SR-CSA2 provides the highest query speed, its space overhead is extremely large.

Given distinct sampling parameters across different indexes, direct point-to-point comparisons
may not be fully equitable. For methods adopting identical sampling sizes (i.e., equal $s$ and $d$),
comparisons at the same sampling setting are valid. For those with different sampling strategies,
pairwise comparison is also reasonable, as it implicitly evaluates performance under comparable sampling space usage. Our evaluation avoids extreme cases: extremely fast queries paired with excessive index space,
and the opposite scenario.

From this viewpoint, RLCSA and FastCSA adopt identical sampling parameters $s$ and $d$.
Taking the english dataset with $s = 128$ and $d = s$ as an example, the two methods
deliver comparable compression ratios: FastCSA reaches $44.63\%$, outperforming RLCSA
at $49.02\%$. More importantly, FastCSA is roughly $21\times$ faster, with a query time
of $0.69$ ms versus $14.49$ ms for RLCSA. Across the DNA, proteins, english and sources datasets,
FastCSA reduces space occupancy by $15.72$, $4.42$, $4.39$ and $-1.92$ percentage points respectively,
and achieves a speedup ranging from $2$--$25\times$.
Therefore, FastCSA would gain even greater superiority over RLCSA without strict point-to-point parameter matching.

From the above discussion, we have elaborated on how to conduct reasonable index comparisons
considering diverse sampling strategies. Further, index evaluation can also be performed
from the perspective of distinct indexing mechanisms.
For general texts, the FM-Adaptive outperforms FMI-Hybrid and the CSA family in compression efficiency
at the cost of slower performance at locating time.
Thanks to the superior compression ratio of FM-Adaptive, a smaller sampling step size
could be adopted, such as $s = 32$ . With this setting, its locate time drops to $2.31$ microseconds,
which is lower than the $4.94$ microseconds measured at $s = 64$. Even so, its query efficiency
still lags far behind FastCSA.

We have so far discussed fair comparison rules for indexes with different sampling schemes.
Next, we further analyze evaluation results from the perspective of underlying indexing mechanisms.
On general texts, FM-Adaptive achieves better compression than FMI-Hybrid and all CSA variants,
but at the cost of higher locating latency. Benefiting from its high compression ratio,
FM-Adaptive supports a smaller sampling step size such as $s = 32$. Under this configuration,
its locating time decreases to $2.31$ $\mu$s, down from $4.94$ $\mu$s at $s = 64$.
Even so, its query performance remains considerably lower than that of FastCSA.

{\bf Comparisons on highly repetitive texts.}
Fig. \ref{fig:locaterepetitive} presents locating time per query in milliseconds (ms)
at different suffix array sampling step size $s$ on highly repetitive text data sets
shown in Table \ref{tab:textstatic}.
FastCSA  yields the best compression ratio in terms of minimizing either compression ratio or query latency
compared to the CSA family and the FM-Index family that support all three basic queries.
Moreover, FastCSA delivers the fastest query time on the para and kernel datasets whether
minimizing compression ratio or query overhead.
RLCSA achieves the shortest query time on the influenza and einstein.en datasets at a cost of higher space occupancy.
On the einstein.en dataset, SR-CSA2 achieves about order-of-magnitude speedup over non-repeated
baseline indexing methods while maintaining the lowest space overhead.
Overall, FastCSA outperforms all baseline methods that support all three fundamental query operations
in both compression ratio and query time for the discussed setting.

When minimizing query time by adopting a small suffix array sampling step size,
FastCSA achieves the fastest query speed on the para and kernel datasets.
GeCSA exhibits slightly faster queries on most repetitive datasets, and
SR-CSA2 obtains the lowest latency on influenza and einstein.en. Regardless, FastCSA achieves the best compression ratio across all four highly repetitive datasets among all CSA and FM-Index baselines that
support all three core query operations.

In terms of quantitative comparisons, FastCSA is $1.14$–$1.78\times$ faster than Sada-CSA while
reducing space occupancy by $18.26$–$21.98$ percentage points.
On para and kernel, FastCSA delivers speedups of $6.47\times$ and $3.03\times$ over RLCSA,
with respective space reductions of $14.28$ and $12.44$ percentage points. In contrast,
RLCSA is $2.08\times$ and $3.63\times$ faster on influenza and einstein.en, but requires $11.40$ and $13.58$ percentage points more space.
Compared with FMI-Hybrid, FastCSA runs $2.33\times$–$56.83\times$ faster and lowers space usage
by $4.86$–$8.69$ percentage points.

GeCSA achieves marginal speed advantages over FastCSA on most highly repetitive datasets,
with influenza as the only exception where FastCSA is faster. Nevertheless, FastCSA consistently
outperforms GeCSA in space efficiency, yielding $1.62$–$3.95$ percentage points lower space occupancy.
FastCSA also outperforms FM-Adaptive with $2.34$–-$6.52\times$ faster queries and $1.62$–$9.26$ percentage points lower space overhead.

On the para and kernel datasets, FastCSA achieves query latencies of $109.88$ ms and $2.03$ ms,
outperforming SR-CSA2 ($198.87$ ms and $2.44$ ms). Their compression ratios are $18.35\%$ (FastCSA) versus $17.75\%$ (SR-CSA2) for para, and $13.75\%$ (FastCSA) versus $7.55\%$ (SR-CSA2) for kernel. Notably,
unlike other baselines and RLCSA, SR-CSA2 lacks dedicated structural modules to simultaneously
support all three required query operations. Therefore, the slightly higher compression ratio of SR-CSA2
on para cannot be regarded as a comprehensive performance advantage over FastCSA.

For the influenza dataset, SR-CSA2 achieves a lower query latency of $0.33$ ms compared to FastCSA's $6.37$ ms,
along with a marginally better compression ratio ($14.06\%$ vs. $14.84\%$). However, due to
its incomplete functional support, we cannot conclude that SR-CSA2 delivers superior overall compression performance on this dataset solely based on raw space metrics.

When prioritizing compression ratio via a larger suffix array (SA) sampling step size,
FastCSA achieves the best compression performance on all four highly repetitive datasets,
outperforming all CSA and FM-Index baselines that support the three core query operations.
In this configuration, FastCSA delivers the fastest locating queries on the para dataset,
while SR-CSA2 achieves superior query efficiency on influenza, kernel, and einstein.en.

Quantitative performance comparisons reveal consistent advantages of FastCSA over baseline methods.
FastCSA runs $1.20$-$2.39\times$ faster than Sada-CSA and reduces space occupancy
by $15.81$–$19.31$ percentage points.
Compared with RLCSA, FastCSA yields significant speedups of $32.18\times$ and $6.48\times$
on para and kernel, with corresponding space savings of $4.74$ and $3.24$ percentage points.
By contrast, RLCSA achieves $1.15\times$ and $2.98\times$ faster query speeds on influenza and einstein.en,
but incurs $2.17$ and $3.21$ percentage points higher space overhead.
Relative to FMI-Hybrid, FastCSA obtains a speedup of $4.37$–$196.20\times$ and lowers space consumption
by $0.23$–$3.23$ percentage points.
For GeCSA, FastCSA delivers marginally faster queries on para and kernel, while GeCSA exhibits
slightly better latency on influenza and einstein.en; nonetheless, FastCSA maintains
lower space occupancy with a reduction of $1.58$–$3.94$ percentage points.
Furthermore, FastCSA outperforms FM-Adaptive by $2.29$–$9.78\times$ in query speed and reduces
space usage by $1.14$–$8.54$ percentage points.

On the para dataset, FastCSA achieves a locating latency of $129.33$ ms, surpassing SR-CSA2 ($191.80$ ms),
and obtains a better compression ratio of $10.24\%$, compared with $12.88\%$ for SR-CSA2.
For influenza, kernel, and einstein.en, SR-CSA2 exhibits substantially lower query latencies ($0.46$ ms, $1.93$ ms, and $1.34$ ms) than FastCSA ($27.74$ ms, $4.45$ ms, and $52.96$ ms).
In terms of compression efficiency, FastCSA outperforms SR-CSA2 on influenza ($7.05\%$ vs. $10.88\%$), whereas SR-CSA2 achieves slightly better space performance on kernel ($4.94\%$ vs. $5.94\%$) and einstein.en ($0.35\%$ vs. $2.90\%$). Consistent with previous discussions, SR-CSA2 lacks full functional support for all three query operations. Thus, its marginal space advantage on kernel cannot be recognized as a comprehensive performance improvement over FastCSA.

The superior space efficiency of FastCSA on highly repetitive datasets primarily benefits from
its HEF sublist encoding mechanism. As summarized in Columns $4$–$5$ of Table \ref{tab:textstatic},
highly repetitive texts contain abundant $1$-gaps in the $\Psi$ sequence and long continuous
increment sequences within sublists, which can be effectively captured by both the Gap-$1$ strategy
of GeCSA and the HEF scheme of FastCSA. Specifically, the average run length reaches $95.12$ on kernel
and $2288.05$ on einstein.en. Such prevalent long increment sequences enable the implicit run representation
of HEF to eliminate redundant space consumption effectively.
As illustrated in Fig. \ref{fig:sublistprop}, HEF encoding occupies over $99.9\%$ of all sublists
on highly repetitive datasets. Even for residual MIX-encoded sublists, HEF still accounts for
considerable space proportions, reaching $90.16\%$, $19.70\%$, and $36.19\%$ on para, kernel, and einstein.en, respectively.

FastCSA achieves a prominent speedup of $4.37$–$196.20\times$ over FMI-Hybrid on highly repetitive datasets.
This performance gain originates from the inherent frequent repeated patterns of repetitive text data.
The proposed fast locating algorithm caches intermediate computational results to avoid
redundant calculations, which accelerates suffix array value retrieval and enables efficient pattern locating.
As verified in existing research~\cite{HHLV2025}, such caching strategies are particularly effective
for data with strong repetitive structural features, despite varying applicability
across different text distributions.

Moreover, SA sampling step size induces a standard speed–space trade-off, which universally
applies to both CSA-based and FM-Index-based indexing schemes. A smaller sampling step size $s$
accelerates locating queries at the cost of increased index space, while a larger $s$ reduces
space overhead but elevates query latency. Reducing $s$ from $256$ to $128$ and further to $64$
increases the overall index size by approximately $3$ and $5$ percentage points, respectively.
Beyond sampling optimization, the outstanding query performance of FastCSA is further guaranteed
by its cache-optimized memory layout, instruction-level decoding optimizations, and constant-time
random access capability.

Finally, CSA and FM-Index families present distinct sensitivity to text alphabet size.
CSA-based methods are nearly insensitive to alphabet size $\sigma$, maintaining stable locating
performance across diverse text datasets. In contrast, the performance of FM-Index schemes
is highly dependent on $\sigma$. Practical FM-Index implementations adopt space-efficient
wavelet trees for Burrows–Wheeler Transform encoding, whose random access and decoding efficiency
are constrained by tree height and alphabet scale. Accordingly, FM-Index locating latency degrades
significantly under large-alphabet scenarios, while the CSA family retains robust and stable query performance.

\begin{figure*}[t]
\centering

\resizebox{0.74\textwidth}{!}{%
\begin{tikzpicture}
\begin{axis}[
    title={\Large{dblp.xml}},
    title style={at={(0.5,1.06)}, anchor=north, draw=none}, %fill=white
    xlabel={\Large{Compression ratio (\%)}},
    grid=both,
    enlargelimits=0.15,
    legend cell align=left,
    legend style={draw=black, at={(0.37,0.49)}, fill=white, align=left},
    ymode=log,
    log basis y={10},
    ylabel={\Large{Time (ms)}},
]
\addlegendimage{color=green, mark=o, mark size=3pt,only marks}; %Sada-CSA
\addlegendimage{color=brown, mark=x, mark size=4.1pt,mark options={thick},only marks}; % RLCSA
\addlegendimage{color=indiagreen, mark=*, mark size=2.5pt,only marks}; % FMI-Hybrid
\addlegendimage{color=azureblue, mark=triangle*, mark size=3pt,only marks}; % GeCSA
\addlegendimage{color=cornellred, mark=square*, mark size=2.2pt,only marks}; % FM-Adaptive
%\addlegendimage{color=brown, mark=+, mark size=3.5pt,mark options={thick},only marks}; % SR-CSA2
\addlegendimage{color=orange, mark=diamond*, mark size=3pt,only marks}; % FastCSA

\addplot[line width=1.4pt, color=green, mark=o, mark size=3pt]
coordinates{
	(42.213, 238.854) (35.573, 580.747) (32.252, 1299.960)};
\addlegendentry{Sada-CSA};

\addplot[line width=1.4pt, color=brown, mark=x, mark size=4.1pt]
coordinates{
	(41.281, 42.179) (29.499, 198.257) (23.633, 944.175)};
\addlegendentry{RLCSA};

\addplot[line width=1.4pt, color=indiagreen, mark=*, mark size=2.5pt]
coordinates{
	(29.445, 447.676) (20.949, 1020.940) (16.701, 2593.710)};
\addlegendentry{FMI-Hybrid};

\addplot[line width=1.4pt, color=azureblue, mark=triangle*, mark size=3pt]
coordinates{
	(29.053, 155.647) (22.899, 560.241) (20.370, 1526.200)};
\addlegendentry{GeCSA};

\addplot[line width=1.4pt, color=cornellred, mark=square*, mark size=2.2pt]
coordinates{
	(28.366, 910.034) (22.602, 1873.700) (19.815, 3789.120)};
\addlegendentry{FM-Adaptive};

%\addplot[line width=1.4pt, solid, color=brown, mark=+, mark size=4.1pt]
%coordinates{
%	(75.06, 6.589) (58.65, 6.075) (43.48, 7.566)};
%\addlegendentry{SR-CSA2};

\addplot[line width=1.4pt, solid, color=orange, mark=diamond*, mark size=3pt]
coordinates{
	(29.432, 196.461) (23.992, 585.485) (21.332, 1438.307)};
\addlegendentry{FastCSA};
\end{axis}
\end{tikzpicture}

\hspace{12pt}

\begin{tikzpicture}
\begin{axis}[
    title={\Large{enwiki}},
    title style={at={(0.5,1.07)}, anchor=north, draw=none}, %fill=white
    xlabel={\Large{Compression ratio (\%)}},
    grid=both,
    enlargelimits=0.15,
    legend style={draw=black, at={(0.98,0.98)}, fill=white},
    legend cell align=left,
    ytick ={100,500,...,2000},
%    y label style={at={(axis description cs:0.07,0.55)}},
%    ymode=log,
%    log basis y={10},
    ylabel={\Large{Time (ms)}},
]
%\addlegendimage{color=green, mark=o, mark size=3pt,only marks}; %Sada-CSA
%\addlegendimage{color=brown, mark=x, mark size=4.1pt,mark options={thick},only marks}; % RLCSA
\addlegendimage{color=indiagreen, mark=*, mark size=2.5pt,only marks}; % FMI-Hybrid
\addlegendimage{color=azureblue, mark=triangle*, mark size=3pt,only marks}; % GeCSA
\addlegendimage{color=cornellred, mark=square*, mark size=2.2pt,only marks}; % FM-Adaptive
%\addlegendimage{color=brown, mark=+, mark size=3.5pt,mark options={thick},only marks}; % SR-CSA2
\addlegendimage{color=orange, mark=diamond*, mark size=3pt,only marks}; % FastCSA

\addplot[line width=1.4pt, color=indiagreen, mark=*, mark size=2.5pt]
coordinates{
	(43.900, 153.429) (33.700, 478.334) (28.500, 1033.224)};
\addlegendentry{FMI-Hybrid};

\addplot[line width=1.4pt, color=azureblue, mark=triangle*, mark size=3pt]
coordinates{
	(47.276, 140.436) (40.632, 324.865) (37.410, 647.522)};
\addlegendentry{GeCSA};

\addplot[line width=1.4pt, color=cornellred, mark=square*, mark size=2.2pt]
coordinates{
	(39.600, 543.644) (32.600, 1065.212) (29.300, 1942.575)};
\addlegendentry{FM-Adaptive};

%\addplot[line width=1.4pt, solid, color=brown, mark=+, mark size=4.1pt]
%coordinates{
%	(168.42, 7.841) (113.53, 8.851) (79.17, 20.575)};
%\addlegendentry{SR-CSA2};

\addplot[line width=1.4pt, solid, color=orange, mark=diamond*, mark size=3pt]
coordinates{
	(47.033, 125.046) (40.750, 266.525) (38.484, 512.201)};
\addlegendentry{FastCSA};
\end{axis}
\end{tikzpicture}
} %END RESIZEBOX

\begin{minipage}{0.72\textwidth}
\centering
\small
\begin{tabularx}{1\textwidth}{p{46pt}p{16pt} | p{6pt} @{}*{2}{C}@{}p{6pt} @{}*{2}{C}@{} } \toprule
%\multicolumn{2}{c|}{\diagbox[innerwidth=62pt,height=0.5cm]{Method}{Dataset}}
\multirow{2}{*}{\diagbox[innerwidth=62pt,height=0.6cm]{Method}{Dataset}}
    &     & &\multicolumn{2}{c}{dblp.xml}
          & & \multicolumn{2}{c}{enwiki} \\ \cline{4-5} \cline{7-8}  \rule{0em}{1.2em}
    &     & & \multicolumn{1}{c}{compr. ($\%$)}  & \multicolumn{1}{c}{$T (\idrm{ms})$}
          & & \multicolumn{1}{c}{compr. ($\%$)} & \multicolumn{1}{c}{$T (\idrm{ms})$} \\ \hline \rule{0em}{1em}
{\hspace{0.2pt}}
\multirow{3}{*}{SR-CSA2}
      & 8   && 75.06 & 6.589   && 168.42 & 7.841   \\ \rule{0em}{1.2em}
      & 16  && 58.65 & 6.075   && 113.53 & 8.851   \\ \rule{0em}{1.2em}
      & 32  && 43.48 & 7.566   && 79.17  & 20.575  \\ \bottomrule
\end{tabularx}
\end{minipage}

\caption{The locating time per query in milliseconds (ms) on different suffix array sampling step size $s$
on semi-structured text data sets shown in Table \ref{tab:textstatic}, where compr. stands for the compression ratio.
For the same reason as in Fig. \ref{fig:locategeneral}, we separately present the results of the SR-CSA2
in a subsequent table.}
\label{fig:locatesemistructured}
\end{figure*}

{\bf Comparisons on semi-structured texts.}
Fig. \ref{fig:locatesemistructured} illustrates the average per-query locating time (in milliseconds)
under varying suffix array sampling step sizes $s$ on the two semi-structured datasets dblp.xml and enwiki
(Table \ref{tab:textstatic}). As listed in the fifth column of Table \ref{tab:textstatic},
dblp.xml has an average run length of $21.48$, while enwiki yields a much smaller value of $4.12$.
This discrepancy indicates that dblp.xml exhibits characteristics of highly repetitive texts,
whereas enwiki is consistent with general text distributions.

On the dblp.xml dataset under query-time minimization, FastCSA is $1.21\times$ faster than
Sada-CSA and reduces space occupancy by $12.78$ percentage points.
Among all baseline methods supporting the three fundamental queries, RLCSA achieves
the fastest locating speed, running $4.66\times$ faster than FastCSA at the cost of $11.85$ percentage points
higher space overhead. GeCSA delivers slightly faster queries than FastCSA while
saving $0.38$ percentage points of space. In addition, FM-Adaptive obtains the best compression ratio
of $28.38\%$, outperforming FastCSA's $29.43\%$, yet its query latency is $4.66\times$ higher.

When prioritizing compression ratio on dblp.xml, FMI-Hybrid achieves the minimal compression ratio
of $16.70\%$, superior to FastCSA's $21.33\%$, but runs $1.80\times$ slower.
SR-CSA2 accelerates locating operations by at least one order of magnitude over most competitors
(excluding RLCSA), but its space occupancy increases by $26.78$–$46.69$ percentage points, leading to
substantially higher storage overhead.

For the enwiki dataset, FastCSA achieves the fastest locating speed among all fully functional
compressed indexing methods, regardless of whether the evaluation prioritizes minimal query latency
or minimal compression ratio. Although SR-CSA2 achieves the overall best query performance across
all competitors, it suffers from prohibitive space costs, with space occupancy increased
by $50.67$–$128.82$ percentage points — several times the overhead of other compressed indexing schemes.

The FM-Index family achieves the best compression ratio but yields a slower locate time.
This is because dblp.xml and enwiki feature moderately to relatively large alphabet sizes of $97$ and $211$, respectively.
On the enwiki dataset, FastCSA is $1.12$--$3.79$ times faster than FM-Index family,
but uses  $3.13$--$9.18$ percentage points more space.

\subsubsection{Substring Extraction Performance}
\label{sec:extracttime}

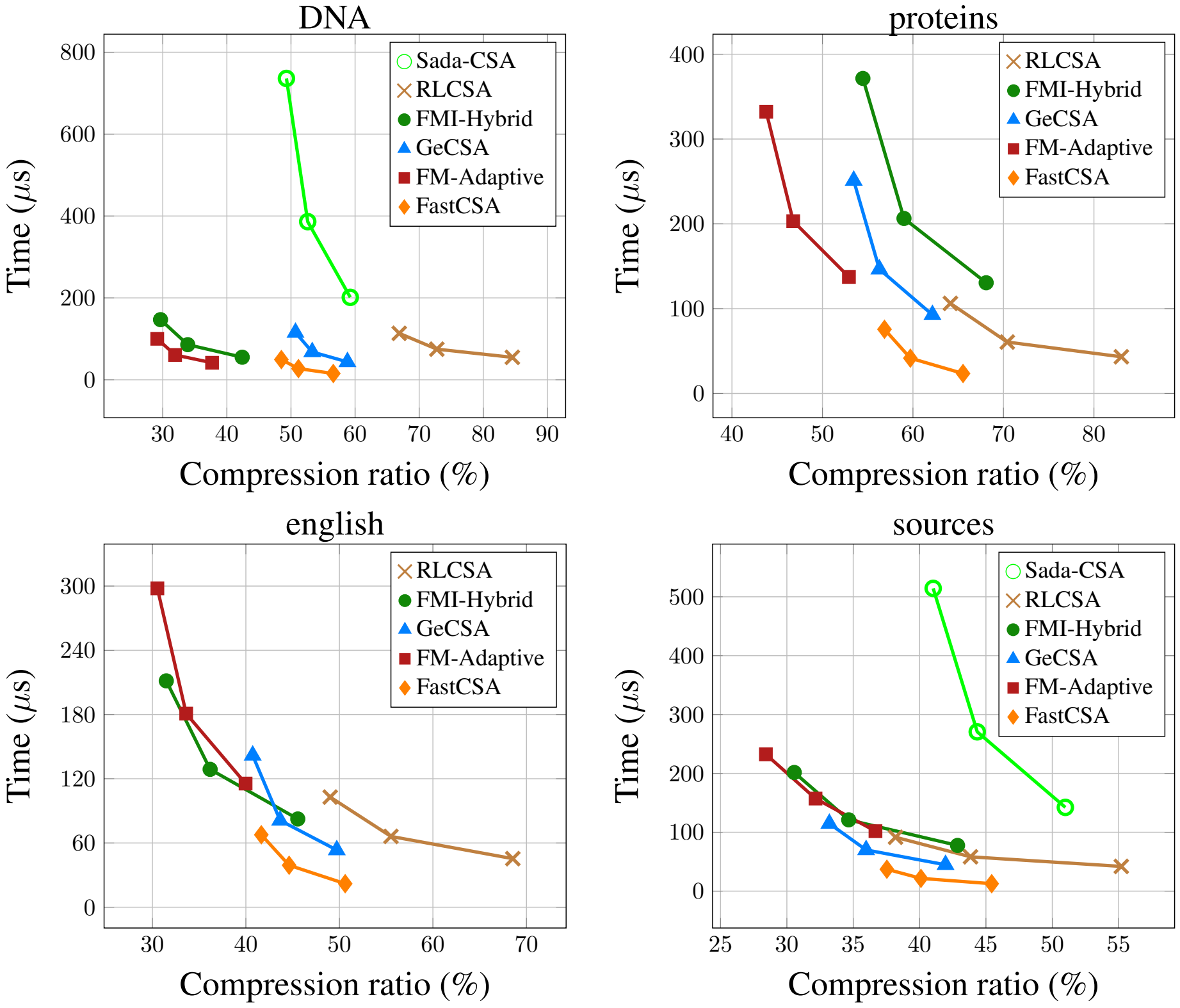
\begin{figure*}[htbp]
\centering

\resizebox{0.74\textwidth}{!}{%
\begin{tikzpicture}
\begin{axis}[
    title={\Large{DNA}},
    title style={at={(0.5,1.06)}, anchor=north, draw=none}, %fill=white
    xlabel={\Large{Compression ratio (\%)}},
    grid=both,
    enlargelimits=0.15,
    legend style={draw=black, at={(0.98,0.98)}},%fill=white
    legend cell align=left,
    ylabel={\Large{Time ($\mu$s)}},
]
\addlegendimage{color=green, mark=o, mark size=3pt,only marks}; %Sada-CSA
\addlegendimage{color=brown, mark=x, mark size=4.1pt,mark options={thick},only marks}; % RLCSA
\addlegendimage{color=indiagreen, mark=*, mark size=2.5pt,only marks}; % FMI-Hybrid
\addlegendimage{color=azureblue, mark=triangle*, mark size=3pt,only marks}; % GeCSA
\addlegendimage{color=cornellred, mark=square*, mark size=2.2pt,only marks}; % FM-Adaptive
\addlegendimage{color=orange, mark=diamond*, mark size=3pt,only marks}; % FastCSA

\addplot[line width=1.4pt, solid, color=green, mark=o, mark size=3pt]
coordinates{
	(59.253, 201.393) (52.612, 386.263) (49.292, 736.000)};
\addlegendentry{Sada-CSA};

\addplot[line width=1.4pt, solid, color=brown, mark=x, mark size=4.1pt]
coordinates{
	(84.532, 54.913) (72.751, 74.812) (66.888, 113.495)} ;
\addlegendentry{RLCSA};

\addplot[line width=1.4pt, solid, color=indiagreen, mark=*, mark size=2.5pt]
coordinates{
	(42.395, 55.176) (33.899, 85.778) (29.651, 146.861)};
\addlegendentry{FMI-Hybrid};

\addplot[line width=1.4pt, solid, color=azureblue, mark=triangle*, mark size=3pt]
coordinates{
	(58.806, 43.726) (53.314, 67.990) (50.703, 115.386)};
\addlegendentry{GeCSA};

\addplot[line width=1.4pt, solid, color=cornellred, mark=square*, mark size=2.2pt]
coordinates{
	(37.690, 41.584) (31.925, 60.686) (29.139, 100.100)};
\addlegendentry{FM-Adaptive};

\addplot[line width=1.4pt, solid, color=orange, mark=diamond*, mark size=3pt]
coordinates{
	(56.600, 15.373) (51.170, 27.343) (48.500, 49.399)};
\addlegendentry{FastCSA};

\end{axis}
\end{tikzpicture}

\hspace{12pt}

\begin{tikzpicture}
\begin{axis}[
    title={\Large{proteins}},
    title style={at={(0.5,1.06)}, anchor=north, draw=none},
    xlabel={\Large{Compression ratio (\%)}},
    grid=both,
    enlargelimits=0.15,
    legend style={draw=black, at={(0.98,0.98)}},
    legend cell align=left,
    ylabel={\Large{Time ($\mu$s)}},
]
%\addlegendimage{color=green, mark=o, mark size=3pt,only marks}; % Sada-CSA
\addlegendimage{color=brown, mark=x, mark size=4.1pt,mark options={thick},only marks}; % RLCSA
\addlegendimage{color=indiagreen, mark=*, mark size=2.5pt,only marks}; % FMI-Hybrid
\addlegendimage{color=azureblue, mark=triangle*, mark size=3pt,only marks}; % GeCSA
\addlegendimage{color=cornellred, mark=square*, mark size=2.2pt,only marks}; % FM-Adaptive
\addlegendimage{color=orange, mark=diamond*, mark size=3pt,only marks}; % FastCSA

%Sada-CSA cannot work on proteins.

\addplot[line width=1.4pt, color=brown, mark=x, mark size=4.1pt]
coordinates{
	(83.028, 43.278) (70.422, 60.630) (64.139, 106.241)};
\addlegendentry{RLCSA};

\addplot[line width=1.4pt, color=indiagreen, mark=*, mark size=2.5pt]
coordinates{
	(68.092, 130.546) (59.010, 206.380) (54.469, 371.455)};
\addlegendentry{FMI-Hybrid};

\addplot[line width=1.4pt, color=azureblue, mark=triangle*, mark size=3pt]
coordinates{
	(62.155, 92.748) (56.292, 146.516) (53.457, 251.080)};
\addlegendentry{GeCSA};

\addplot[line width=1.4pt, color=cornellred, mark=square*, mark size=2.2pt]
coordinates{
	(52.926, 137.388) (46.770, 203.178) (43.789, 332.116)};
\addlegendentry{FM-Adaptive};

\addplot[line width=1.4pt, solid, color=orange, mark=diamond*, mark size=3pt]
coordinates{
	(65.535, 23.560) (59.715, 41.652) (56.855, 75.674)};
\addlegendentry{FastCSA};

\end{axis}
\end{tikzpicture}
} % END RESIZEBOX

\resizebox{0.74\textwidth}{!}{%
\begin{tikzpicture}
\begin{axis}[
    title={\Large{english}},
    title style={at={(0.5,1.07)}, anchor=north, draw=none},
    xlabel={\Large{Compression ratio (\%)}},
    grid=both,
    enlargelimits=0.15,
    legend style={draw=black, at={(0.98,0.98)}},
    legend cell align=left,
    ytick ={0,60,...,300},
    ylabel={\Large{Time ($\mu$s)}},
]
%\addlegendimage{color=green, mark=o, mark size=3pt,only marks}; % Sada-CSA
\addlegendimage{color=brown, mark=x, mark size=4.1pt,mark options={thick},only marks}; % RLCSA
\addlegendimage{color=indiagreen, mark=*, mark size=2.5pt,only marks}; % FMI-Hybrid
\addlegendimage{color=azureblue, mark=triangle*, mark size=3pt,only marks}; % GeCSA
\addlegendimage{color=cornellred, mark=square*, mark size=2.2pt,only marks}; % FM-Adaptive
\addlegendimage{color=orange, mark=diamond*, mark size=3pt,only marks}; % FastCSA

%Sada-CSA cannot work on english.

\addplot[line width=1.4pt, color=brown, mark=x, mark size=4.1pt]
coordinates{
	(68.542, 45.367) (55.512, 66.137) (49.017, 102.857)};
\addlegendentry{RLCSA};

\addplot[line width=1.4pt, color=indiagreen, mark=*, mark size=2.5pt]
coordinates{
	(45.553, 82.430) (36.178, 128.780) (31.490, 211.430)};
\addlegendentry{FMI-Hybrid};

\addplot[line width=1.4pt, color=azureblue, mark=triangle*, mark size=3pt]
coordinates{
	(49.720, 53.401) (43.663, 81.085) (40.730, 141.831)};
\addlegendentry{GeCSA};

\addplot[line width=1.4pt, color=cornellred, mark=square*, mark size=2.2pt]
coordinates{
	(39.968, 115.512) (33.618, 180.859) (30.538, 297.852)};
\addlegendentry{FM-Adaptive};

\addplot[line width=1.4pt, solid, color=orange, mark=diamond*, mark size=3pt]
coordinates{
	(50.619, 21.960) (44.625, 39.191) (41.651, 67.659)};
\addlegendentry{FastCSA};
\end{axis}
\end{tikzpicture}

\hspace{12pt}

\begin{tikzpicture}
\begin{axis}[
    title={\Large{sources}},
    title style={at={(0.5,1.05)}, anchor=north, draw=none}, %fill=white
    xlabel={\Large{Compression ratio (\%)}},
    grid=both,
    enlargelimits=0.15,
    ytick ={0,100,...,500},
    legend style={draw=black, at={(0.98,0.98)}},
    legend cell align=left,
    ylabel={\Large{Time ($\mu$s)}},
]
\addlegendimage{color=green, mark=o, mark size=3pt,only marks}; %Sada-CSA
\addlegendimage{color=brown, mark=x, mark size=4.1pt,mark options={thick},only marks}; % RLCSA
\addlegendimage{color=indiagreen, mark=*, mark size=2.5pt,only marks}; % FMI-Hybrid
\addlegendimage{color=azureblue, mark=triangle*, mark size=3pt,only marks}; % GeCSA
\addlegendimage{color=cornellred, mark=square*, mark size=2.2pt,only marks}; % FM-Adaptive
\addlegendimage{color=orange, mark=diamond*, mark size=3pt,only marks}; % FastCSA

\addplot[line width=1.4pt, green, mark=o, mark size=3pt]
coordinates{
	(50.986, 142.245) (44.346, 270.593 ) (41.026, 514.276)};
\addlegendentry{Sada-CSA};

\addplot[line width=1.4pt, color=brown, mark=x, mark size=4.1pt]
coordinates{
	(55.200, 41.988) (43.839, 58.282) (38.189, 91.541)};
\addlegendentry{RLCSA};

\addplot[line width=1.4pt, color=indiagreen, mark=*, mark size=2.5pt]
coordinates{
	(42.862, 77.625) (34.658, 121.071) (30.557, 201.581)};
\addlegendentry{FMI-Hybrid};

\addplot[line width=1.4pt, color=azureblue, mark=triangle*, mark size=3pt]
coordinates{
	(41.954, 44.757) (35.972, 70.005) (33.200, 114.719)};
\addlegendentry{GeCSA};

\addplot[line width=1.4pt, color=cornellred, mark=square*, mark size=2.2pt]
coordinates{
	(36.676, 101.852) (32.158, 157.242) (28.418, 232.398)};
\addlegendentry{FM-Adaptive};

\addplot[line width=1.4pt, solid, color=orange, mark=diamond*, mark size=3pt]
coordinates{
	(45.434, 12.598) (40.104, 21.631) (37.535, 37.188)};
\addlegendentry{FastCSA};
\end{axis}
\end{tikzpicture}
} %END RESIZEBOX

\caption{The substring extracting time per query in microseconds ($\mu$s) at different suffix array
sampling step size $d$ on general text data sets shown in Table \ref{tab:textstatic}, where
the default inverse suffix array sampling step $d = 16s$ for Sada-CSA, $d = s$ for RLCSA,
$d = 2s$ for FMI-Hybrid, $d = s$ for GeCSA and FM-Adaptive, and $d = s$ for FastCSA.}
\label{fig:extractgeneral}
\end{figure*}

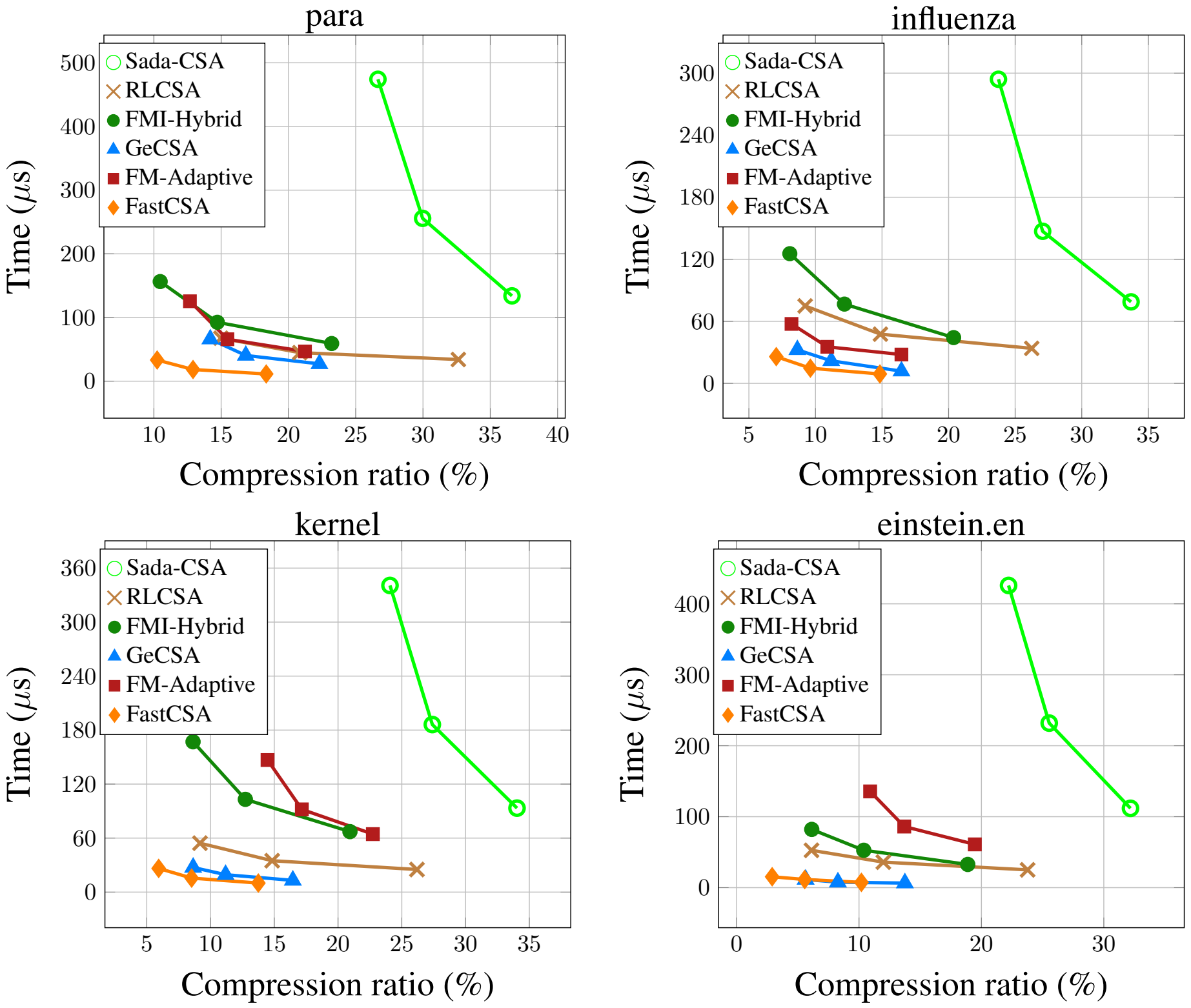
\begin{figure*}[htbp]
\centering

\resizebox{0.74\textwidth}{!}{%
\begin{tikzpicture}
\begin{axis}[
    title={\Large{para}},
    title style={at={(0.5,1.05)}, anchor=north, draw=none}, %fill=white
    xlabel={\Large{Compression ratio (\%)}},
    grid=both,
    enlargelimits=0.15,
    legend style={draw=black, at={(0.35,0.98)}},
    legend cell align=left,
    ytick ={0,100,...,500},
%    y label style={at={(axis description cs:0.07,0.55)}},
%    ymode=log,
%    log basis y={10},
    ylabel={\Large{Time ($\mu$s)}},
]
\addlegendimage{color=green, mark=o, mark size=3pt,only marks}; %Sada-CSA
\addlegendimage{color=brown, mark=x, mark size=4.1pt,mark options={thick},only marks}; % RLCSA
\addlegendimage{color=indiagreen, mark=*, mark size=2.5pt,only marks}; % FMI-Hybrid
\addlegendimage{color=azureblue, mark=triangle*, mark size=3pt,only marks}; % GeCSA
\addlegendimage{color=cornellred, mark=square*, mark size=2.2pt,only marks}; % FM-Adaptive
\addlegendimage{color=orange, mark=diamond*, mark size=3pt,only marks}; % FastCSA

\addplot[line width=1.4pt, color=green, mark=o, mark size=3pt]
coordinates{
	(36.613, 133.977) (29.972, 255.702) (26.652, 474.102)};
\addlegendentry{Sada-CSA};

\addplot[line width=1.4pt, color=brown, mark=x, mark size=4.1pt]
coordinates{
	(32.628, 34.037) (20.841, 44.827) (14.979, 67.567)};
\addlegendentry{RLCSA};

\addplot[line width=1.4pt, color=indiagreen, mark=*, mark size=2.5pt]
coordinates{
	(23.213, 59.135) (14.717, 92.479) (10.469, 156.450)};
\addlegendentry{FMI-Hybrid};

\addplot[line width=1.4pt, color=azureblue, mark=triangle*, mark size=3pt]
coordinates{
	(22.303, 27.212) (16.831, 40.415) (14.191, 66.045)};
\addlegendentry{GeCSA};

\addplot[line width=1.4pt, color=cornellred, mark=square*, mark size=2.2pt]
coordinates{
	(21.230, 46.674) (15.465, 65.878) (12.679, 125.521)};
\addlegendentry{FM-Adaptive};

\addplot[line width=1.4pt, solid, color=orange, mark=diamond*, mark size=3pt]
coordinates{
	(18.350, 11.320) (12.910, 18.320) (10.242, 33.240)};
\addlegendentry{FastCSA};
\end{axis}
\end{tikzpicture}

\hspace{12pt}

\begin{tikzpicture}
\begin{axis}[
    title={\Large{influenza}},
    title style={at={(0.5,1.06)}, anchor=north, draw=none}, %fill=white
    xlabel={\Large{Compression ratio (\%)}},
    grid=both,
    enlargelimits=0.15,
    legend style={draw=black, at={(0.35,0.98)}},
    legend cell align=left,
    ytick ={0,60,...,300},
%    y label style={at={(axis description cs:0.07,0.55)}},
%    ymode=log,
%    log basis y={10},
    ylabel={\Large{Time ($\mu$s)}},
]
\addlegendimage{color=green, mark=o, mark size=3pt,only marks}; %Sada-CSA
\addlegendimage{color=brown, mark=x, mark size=4.1pt,mark options={thick},only marks}; % RLCSA
\addlegendimage{color=indiagreen, mark=*, mark size=2.5pt,only marks}; % FMI-Hybrid
\addlegendimage{color=azureblue, mark=triangle*, mark size=3pt,only marks}; % GeCSA
\addlegendimage{color=cornellred, mark=square*, mark size=2.2pt,only marks}; % FM-Adaptive
\addlegendimage{color=orange, mark=diamond*, mark size=3pt,only marks}; % FastCSA

\addplot[line width=1.4pt, color=green, mark=o, mark size=3pt]
coordinates{
	(33.708, 78.802) (27.067, 147.059) (23.747, 294.091)};
\addlegendentry{Sada-CSA};

\addplot[line width=1.4pt, color=brown, mark=x, mark size=4.1pt]
coordinates{
	(26.245, 33.844) (14.879, 47.577) (9.224, 74.846)};
\addlegendentry{RLCSA};

\addplot[line width=1.4pt, color=indiagreen, mark=*, mark size=2.5pt]
coordinates{
	(20.378, 44.250) (12.175, 76.640) (8.073, 125.400)};
\addlegendentry{FMI-Hybrid};

\addplot[line width=1.4pt, color=azureblue, mark=triangle*, mark size=3pt]
coordinates{
	(16.459, 11.795) (11.183, 21.776) (8.641, 32.421)};
\addlegendentry{GeCSA};

\addplot[line width=1.4pt, color=cornellred, mark=square*, mark size=2.2pt]
coordinates{
	(16.458, 27.866) (10.888, 35.341)(8.199, 57.464)};
\addlegendentry{FM-Adaptive};

\addplot[line width=1.4pt, solid, color=orange, mark=diamond*, mark size=3pt]
coordinates{
	(14.840, 9.070) (9.620, 14.650) (7.054, 25.830)};
\addlegendentry{FastCSA};
\end{axis}
\end{tikzpicture}
} % END RESIZEBOX

\resizebox{0.74\textwidth}{!}{%
\begin{tikzpicture}
\begin{axis}[
    title={\Large{kernel}},
    title style={at={(0.5,1.06)}, anchor=north, draw=none}, %fill=white
    xlabel={\Large{Compression ratio (\%)}},
    grid=both,
    enlargelimits=0.15,
    legend style={draw=black,at={(0.35,0.98)}, fill=white, align=left},
    legend cell align=left,
    ytick ={0,60,...,350},
%    y label style={at={(axis description cs:0.07,0.55)}},
%    ymode=log,
%    log basis y={10},
    ylabel={\Large{Time ($\mu$s)}},
]
\addlegendimage{color=green, mark=o, mark size=3pt,only marks}; %Sada-CSA
\addlegendimage{color=brown, mark=x, mark size=4.1pt,mark options={thick},only marks}; % RLCSA
\addlegendimage{color=indiagreen, mark=*, mark size=2.5pt,only marks}; % FMI-Hybrid
\addlegendimage{color=azureblue, mark=triangle*, mark size=3pt,only marks}; % GeCSA
\addlegendimage{color=cornellred, mark=square*, mark size=2.2pt,only marks}; % FM-Adaptive
\addlegendimage{color=orange, mark=diamond*, mark size=3pt,only marks}; % FastCSA

\addplot[line width=1.4pt, color=green, mark=o, mark size=3pt]
coordinates{
	(34.035, 93.295) (27.395, 186.181) (24.074, 340.714)};
\addlegendentry{Sada-CSA};

\addplot[line width=1.4pt, color=brown, mark=x, mark size=4.1pt]
coordinates{
	(26.189, 25.093) (14.835, 34.873) (9.175, 54.350)};
\addlegendentry{RLCSA};

\addplot[line width=1.4pt, color=indiagreen, mark=*, mark size=2.5pt]
coordinates{
	(20.935, 67.200) (12.732, 103.050) (8.630, 167.020)};
\addlegendentry{FMI-Hybrid};

\addplot[line width=1.4pt, color=azureblue, mark=triangle*, mark size=3pt]
coordinates{
	(16.457, 13.010) (11.181, 19.348) (8.639, 27.362)};
\addlegendentry{GeCSA};

\addplot[line width=1.4pt, color=cornellred, mark=square*, mark size=2.2pt]
coordinates{
	(22.732, 64.423) (17.163, 91.890) (14.474, 146.775)};
\addlegendentry{FM-Adaptive};

\addplot[line width=1.4pt, solid, color=orange, mark=diamond*, mark size=3pt]
coordinates{
	(13.750, 10.030) (8.520, 15.560) (5.936, 26.320)};
\addlegendentry{FastCSA};
\end{axis}
\end{tikzpicture}

\hspace{12pt}

\begin{tikzpicture}
\begin{axis}[
    title={\Large{einstein.en}},
    title style={at={(0.5,1.06)}, anchor=north, draw=none}, %fill=white
    xlabel={\Large{Compression ratio (\%)}},
    grid=both,
    enlargelimits=0.15,
    legend style={draw=black, at={(0.35,0.98)}, fill=white},
    legend cell align=left,
    ytick ={0,100,...,450},
%    y label style={at={(axis description cs:0.07,0.55)}},
%    ymode=log,
%    log basis y={10},
    ylabel={\Large{Time ($\mu$s)}},
]
\addlegendimage{color=green, mark=o, mark size=3pt,only marks}; %Sada-CSA
\addlegendimage{color=brown, mark=x, mark size=4.1pt,mark options={thick},only marks}; % RLCSA
\addlegendimage{color=indiagreen, mark=*, mark size=2.5pt,only marks}; % FMI-Hybrid
\addlegendimage{color=azureblue, mark=triangle*, mark size=3pt,only marks}; % GeCSA
\addlegendimage{color=cornellred, mark=square*, mark size=2.2pt,only marks}; % FM-Adaptive
\addlegendimage{color=orange, mark=diamond*, mark size=3pt,only marks}; % FastCSA

\addplot[line width=1.4pt, color=green, mark=o, mark size=3pt]
coordinates{
	(32.180, 111.792) (25.539, 231.875) (22.219, 425.856)};
\addlegendentry{Sada-CSA};

\addplot[line width=1.4pt, color=brown, mark=x, mark size=4.1pt]
coordinates{
	(23.774, 25.048) (11.988, 35.974) (6.119, 52.608)};
\addlegendentry{RLCSA};

\addplot[line width=1.4pt, color=indiagreen, mark=*, mark size=2.5pt]
coordinates{
	(18.884, 32.700) (10.388, 52.690) (6.140, 82.080)};
\addlegendentry{FMI-Hybrid};

\addplot[line width=1.4pt, color=azureblue, mark=triangle*, mark size=3pt]
coordinates{
	(13.748, 6.458) (8.276, 7.689) (5.636, 11.553)};
\addlegendentry{GeCSA};

\addplot[line width=1.4pt, color=cornellred, mark=square*, mark size=2.2pt]
coordinates{
	(19.461, 60.960) (13.697, 86.147)(10.910, 135.610)};
\addlegendentry{FM-Adaptive};

\addplot[line width=1.4pt, solid, color=orange, mark=diamond*, mark size=3pt]
coordinates{
	(10.196, 7.430) (5.566, 11.470) (2.906, 15.360)};
\addlegendentry{FastCSA};
\end{axis}
\end{tikzpicture}
} %END RESIZEBOX

\caption{The substring extracting time per query in microseconds ($\mu$s) at different suffix array
sampling step size $d$ on highly repetitive text data sets shown in Table \ref{tab:textstatic}, where
the default inverse suffix array sampling step $d = 16s$ for Sada-CSA, $d = s$ for RLCSA,
$d = 2s$ for FMI-Hybrid, $d = s$ for GeCSA and FM-Adaptive, and $d = s$ for FastCSA.}
\label{fig:extractrepetitive}
\end{figure*}

\begin{figure*}[htbp]
\centering

\resizebox{0.74\textwidth}{!}{%
\begin{tikzpicture}
\begin{axis}[
    title={\Large{dblp.xml}},
    title style={at={(0.5,1.06)}, anchor=north, draw=none}, %fill=white
    xlabel={\Large{Compression ratio (\%)}},
    grid=both,
    enlargelimits=0.15,
    legend cell align=left,
    legend style={draw=black, at={(0.35,0.98)}, fill=white, align=left},
    ytick ={0,100,...,450},
%    y label style={at={(axis description cs:0.07,0.55)}},
%    ymode=log,
%    log basis y={10},
    ylabel={\Large{Time ($\mu$s)}},
]
\addlegendimage{color=green, mark=o, mark size=3pt,only marks}; %Sada-CSA
\addlegendimage{color=brown, mark=x, mark size=4.1pt,mark options={thick},only marks}; % RLCSA
\addlegendimage{color=indiagreen, mark=*, mark size=2.5pt,only marks}; % FMI-Hybrid
\addlegendimage{color=azureblue, mark=triangle*, mark size=3pt,only marks}; % GeCSA
\addlegendimage{color=cornellred, mark=square*, mark size=2.2pt,only marks}; % FM-Adaptive
\addlegendimage{color=orange, mark=diamond*, mark size=3pt,only marks}; % FastCSA

\addplot[line width=1.4pt, color=green, mark=o, mark size=3pt]
coordinates{
	(42.213, 136.663) (35.573, 231.368) (32.252, 461.320)};
\addlegendentry{Sada-CSA};

\addplot[line width=1.4pt, color=brown, mark=x, mark size=4.1pt]
coordinates{
	(41.281, 38.829) (29.499, 51.706) (23.633, 79.283)};
\addlegendentry{RLCSA};

\addplot[line width=1.4pt, color=indiagreen, mark=*, mark size=2.5pt]
coordinates{
	(29.445, 48.637) (20.949, 69.338) (16.701, 120.901)};
\addlegendentry{FMI-Hybrid};

\addplot[line width=1.4pt, color=azureblue, mark=triangle*, mark size=3pt]
coordinates{
	(29.053, 25.238) (22.899, 37.119) (20.370, 60.800)};
\addlegendentry{GeCSA};

\addplot[line width=1.4pt, color=cornellred, mark=square*, mark size=2.2pt]
coordinates{
	(28.366, 77.606) (22.602, 106.264) (19.815, 170.930)};
\addlegendentry{FM-Adaptive};

\addplot[line width=1.4pt, solid, color=orange, mark=diamond*, mark size=3pt]
coordinates{
	(29.432, 10.321) (23.992, 15.928) (21.332, 32.792)};
\addlegendentry{FastCSA};
\end{axis}
\end{tikzpicture}

\hspace{12pt}

\begin{tikzpicture}
\begin{axis}[
    title={\Large{enwiki}},
    title style={at={(0.5,1.07)}, anchor=north, draw=none}, %fill=white
    xlabel={\Large{Compression ratio (\%)}},
    grid=both,
    enlargelimits=0.15,
    legend style={draw=black, at={(0.98,0.98)}, fill=white},
    legend cell align=left,
    ytick ={0,50,...,350},
%    y label style={at={(axis description cs:0.07,0.55)}},
%    ymode=log,
%    log basis y={10},
    ylabel={\Large{Time ($\mu$s)}},
]
%\addlegendimage{color=green, mark=o, mark size=3pt,only marks}; %Sada-CSA
%\addlegendimage{color=brown, mark=x, mark size=4.1pt,mark options={thick},only marks}; % RLCSA
\addlegendimage{color=indiagreen, mark=*, mark size=2.5pt,only marks}; % FMI-Hybrid
\addlegendimage{color=azureblue, mark=triangle*, mark size=3pt,only marks}; % GeCSA
\addlegendimage{color=cornellred, mark=square*, mark size=2.2pt,only marks}; % FM-Adaptive
\addlegendimage{color=orange, mark=diamond*, mark size=3pt,only marks}; % FastCSA

\addplot[line width=1.4pt, color=indiagreen, mark=*, mark size=2.5pt]
coordinates{
	(43.900, 57.298) (33.700, 108.130) (28.500, 258.235)};
\addlegendentry{FMI-Hybrid};

\addplot[line width=1.4pt, color=azureblue, mark=triangle*, mark size=3pt]
coordinates{
	(47.276, 81.230) (40.632, 122.419) (37.410, 148.392)};
\addlegendentry{GeCSA};

\addplot[line width=1.4pt, color=cornellred, mark=square*, mark size=2.2pt]
coordinates{
	(39.600, 140.569) (32.600, 196.036) (29.300, 332.682)};
\addlegendentry{FM-Adaptive};

\addplot[line width=1.4pt, solid, color=orange, mark=diamond*, mark size=3pt]
coordinates{
	(47.033, 27.007) (40.750, 42.565) (38.484, 70.467)};
\addlegendentry{FastCSA};
\end{axis}
\end{tikzpicture}
} %END RESIZEBOX

\caption{The substring extracting time per query in microseconds ($\mu$s)  at different suffix array
sampling step size $d$ on semi-structured text data sets shown in Table \ref{tab:textstatic}, where
the default inverse suffix array sampling step $d = 16s$ for Sada-CSA, $d = s$ for RLCSA,
$d = 2s$ for FMI-Hybrid, $d = s$ for GeCSA and FM-Adaptive, and $d = s$ for FastCSA.}
\label{fig:extractsemistructured}
\end{figure*}
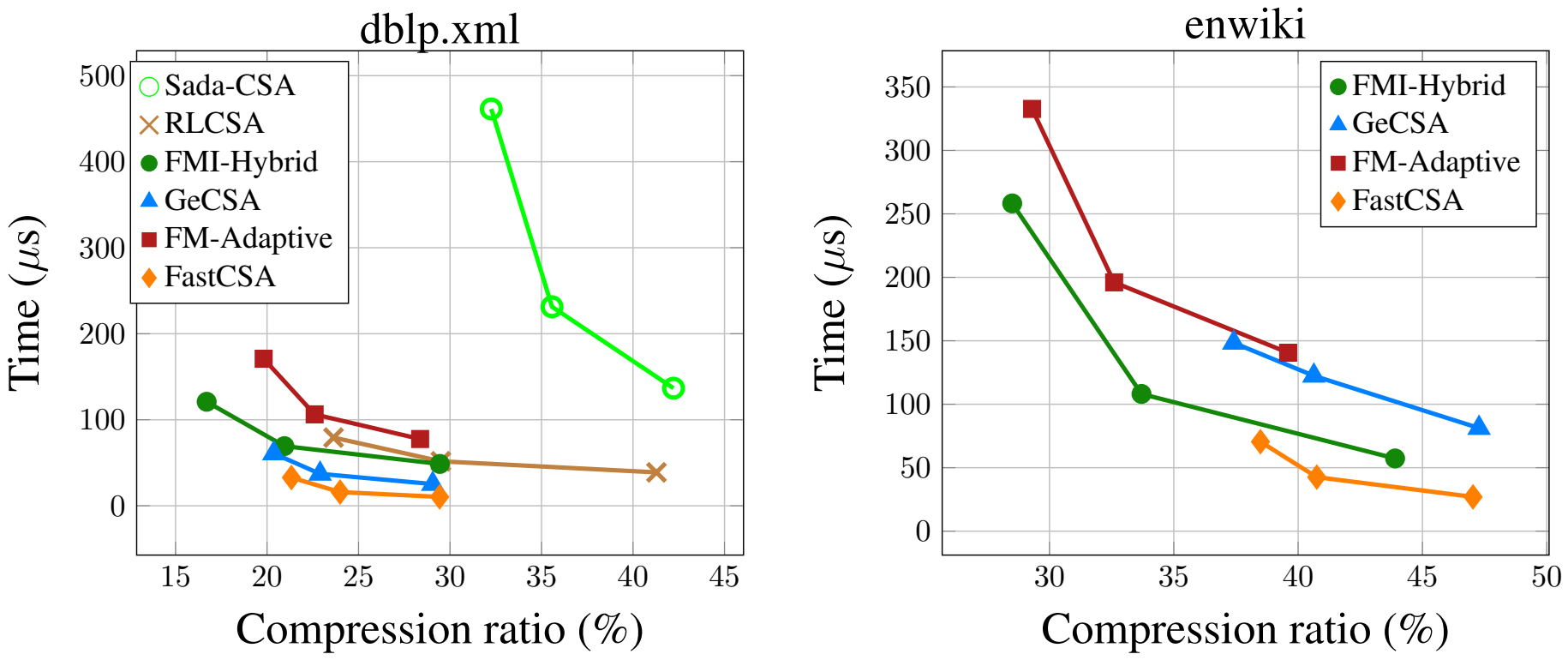

Fig. \ref{fig:extractgeneral}, Fig. \ref{fig:extractrepetitive}, and Fig. \ref{fig:extractsemistructured}
illustrate the average per-query substring extraction time (in microseconds, $\mu$s)
under varying inverse suffix array sampling step sizes $d$ for the general, highly repetitive,
and semi-structured datasets in Table \ref{tab:textstatic}, respectively.
Across all evaluated datasets, FastCSA achieves the most efficient substring extraction latency
among all baseline methods while maintaining competitive or superior space occupancy.
The only exception is the einstein.en dataset, where GeCSA delivers marginally lower extraction latency.
Overall, FastCSA exhibits robust and superior performance across diverse text workloads,
rendering it an effective and practical scheme within the CSA family.

{\bf Comparisons on general texts.}
As illustrated in Figure \ref{fig:extractgeneral}, FastCSA achieves the fastest substring extraction speed
across all general datasets, including DNA, proteins, english, and sources.
In comparison with Sada-CSA, FastCSA is $13.10$ and $11.29\times$ faster while reducing space occupancy
by $2.65$ and $5.55$ percentage points, respectively.
Against RLCSA, FastCSA yields speedups of $14.90\times$, $1.84\times$, $2.07\times$, and $3.33\times$, with substantial space savings of $27.93$, $17.49$, $17.92$, and $9.77$ percentage points.

FastCSA also outperforms GeCSA by $3.84\times$, $3.94\times$, $2.43\times$, and $3.55\times$
in query speed with comparable storage overhead. It runs $3.59\times$, $5.54\times$, $3.75\times$,
and $6.16\times$ faster than FMI-Hybrid, at the cost of $2.57$–$13.21$ percentage points higher space occupancy. Similarly, FastCSA achieves $2.71\times$, $5.83\times$, $5.26\times$, and $8.08\times$
higher throughput than FM-Adaptive, accompanied by an increased space overhead of $8.76$–$18.92$ percentage points. Furthermore, FastCSA maintains consistent superior extraction performance under the compression-optimized configuration.

{\bf Comparisons on highly repetitive texts.}
As shown in Fig. \ref{fig:extractrepetitive}, FastCSA achieves the fastest substring extraction speed
on three of the four highly repetitive datasets, including para, influenza, and kernel,
while GeCSA obtains the lowest latency on the einstein.en dataset. Under the query-time-minimization setting,
FastCSA outperforms Sada-CSA by $11.84\times$, $8.69\times$, $9.30\times$, and $15.05\times$
in query speed, reducing space occupancy by $18.26$, $18.87$, $20.28$, and $21.98$ percentage points, respectively. Compared with RLCSA, FastCSA delivers $3.00\times$, $3.73\times$, $2.50\times$, and $3.37\times$
speedups with space overhead reduced by $14.28$, $11.40$, $12.44$, and $13.58$ percentage points
across all highly repetitive datasets.

FastCSA also runs $5.22\times$, $4.88\times$, $6.70\times$, and $4.40\times$ faster than FMI-Hybrid
while lowering space usage by $4.86$, $5.54$, $7.18$, and $8.69$ percentage points.
On para, influenza, and kernel, FastCSA exceeds GeCSA in query speed by $2.40\times$, $1.30\times$, and $1.29\times$ and reduces space occupancy by $3.95$, $1.62$, and $2.71$ percentage points, respectively.
Furthermore, FastCSA achieves $4.12\times$, $3.07\times$, $6.42\times$, and $8.20\times$ faster extraction
than FM-Adaptive, with space consumption decreased by $2.88$, $1.62$, $8.98$, and $9.26$ percentage points.
Notably, FastCSA maintains stable and consistent extraction performance under both compression-optimized and query-latency-optimized configurations.

{\bf Comparisons on semi-structured texts.}
For the dblp.xml dataset, FastCSA consistently outperforms baseline methods under both query-latency-optimized and compression-optimized configurations. It runs $13.24\times$ and $14.07\times$ faster than Sada-CSA
while reducing space usage by $12.78$ and $10.92$ percentage points, respectively.
Compared with RLCSA, FastCSA achieves speedups of $3.76\times$ and $2.42\times$, along with
space reductions of $11.85$ and $2.30$ percentage points.
In addition, FastCSA surpasses FMI-Hybrid, GeCSA, and FM-Adaptive by $2.44$–$7.52\times$ and
$1.85$–$5.21\times$ under the two optimization scenarios, while maintaining comparable space overhead.

For the enwiki dataset, FastCSA delivers $2.12$–$5.21\times$ and $2.11$–$4.72\times$ higher extraction
efficiency than FMI-Hybrid, GeCSA, and FM-Adaptive across the two evaluation settings.
Its space occupancy is comparable to GeCSA, yet $3.13$–$9.18$ percentage points higher than
that of FM-Index-based methods.

Experimental results verify that FastCSA achieves superior substring extraction efficiency
across diverse datasets, which can be mainly attributed to its sublist-block architecture
and cache-friendly decoding mechanism. As demonstrated in Fig.~\ref{fig:sublistprop} and Fig.~\ref{fig:blockprop}, MIX encoding dominates the sublist-level organization of general texts, with BM, HEF, and BG encodings
serving as its core block-level components. Benefiting from a fixed block size of $b = 256$,
FastCSA further accelerates decoding and locating procedures via SIMD instruction vectorization
and loop unrolling optimizations.

Specifically, BG encoding well adapts to the prevalent $1$-gap distributions observed
in most datasets (Table \ref{tab:textstatic}). In BG-formatted blocks, the majority of $1$-gaps
are compactly represented as bitvectors, allowing fast prefix-sum computation via popcount operations.
Only a small fraction of non-$1$ gaps require Elias-$\gamma$ encoding~\cite{Elias1975}.
Owing to their low proportion in the overall data distribution, the sequential decoding overhead
introduced by gamma encoding is substantially alleviated.

For highly repetitive datasets, sublists contain abundant continuous increment sequences (ISs).
FastCSA extensively employs HEF encoding to implicitly represent such ISs using searchable EF-compressed lists,
which support constant-time random access and enable rapid internal sequence localization.
In contrast, FM-Index-based methods rely heavily on wavelet-tree rank queries, whose performance
is highly sensitive to alphabet size. For large-alphabet data such as english and enwiki,
such inherent structural limitations lead to considerable accumulated latency during substring extraction.

\section{Conclusion and Future Work}
\label{sec:conclusion}

In this paper, we propose FastCSA, a very fast data structure for the
the compressed suffix array with competitive space efficiency in large datasets.
FastCSA uses $t \idcal{H}_{k} + 3t + o(t)$ bits of space, where $\idcal{H}_{k}$ denotes
the $k$th-order entropy of~$\idcal{T}$ and $k \leq \alpha \log_\sigma t - 1$ for some constant $0 < \alpha < 1$.
We introduce HEF, a new code that effectively captures increment sequence distribution in normalized sublists and
sublist blocks.
We further adopt diverse complementary encodings including block-level HEF encoding to capture
block-scale run characteristics and heterogeneous patterns.
The complementary design of the combined encoding scheme enables FastCSA to adapt to
a wide range of symbol distributions, covering both general and highly repetitive text datasets.
Extensive experiments show that FastCSA supports very fast pattern locating and substring extraction in practice.

Recently, an entropy-space self-index framework CGraphIndex \cite{HYHV2025,deepwikiCGraphIndex}
has been developed particularly for dealing with large-scale labeled property multidigraphs
--- a model for complex graph data such as the Linked Data Benchmark Council (LDBC) social networks \cite{EALLDBC2015,SWSLDBC2022}.
CGraphIndex demonstrates significant advantages in both storage efficiency and query performance
when compared to popular graph database systems \cite{Neo4j}
on the graph queries and analytics for the large LDBC social network benchmark (SNB) \cite{LDBCBenchmark}.
In CGraphIndex, fast property extraction serves as key components.
As such, developing a fast text self-index in entropy space
is a critical challenge for optimizing the storage, query,  and  graph analytics capabilities of
large-scale complex graph data management systems.
Future work includes extending FastCSA to index complex property graph data.

\section{Acknowledgments}

We thank Simon Gog for sharing code.
Earlier versions \cite{HHV2024,HHYV2024} were presented as invited talks
at the Millennium Institute for Foundational Research on Data (IMFD) Workshop in Santiago, Chile in January 2024
and at the 40th anniversary Israel Stringology Conference in Neve Ilan, Israel in September 2024.
Some expositions in this paper draw from the authors' prior work \cite{HLV2023,GGV2005,HHV2024,HHYV2024}
to introduce several concepts and preliminaries.
This work was supported in part by the National Natural Science Foundation of China under Grant No. 62272358.

\bibliographystyle{unsrt}
\bibliography{OptCSAbibTALG}

@Article{Shannon1948,
  author     = {C. E. Shannon},
  title      = {A Mathematical Theory of Communication},
  journal    = {Bell Syst. Techn. J.},
  year       = {1948},
  volume     = {27},
  number     = {3},
  pages      = {379--423},
  publisher  = {Nokia Bell Labs},
  url        = {https://doi.org/10.1002/j.1538-7305.1948.tb01338.x}
}

@InProceedings{GV2000,
  author       = {Grossi, Roberto and Vitter, Jeffrey Scott},
  title        = {Compressed Suffix Arrays and Suffix Trees with Applications to Text Indexing and String Matching},
  booktitle    = {Proceedings of the 32nd ACM Symposium on Theory of Computing (STOC'00)},
  year         = {2000},
  pages        = {397--406},
  publisher    = {Association for Computing Machinery},
  address	   = {New York, NY, USA},
  url          = {https://doi.org/10.1145/335305.335351}
}

@InProceedings{GGV2003,
  author       = {Grossi, Roberto and Gupta, Ankur and Vitter, Jeffrey Scott},
  title        = {High-order Entropy-compressed Text Indexes},
  booktitle    = {Proceedings of the 14th ACM-SIAM Symposium on Discrete Algorithms (SODA'03)},
  year         = {2003},
  pages        = {841--850},
  publisher    = {Association for Computing Machinery},
  address	   = {New York, NY, USA},
  url          = {https://dl.acm.org/doi/10.5555/644108.644250}
}

@InProceedings{GVX2011,
  author       = {Grossi, Roberto and Vitter, Jeffrey Scott and Xu, Bojian},
  title        = {Wavelet trees: From Theory to Practice},
  booktitle    = {Proceedings of the 1st International Conference on Data Compression, Communications and Processing},
  year         = {2011},
  pages        = {210--221},
  publisher    = {IEEE Computer Society},
  address	   = {Washington, DC},
  url          = {https://doi.org/10.1109/CCP.2011.16}
}

@Misc{GGV2005,
  author       = {Grossi, Roberto and Gupta, Ankur and Vitter, Jeffrey Scott},
  title        = {An Algorithmic Framework for Compression and Text Indexing},
  journal      = { },
  year         = {2005},
  pages        = {38},
  volume       = {},
  howpublished = {\url{http://www.ittc.ku.edu/~jsv/Papers/GGV05.algorithmicframework.pdf}},
}

@Article{GV2005,
  author       = {Grossi, Roberto and Vitter, Jeffrey Scott},
  title        = {Compressed Suffix Arrays and Suffix Trees with Applications to Text Indexing and String Matching},
  journal      = {SIAM Journal on Computing},
  year         = {2005},
  pages        = {378--407},
  volume       = {35},
  number       = {2},
  url          = {https://doi.org/10.1137/S0097539702402354}
}

@Article{FGGV2006,
  author       = {Foschini, Luca and Grossi, Roberto and Gupta, Ankur and Vitter, Jeffrey Scott},
  title        = {When Indexing Equals Compression: Experiments with Compressing Suffix Arrays and Applications},
  journal      = {ACM Transactions on Algorithms},
  note         = {A shorter version appears in
                  L.~Foschini, R.~Grossi, A.~Gupta, and J.~S. Vitter,
                 ``Fast compression with a static model in high-order entropy,''
                 Proceedings of IEEE Data Compression Conference, Snowbird, Utah, March 2004, 62--71
                 and  in
                 R. Grossi, A. Gupta, and J. S. Vitter,
                 ``When Indexing Equals Compression: Experiments with Compressing Suffix Arrays and Applications,''
                 Proceedings of the 15th Annual SIAM/ACM Symposium on Discrete Algorithms (SODA '04),
                 New Orleans, LA, January 2004, 636--645},
  year         = {2006},
  pages        = {611--639},
  volume       = {2},
  number       = {4},
  url          = {https://doi.org/10.1145/1198513.1198521}
}

@InProceedings{PGGV2025,
  author       = {Paolo Ferragina and Raffaele Giancarlo and Roberto Grossi and Giovanna Rosone and Rossano Venturini and Jeffrey Scott Vitter},
  title        = {{Wavelet} {Tree}, {Part II}: Text Indexing},
  booktitle    = {The Expanding World of Compressed Data: Giovanni Manzini Festschrift},
  publisher    = {OASIcs, Schloss Dagstuhl, Leibniz-Zentrum für Informatik},
  year         = {2025},
  pages        = {4:1-4:10},
  address	   = {Venice, Italy},
  url          = {https://doi.org/10.4230/OASIcs.Manzini.4},
}

@InProceedings{PGMV2025,
  author       = {Paolo Ferragina and Raffaele Giancarlo and Giovanni Manzini and Giovanna Rosone and Rossano Venturini and Jeffrey Scott Vitter},
  title        = {{Wavelet} {Tree}, {Part I}: A Brief History},
  booktitle    = {From Strings to Graphs, and Back Again: Roberto Grossi Festschrift},
  publisher    = {OASIcs, Schloss Dagstuhl, Leibniz-Zentrum für Informatik},
  year         = {2025},
  pages        = {15:1-15:11},
  address	   = {Venice, Italy},
  url          = {https://doi.org/10.4230/OASIcs.Grossi.15},
}

@Article{SWSLDBC2022,
  author       = {Sz{\'a}rnyas, G{\'a}bor and Waudby, Jack and Steer, Benjamin A. and Szak{\'a}llas, D{\'a}vid and
                  Birler, Altan and Wu, Mingxi and Zhang, Yuchen and Boncz, Peter},
  title        = {The {LDBC} Social Network Benchmark: Business Intelligence Workload},
  journal      = {PVLDB},
  year         = {2022},
  pages        = {877--890},
  volume       = {16},
  number       = {4},
  url          = {https://doi.org/10.14778/3574245.3574270}
}

@InProceedings{EALLDBC2015,
  author       = {Erling, Orri and Averbuch, Alex and Larriba-Pey, Josep and Chafi, Hassan and Gubichev, Andrey and
                  Prat, Arnau and Pham, Minh-Duc and Boncz, Peter},
  title        = {The {LDBC} Social Network Benchmark: Interactive Workload},
  booktitle    = {SIGMOD},
  year         = {2015},
  pages        = {619--630},
  publisher    = {Association for Computing Machinery},
  address      = {New York, NY, USA},
  url          = {https://doi.org/10.1145/2723372.2742786}
}

@Misc{LDBCBenchmark,
  author       = {Renzo Angles and  J\'{a}nos Benjamin Antal and  Alex Averbuch and Altan Birler and
                  Peter A. Boncz and M\'{a}rton Búr and Orri Erling and Andrey Gubichev and
                  Vlad Haprian and  Moritz Kaufmann  and Josep Llu\'{i}s Larriba-Pey and Norbert Mart\'{i}nez and
                  J\'{o}zsef Marton and Marcus Paradies and  Minh-Duc Pham and Arnau Prat-P\'{e}rez and
                  David P\"{u}roja and Mirko Spasi\'{c} and  Benjamin A. Steer and D\'{a}vid Szak\'{a}llas and
                  G\'{a}bor Sz\'{a}rnyas and Jack Waudby and Mingxi Wu and Jack Waudby and Yuchen Zhang},
  title        = {The {LDBC} Social Network Benchmark --- version 0.4.0-SNAPSHOT (17ef761)},
  year         = {2024},
  url          = {https://arxiv.org/abs/2001.02299},
}

@Incollection{Neo4j,
  author       = {Robinson, Ian and Webber, Jim and Eifrem, Emil},
  title        = {Graph Database Internals},
  booktitle    = {Graph Databases, 2nd Edition},
  year         = {2015},
  pages        = {149--170},
  publisher    = {O'Reilly Media, Inc.},
  address      = {California, USA},
  url          = {https://www.oreilly.com/library/view/graph-databases/9781449356255/ch06.html}
}

@Misc{Vitter2025,
  author       = {Vitter, Jeffrey Scott},
  title        = {A Brief History of Wavelet Trees},
  booktitle    = {Roberto Grossi Festschrift},
  note         = {Roberto Grossi Festschrift, Invited talk, Venice, Italy},
  year         = {2025},
  pages        = { },
  publisher    = {July 25}
}

@Misc{HV2026,
  author       = {Hongwei Huo and Jeffrey Scott Vitter},
  title        = {Fast Text Self-Index With High-Order Entropy Space Based Upon Sublist Increment Sequences},
  journal      = {},
  year         = {2026},
  volume       = { },
  howpublished = {Submitted},
  pages        = { }
}

@Article{GHH2025,
  author       = {Lilu Guo and Zongtao He and Hongwei Huo},
  title        = {Panaln: Indexing Pangenome for Read Alignment},
  journal      = {Bioinformatics},
  year         = {2025},
  volume       = {2025},
  number       = {btaf476},
  pages        = {1--9},
  url          = {https://doi.org/10.1093/bioinformatics/btaf476},
}

@InProceedings{HHLV2025,
  author       = {Huo, Hongwei and He, Zongtao and Liu, Pengfei and Vitter, Jeffrey Scott},
  title        = {{FM-Adaptive}: A Practical Data-Aware {FM-Index}},
  booktitle    = {The Expanding World of Compressed Data: Giovanni Manzini Festschrift},
  publisher    = {Schloss Dagstuhl -- Leibniz-Zentrum f{\"u}r Informatik},
  year         = {2025},
  pages        = {5:1–5:23},
  address	   = {Dagstuhl, Germany},
  url          = {https://doi.org/10.4230/OASIcs.Manzini.5},
}

@InProceedings{HYHV2025,
  author       = {Huo, Hongwei and Yu, Yongze and He, Zongtao and Vitter, Jeffrey Scott},
  title        = {Indexing Labeled Property Multidigraphs in Entropy Space, With Applications},
  booktitle    = {In Proceedings of the 41st IEEE International Conference on Data Engineering (ICDE'25)},
  publisher    = {IEEE Computer Society},
  year         = {2025},
  pages        = {2478--2492},
  address	   = {Hong Kong SAR, China},
  url          = {https://doi.org/10.1109/icde65448.2025.00187},
}

@Misc{deepwikiCGraphIndex,
  author       = {Devin},
  title        = {DeepWiki CGraphIndex},
  volume       = { },
  number       = { },
  year         = {2025},
  pages        = {},
  url          = {https://deepwiki.com/Hongweihuo-Lab/CGraphIndex}
}

@InProceedings{HHV2024,
  author       = {Huo, Hongwei and He, Zongtao and Vitter, Jeffrey Scott},
  title        = {Text Indexing in Optimal Entropy Space, With Applications},
  booktitle    = {The Millennium Institute for Foundational Research on Data (IMFD) Workshop on Big Data},
  address      = {Invited talk, Santiago, Chile},
  year         = {2024},
  pages        = { },
  publisher    = {January 10}
}

@InProceedings{HHYV2024,
  author       = {Huo, Hongwei and He, Zongtao and Yu, Yongze and Vitter, Jeffrey Scott},
  title        = {Text Indexing in Optimal $k$th-order Entropy, With Applications},
  booktitle    = {the 40th anniversary Israel Stringology Conference},
  address      = {Invited talk, Neve Ilan, Israel},
  year         = {2024},
  pages        = { },
  publisher    = {September 15--18}
}

@Article{HLV2023,
  author       = {Huo, Hongwei and Long, Peng and Vitter, Jeffrey Scott},
  title        = {Practical High-order Entropy-compressed Text Self-indexing},
  journal      = {IEEE Transactions on Knowledge and Data Engineering},
  year         = {2023},
  volume       = {35},
  number       = {3},
  pages        = {2943--2960},
  url          = {https://doi.org/10.1109/TKDE.2021.3114401}
}

@Article{CHHV2021,
  author       = {Chen, Xiaoyang and Huo, Hongwei and Huan, Jun and Vitter, Jeffrey Scott and Zheng, Weiguo and Zou, Lei},
  title        = {\mbox{MSQ-Index}: A Succinct Index for Fast Graph Similarity Search},
  journal      = {IEEE Transactions on Knowledge and Data Engineering},
  year         = {2021},
  pages        = {2654--2668},
  volume       = {33},
  number       = {6},
  url          = {https://doi.org/10.1109/TKDE.2019.2954527}
}

@Article{LLH2022,
  author       = {Li, Zhize and Li, Jian and Huo, Hongwei},
  title        = {Optimal In-Place Suffix Sorting},
  journal      = {Information and Computation},
  year         = {2022},
  volume       = {285},
  number       = {Part B},
  pages        = {104818},
  url          = {https://doi.org/10.1016/j.ic.2021.104818}
}

@Article{HLWV2022,
  author       = {Huo, Hongwei and Liu, Pengfei and Wang, Chenhui and Jiang, Hongbo and Vitter, Jeffrey Scott},
  title        = {\mbox{CIndex}: Compressed Indexes for Fast Retrieval of FASTQ Files},
  journal      = {Bioinformatics},
  year         = {2022},
  pages        = {335--343},
  volume       = {38},
  number       = {2},
  url          = {https://doi.org/10.1093/bioinformatics/btab655}
}

@Article{HCGV2021,
  author       = {Huo, Hongwei and Chen, Xiaoyang and Guo, Xu and Vitter, Jeffrey Scott},
  title        = {Efficient Compression and Indexing for Highly Repetitive DNA Sequence Collections},
  journal      = {IEEE/ACM Transactions on Computational Biology and Bioinformatics},
  year         = {2021},
  pages        = {2394--2408},
  volume       = {18},
  number       = {6},
  url          = {https://doi.org/10.1109/TCBB.2020.2968323}
}

@InProceedings{HCZV2015,
  author       = {Huo, Hongwei and Chen, Longgang and Zhao, Heng and Vitter, Jeffrey Scott and Nekrich, Yakov and Yu, Qiang},
  title        = {A \mbox{Data-aware} {FM}-{I}ndex},
  booktitle    = {Proceedings of the 17th Workshop on Algorithm Engineering and Experiments (ALENEX'15)},
  year         = {2015},
  pages        = {10--23},
  publisher    = {Association for Computing Machinery},
  address	   = {New York, NY, USA},
  url          = {https://dl.acm.org/doi/10.5555/2789813.2789815}
}

@InProceedings{HCVN2014,
  author       = {Huo, Hongwei and Chen, Longgang and Vitter, Jeffrey Scott and Nekrich, Yakov},
  title        = {A Practical Implementation of Compressed Suffix Arrays with Applications to Self-indexing},
  booktitle    = {Proceedings of the Data Compression Conference (DCC'14)},
  year         = {2014},
  pages        = {292--301},
  publisher    = {IEEE Computer Society},
  address	   = {Washington, DC},
  url          = {https://doi.org/10.1109/DCC.2014.49}
}

@Article{Manzini2001,
  author       = {Manzini, Giovanni},
  title        = {An Analysis of the Burrows-Wheeler Transform},
  journal      = {Journal of the ACM},
  year         = {2001},
  pages        = {407--430},
  volume       = {48},
  number       = {3},
  url          = {https://doi.org/10.1145/382780.382782}
}

@InProceedings{FM2000,
  author       = {Ferragina, Paolo and Manzini, Giovanni},
  title        = {Opportunistic Data Structures with Applications},
  booktitle    = {Proceedings of the 41st Annual IEEE Symposium on Foundations of Computer Science (FOCS'00)},
  pages        = {390--398},
  year         = {2000},
  publisher    = {IEEE Computer Society},
  address	   = {Washington, DC},
  url          = {https://doi.org/10.1109/SFCS.2000.892127}
}

@InProceedings{FM2001,
  author     = {Ferragina, Paolo and Manzini, Giovanni},
  title      = {An Experimental Study of an Opportunistic Index},
  booktitle  = {Proceedings of the 12th annual ACM-SIAM symposium on Discrete algorithms (SODA)},
  year       = {2001},
  pages      = {269--278},
  publisher  = {ACM-SIAM},
  address	 = {Washington, D.C., USA},
  url        = {https://dl.acm.org/doi/10.5555/365411.365458}
}

@Article{FM2001b,
  author       = {Ferragina, Paolo and Manzini, Giovanni},
  title        = {An Experimental Study of an Compressed Index},
  journal      = {Information Sciences},
  year         = {2001},
  pages        = {13--28},
  volume       = {135},
  number       = {Issues 1-2},
  url          = {https://doi.org/10.1016/S0020-0255(01)00098-6}
}

@Article{FM2005,
  author       = {Ferragina, Paolo and Manzini, Giovanni},
  title        = {Indexing Compressed Text},
  journal      = {Journal of the ACM},
  year         = {2005},
  pages        = {552--581},
  volume       = {52},
  number       = {4},
  url          = {https://doi.org/10.1145/1082036.1082039}
}

@Article{FMMN2007,
  author       = {Ferragina, Paolo and Manzini, Giovanni and M{\"a}kinen, Veli and Navarro, Gonzalo},
  title        = {Compressed Representations of Sequences and Full-text Indexes},
  journal      = {ACM Transactions on Algorithms},
  year         = {2007},
  pages        = {Article 20},
  volume       = {3},
  number       = {2},
  url          = {https://doi.org/10.1145/1240233.1240243}
}

@InProceedings{HonLS2003,
  author     = {Hon, Wing-Kai and Lam, Tak-Wah and Sadakane, Kunihiko and Sung, Wing-Kin},
  title      = {Constructing Compressed Suffix Arrays with Large Alphabets},
  booktitle  = {The 14th International Symposium on Algorithms and Computation (ISSAC)},
  year       = {2003},
  pages      = {240--249},
  publisher  = {Springer Berlin Heidelberg},
  address	 = {Berlin, Heidelberg},
  url        = {https://doi.org/10.1007/978-3-540-24587-2_26}
}

@InProceedings{Sadakane2000,
  author       = {Sadakane, Kunihiko},
  title        = {Compressed Text Databases with Efficient Query Algorithms Based on the Compressed Suffix Array},
  booktitle    = {Proceedings of the 11th Symposium on Algorithms and Computation (ISAAC'00)},
  pages        = {410--421},
  year         = {2000},
  publisher    = {Springer-Verlag Berlin, Heidelberg},
  address	   = {Banff Alberta, Canada},
  url          = {https://doi.org/10.1007/3-540-40996-3_35}
}

@InProceedings{Sadakane2002,
  author       = {Sadakane, Kunihiko},
  title        = {Succinct Representations of lcp Information and Improvements in the Compressed Suffix Arrays},
  booktitle    = {Proceedings of the 13th ACM-SIAM Symposium on Discrete Algorithms (SODA'02)},
  year         = {2002},
  pages        = {225–232},
  publisher    = {Association for Computing Machinery},
  address	   = {New York, NY, USA},
  url          = {https://dl.acm.org/doi/10.5555/545381.545410}
}

@Article{Sadakane2003,
  author       = {Sadakane, Kunihiko},
  title        = {New Text Indexing Functionalities of the Compressed Suffix Arrays},
  journal      = {Journal of Algorithms},
  year         = {2003},
  volume       = {48},
  number       = {2},
  pages        = {294--313},
  url          = {https://doi.org/10.1016/S0196-6774(03)00087-7}
}

@Article{Sadakane2007,
  author       = {Sadakane, Kunihiko},
  title        = {Compressed Suffix Trees with Full Functionality},
  journal      = {Theory Comput. Syst.},
  year         = {2007},
  volume       = {41},
  number       = {4},
  pages        = {589--607},
}

@Article{RRR2007,
  author       = {Raman, Rajeev and Raman, Venkatesh and Rao, S.Srinivasa},
  title        = {Succinct Indexable Dictionaries with Applications to Encoding $k$-ary Trees, Prefix Sums and Multisets},
  journal      = {ACM Transactions on Algorithms},
  year         = {2007},
  pages        = {Article 43},
  volume       = {3},
  number       = {4},
    doi = {10.1145/1290672.1290680}
}

@InProceedings{OV2014,
  author       = {Giuseppe Ottaviano and Rossano Venturini},
  title        = {Partitioned Elias-Fano Indexes},
  booktitle    = {Proceedings of the 37th International ACM SIGIR Conference on Research \& Development in Information Retrieval (SIGIR'14)},
  pages        = {273--282},
  year         = {2014},
  publisher    = {Association for Computing Machinery},
  address	   = {New York, NY, USA},
  url          = {https://doi.org/10.1145/2600428.2609615}
}

@Article{Elias1975,
  author       = {Elias, Peter},
  title        = {Universal Codeword Sets and Representations of the Integers},
  journal      = {IEEE Transactions on Information Theory},
  year         = {1975},
  volume       = {21},
  number       = {2},
  pages        = {194--203},
  url          = {https://doi.org/10.1109/TIT.1975.1055349}
}

@Article{Elias1974,
  author       = {Elias, Peter},
  title        = {Efficient Storage and Retrieval by Content and Address of Static Files},
  journal      = {J. Assoc. Comput. Mach.},
  year         = {1974},
  volume       = {21},
  number       = {2},
  pages        = {246--260},
  url          = {https://doi.org/10.1145/321812.321820}
}

@Misc{Fano1971,
  author       = {Fano, Robert M.},
  title        = {On the Number of Bits Required to Implement an Associative Memory},
  journal      = {Memorandum},
  year         = {1971},
  volume       = {61},
  howpublished = {Computer Structures Group, MIT, Cambridge, MA},
  pages        = { },
}

@InProceedings{Vigna2008,
  author       = {Vigna, Sebastiano},
  title        = {Broadword Implementation of Rank/Select Queries},
  booktitle    = {International Workshop on Experimental and Efficient Algorithms (WEA'08)},
  year         = {2008},
  pages        = {154–168},
  publisher    = {Springer–Verlag},
  address	   = {Berlin Heidelberg},
  url          = {https://doi.org/10.1007/978-3-540-68552-4_12}
}

@Article{CGN2025,
  author       = {Dustin Cobas and Travis Gagie and Gonzalo Navarro},
  title        = {Fast and Small Subsampled R-indexes},
  journal      = {ACM Transactions on Algorithms},
  year         = {2025},
  pages        = {Article 7},
  volume       = {22},
  number       = {1},
  url          = {https://dl.acm.org/doi/10.1145/3750729}
}

@Article{Navarro2021b,
  author       = {Navarro, Gonzalo},
  title        = {Indexing Highly Repetitive String Collections, Part II: Compressed Indexes},
  journal      = {ACM Computing Surveys},
  year         = {2021},
  pages        = {Article 26},
  volume       = {54},
  number       = {2},
  url          = {https://doi.org/10.1145/3432999}
}

@Article{GNP2020,
  author       = {Gagie, Travis and Navarro, Gonzalo and Prezza, Nicola},
  title        = {Fully Functional Suffix Trees and Optimal Text Searching in {BWT}-Runs Bounded Space},
  journal      = {Journal of the ACM},
  year         = {2020},
  pages        = {Article 2, 1--54},
  volume       = {64},
  number       = {Issue 1 },
  url          = {https://doi.org/10.1145/3375890}
}

@Article{MNSV2010,
  author       = {M{\"a}kinen, Veli and Navarro, Gonzalo and Sir{\'e}n, Jouni and V{\"a}lim{\"a}ki, Niko},
  title        = {Storage and Retrieval of Highly Repetitive Sequence Collections},
  journal      = {J Comput Biol.},
  year         = {2010},
  pages        = {281--308},
  volume       = {17},
  number       = {3},
  url          = {https://doi.org/10.1089/cmb.2009.0169}
}

@Article{NP2019,
  author       = {Gonzalo Navarro and Nicola Prezza},
  title        = {Universal Compressed Text Indexing},
  journal      = {Theoretical Computer Science},
  year         = {2019},
  pages        = {41--50},
  volume       = {762},
  number       = {},
  url          = {https://doi.org/10.1016/j.tcs.2018.09.007}
}

@Article{BCL2024,
  author       = {Christina Boucher and Davide Cenzato and Zsuzsanna Lipták and Massimiliano Rossi and Marinella Sciortino},
  title        = {r-indexing the {eBWT}},
  journal      = {Information and Computation},
  year         = {2024},
  pages        = {105155},
  volume       = {298},
  number       = {},
  url          = {https://doi.org/10.1016/j.ic.2024.105155},
}

@Article{GMR2022,
  author       = {Raffaele Giancarlo and Giovanni Manzini and Antonio Restivo and Giovanna Rosone and Marinella Sciortino},
  title        = {A New Class of String Transformations for Compressed Text Indexing},
  journal      = {Information and Computation},
  year         = {2022},
  volume       = {294},
  number       = {},
  pages        = {105068},
  url          = {https://doi.org/10.1016/j.ic.2023.105068},
}

@InProceedings{MN2007,
  author       = {M{\"a}kinen, Veli and Navarro, Gonzalo},
  title        = {Implicit Compression Boosting with Applications to Self-indexing},
  booktitle    = {Proceedings of the 14th International Symposium on String Processing and Information Retrieval (SPIRE'07)},
  year         = {2007},
  pages        = {229--241},
  publisher    = {Springer-Verlag Berlin},
  address	   = {Heidelberg, Germany},
  url          = {https://dl.acm.org/doi/10.5555/1778666.1778687}
}

@Article{NM2007,
  author       = {Navarro, Gonzalo and M{\"a}kinen, Veli},
  title        = {Compressed Full-text Indexes},
  journal      = {ACM Computing Surveys},
  year         = {2007},
  pages        = {Article 2},
  volume       = {39},
  number       = {1},
  url          = {https://doi.org/10.1145/1216370.1216372}
}

@Article{BHMR2011,
  author       = {Barbay, J\'er\'emy and He, Meng and Munro, J. Ian and Rao, S. Srinivasa},
  title        = {Succinct Indexes for Strings, Binary Relations and Multi-labeled Trees},
  journal      = {ACM Transactions on Algorithms},
  year         = {2011},
  pages        = {A:1--A:27},
  volume       = {7},
  number       = {4},
  url          = {https://doi.org/10.1145/2000807.2000820}
}

@Article{MN2005,
  author       = {M{\"a}kinen, Veli and Navarro, Gonzalo},
  title        = {Succinct Suffix Arrays based on Run-length Encoding},
  journal      = {Nord. J. Comput.},
  year         = {2005},
  pages        = {40--66},
  volume       = {12},
  number       = {1},
  url          = {https://doi.org/10.1007/11496656_5}
}

@Article{BCNN2012,
  author       = {Barbay, J\'er\'emy and Claude, Francisco and Navarro, Gonzalo and Nekrich, Yakov},
  title        = {Efficient Fully-Compressed Sequence Representations},
  journal      = {Algorithmica},
  year         = {2012},
  pages        = {232--268},
  volume       = {69},
  number       = { },
  url          = {https://doi.org/10.1007/s00453-012-9726-3}
}

@Article{BN2014,
  author       = {Belazzougui, Djamal and Navarro, Gonzalo},
  title        = {Alphabet-Independent Compressed Text Indexing},
  journal      = {ACM Transactions on Algorithms},
  year         = {2014},
  pages        = {Article 23},
  volume       = {10},
  number       = {4},
  url          = {https://doi.org/10.1145/2635816}
}

@InProceedings{KKP2014,
  author       = {K{\"a}rkk{\"a}inen, Juha and Kempa, Dominik and J. Puglisi, Simon},
  title        = {Hybrid Compression of Bitvectors for the FM-Index},
  booktitle    = {DCC},
  pages        = {302--311},
  year         = {2014},
  publisher    = {IEEE Computer Society},
  address	   = {Washington, DC},
  url          = {https://doi.org/10.1109/DCC.2014.87}
}

@Article{BN2015,
  author       = {Belazzougui, Djamal and Navarro, Gonzalo},
  title        = {Optimal Lower and Upper Bounds for Representing Sequences},
  journal      = {ACM Transactions on Algorithms},
  year         = {2015},
  pages        = {Article 31},
  volume       = {11},
  number       = {4},
  url          = {https://doi.org/10.1145/2629339}
}

@Article{MNN2020,
  author       = {Munro,J.~Ian and Navarro, Gonzalo and Nekrich, Yakov},
  title        = {Fast Compressed Self-indexes with Deterministic Linear-Time Construction},
  journal      = {Algorithmica},
  year         = {2020},
  pages        = {316--337},
  volume       = {82},
  number       = {2},
  note         = {A conference version of this paper appeared in Proc. ISAAC 2017},
  url          = {https://drops.dagstuhl.de/storage/00lipics/lipics-vol092-isaac2017/LIPIcs.ISAAC.2017.57/LIPIcs.ISAAC.2017.57.pdf},
}

@Article{GKK2019,
  author       = {Gog, Simon and K\"{a}rkk\"{a}inen, Juha and Kempa, Dominik and Petri, Matthias and Puglisi, Simon J.},
  title        = {Fixed Block Compression Boosting in {FM}-{I}ndexes: Theory and Practice},
  journal      = {Algorithmica},
  year         = {2019},
  pages        = {1370--1391},
  volume       = {81},
  number       = { },
  url          = {https://doi.org/10.1007/s00453-018-0475-9}
}

@inproceedings{gbmp2014sea,
  title     = {From Theory to Practice: Plug and Play with Succinct Data Structures},
  author    = {Gog, Simon and Beller, Timo and Moffat, Alistair and Petri, Matthias},
  booktitle = {13th International Symposium on Experimental Algorithms, (SEA 2014)},
  year      = {2014},
  pages     = {326-337},
  publisher = {Springer, Cham},
  address	= {Germany},
  url       = {http://dx.doi.org/10.1007/978-3-319-07959-2_28}
}

@Article{GP2014,
  author       = {Gog, Simon and Petri, Matthias},
  title        = {Optimized Succinct Data Structures for Massive Data},
  journal      = {Software: Practice and Experience},
  year         = {2014},
  pages        = {1287--1314},
  volume       = {44},
  number       = {11},
  url          = {https://doi.org/10.1002/spe.2198}
}

@InProceedings{GMP2017,
  author     = {Simon Gog and Alistair Moffat and Matthias Petri},
  title      = {CSA++: Fast Pattern Search for Large Alphabets},
  booktitle  = {Proceedings of the 19th Annual Workshop on Algorithm Engineering and Experiments (ALENEX)},
  year       = {2017},
  pages      = {73--82},
  address    = {San Diego, California, USA},
  publisher  = {ACM-SIAM},
  url        = {https://doi.org/10.1137/1.9781611974768.6}
}

@Article{GNP2015,
  author       = {Gog, Simon and Navarro, Gonzalo and Petri, Matthias},
  title        = {Improved and extended locating functionality on compressed suffix arrays},
  journal      = {Journal of Discrete Algorithms},
  year         = {2015},
  pages        = {53--63},
  volume       = {32},
  number       = {},
  url          = {https://doi.org/10.1016/j.jda.2015.01.006}
}

@InProceedings{HSV2010,
  author       = {Hon, Wing-Kai and Shah, Rahul and Vitter, Jeffrey Scott},
  title        = {Compression, indexing, and retrieval for massive string data},
  booktitle    = {Proceedings of the 21st annual conference on Combinatorial pattern matching (CPM'10)},
  year         = {2010},
  pages        = {260--274},
  publisher    = {Springer},
  address	   = {Berlin, Heidelberg},
  url          = {https://doi.org/10.1007/978-3-642-13509-5_24},
}

@InProceedings{Weiner1973,
  author       = {Weiner, Peter},
  title        = {Linear Pattern Matching Algorithms},
  booktitle    = {the 14th Annual Symposium on Switching and Automata Theory (swat 1973)},
  year         = {1973},
  volume       = {},
  number       = {},
  pages        = {1--11},
  publisher    = {IEEE Computer Society},
  address	   = {Washington, DC},
  url          = {https://doi.org/10.1109/SWAT.1973.13}
}

@Article{Mccreight1976,
  author       = {McCreight, Edward M.},
  title        = {A Space-economical Suffix Tree Construction Algorithm},
  journal      = {Journal of the ACM},
  year         = {1976},
  pages        = {262--272},
  volume       = {23},
  number       = {2},
  url          = {https://doi.org/10.1145/321941.321946}
}

@Article{Ukkonen1995,
  author       = {Ukkonen, Esko},
  title        = {On-line construction of suffix trees},
  journal      = {Algorithmica},
  year         = {1995},
  pages        = {249--260},
  volume       = {14},
  number       = {3},
  url          = {https://doi.org/10.1007/BF01206331}
}

@Article{MM1993,
  author       = {Manber, Udi and Myers, Gene},
  title        = {Suffix Arrays: A New Method for On-line String Searches},
  journal      = {SIAM Journal on Computing},
  year         = {1993},
  number       = {5},
  volume       = {22},
  pages        = {935--948},
  url          = {https://doi.org/10.1137/0222058}
}

@Article{KSB2006,
  author       = {K{\"a}rkk{\"a}inen, Juha and Sanders, Peter and Burkhardt, Stefan},
  title        = {Linear Work Suffix Array Construction},
  journal      = {Journal of the ACM},
  year         = {2006},
  volume       = {53},
  number       = {6},
  pages        = {918--936},
  url          = {https://doi.org/10.1145/1217856.1217858}
}

@InProceedings{pfordelta2006,
  author       = {Zukowski, M. and Heman, S. and Nes, N. and Boncz, P.},
  title        = {Super-Scalar RAM-CPU Cache Compression},
  booktitle    = {In Proceedings of the 22nd IEEE International Conference on Data Engineering (ICDE'06)},
  publisher    = {IEEE Computer Society},
  year         = {2006},
  pages        = {59--59},
  address	   = {Atlanta, GA, USA},
  url          = {https://doi.org/10.1109/ICDE.2006.150},
}

\end{document}